\documentclass[11pt]{article}
\usepackage{fontspec}
\usepackage{graphicx}
\usepackage[authoryear,round]{natbib}
\setcitestyle{aysep={}}

\usepackage{amsmath,multirow}
\numberwithin{equation}{section}
\usepackage{enumerate,array}
\usepackage{amsfonts}
\usepackage{amssymb}
\usepackage{epsfig}
\usepackage{graphics}
\usepackage{multicol, multirow}
\usepackage{enumitem}
\usepackage{color}
\usepackage{amsthm}
\newtheorem{lemma}{Lemma}
\newtheorem{proposition}{Proposition}
\newtheorem{corollary}{Corollary}
\usepackage{float}
\usepackage{lscape}
\usepackage{verbatim}
\usepackage{amsfonts}

\usepackage{algorithm}
\usepackage{algpseudocode}

\usepackage{tikz}

\newlength{\wordlen}

\newcommand{\beq}{\begin{equation}}
\newcommand{\eeq}{\end{equation}}

\makeatletter
\renewcommand\@biblabel[1]{}
\makeatother
\renewcommand{\baselinestretch}{1.2}

\usepackage[section]{placeins}
\usepackage{xr-hyper}
\usepackage[pdfstartview=XYZ, bookmarks=true, colorlinks=true, linkcolor=blue, urlcolor=blue, citecolor=blue, bookmarks=true, linktocpage=true, hyperindex=true]{hyperref}
\begin{document}
	
\title {Learning from Few Extremes: Conformal Prediction Using L-Moments}
        
	\author{Jihong Park$^{1}$, ~ Yire Shin$^{2, *}$,~ Jeong-Soo Park$^{2}$ \\ \\
		\resizebox{\dimexpr\textwidth-\tabcolsep-\tabcolsep\relax}{!}{\small \it 1:  Department of Mathematics and Statistics,   Chonnam National University, Gwangju 61186, Korea}\\
		\small \it 2:  Department of Statistics, Chonnam National University, Gwangju 61186, Korea\\	
		\small \it *: Corresponding author, e-mail:  shinyire87@gmail.com }
\date{}
\maketitle

\begin{abstract}
Prediction intervals for very extreme quantiles often rely on only a few tail observations, leading to unstable upper bounds. To address this, recent work on extreme conformal prediction fits a generalized Pareto distribution (GPD) to the right tail of the calibration scores. It then builds the upper bound using the profile likelihood or the bootstrap, based on maximum likelihood estimation. These bounds keep the target coverage, but they are often overconservative, that is, much wider than needed. To overcome this problem, we propose a table-lookup bound based on L-moment estimation of the GPD. The bound adjusts the estimated extreme quantile upward by a multiple of its standard error. The multiplier depends on the estimated shape, the number of tail observations and the target level. By extensive computation, we obtain these multipliers for many settings and store them in a table. A user only needs to look up the multiplier in the table, so the bound is computed very quickly. In simulations with six score distributions and a heteroscedastic regression experiment, the proposed bound met the target coverage level without being overconservative. Its prediction intervals were the shortest among the methods that met the target. An application to the King County housing data illustrates the practical use and advantages of the proposed method.
\end{abstract}

\noindent\begin{minipage}{\textwidth}\small
\end{minipage}\par

\section{Introduction}
\label{sec:intro}
\enlargethispage{\baselineskip}

Many prediction intervals attain their nominal coverage only approximately, and the coverage becomes exact only in the limit as the sample size goes to infinity. Conformal prediction is different. If the data are exchangeable, its prediction sets have coverage probability at least the nominal level for any sample size. It does not need a model for the conditional distribution of the response \citep{Vovk2005,Lei2018,AngelopoulosBates2023}. For this reason, it has been widely used in regression and classification problems \citep{Papadopoulos2002,Romano2019,Barber2021}. In \textit{split conformal prediction}, the data are divided into a training sample and a calibration sample. A predictive model, such as a classification or quantile regression model, is fitted to the training sample. For each observation $(X_i,Y_i)$ in the calibration sample, a \textit{calibration score} (or nonconformity score) is computed to measure disagreement between each observation and the fitted model. An empirical quantile of these scores is used to determine the prediction set or interval.

Let $n_{\rm cal}$ be the calibration sample size, and let $1-\alpha$ be the target coverage level. Then $\alpha$ is the target probability that a new score exceeds the upper bound. When $1-\alpha$ is very high, the calibration sample may be too small to estimate the required quantile. In split conformal prediction, the upper end of the prediction set is determined by an empirical quantile of the calibration scores, namely the $\lceil(1-\alpha)(n_{\rm cal}+1)\rceil$th smallest score. If $\alpha<1/(n_{\rm cal}+1)$, however, this rank exceeds $n_{\rm cal}$, and the upper bound becomes infinite. Even when $\alpha$ is slightly larger than this limit, the upper bound depends on only a few largest scores and can vary greatly across samples. Finite and stable upper bounds at such high coverage levels are important in applications such as flood protection and financial risk assessment \citep{Keef2009,vanOordtZhou2019}.

Extreme value theory offers a way to estimate a quantile of the scores beyond the range of the observed scores \citep[see][for a review]{EngelkeGneccoSabourin2026}. \citet{Pasche2026} fit a generalized Pareto distribution (GPD) to the calibration scores above a high threshold \citep[see also][]{deCarvalhoRichards2026}. They then use an upper bound for the extreme quantile in place of the empirical quantile. This bound is obtained from the profile likelihood or the bootstrap, based on maximum likelihood estimation (MLE) of the GPD parameters. 

We call the amount by which a score exceeds the threshold an \textit{excess}, and a quantile of the GPD fitted to the excesses an \textit{excess quantile}. Then an extreme quantile of the scores is estimated by the threshold plus an excess quantile. This approach gives finite prediction bounds, but its coverage depends on the accuracy and uncertainty of the parameter estimates. The MLE of the GPD parameters works well when many scores exceed the threshold. However, the number of these excesses is often small or moderate, even for a large calibration sample. With so few excesses, the MLE can be unstable and biased \citep{HoskingWallis1987}, and the resulting upper bounds can be far larger than needed.

To make the estimation more stable, we use L-moment estimation (LME) for the GPD parameters. LME gives explicit estimates and works better than MLE in small samples \citep{HoskingWallis1987,Hosking1990}. Unlike the MLE, the L-moment estimate of the excess quantile cannot become extremely large. It is at most a fixed multiple of the average excess (Proposition~\ref{prop:lme_quantile_bound} of the SM). A prediction bound usually takes into account the uncertainty of such an estimate. For this purpose, we use the H\'ajek-projection estimate of the covariance of the sample L-moments \citep{ParkSeenoiPark2026}, which requires no fitted GPD parameters (Section~\ref{sec:hp_se}). The resulting standard error of the estimated excess quantile is used as a measure of its uncertainty.

A natural way to include this uncertainty is a bootstrap bound. We first tried a bootstrap bound based on LME, but it was too conservative (Section~\ref{sec:lmom_bootstrap}). Another way to take this uncertainty into account is a Wald-type bound that adds a constant times a standard error to the estimate. The constant is usually a normal quantile, but the estimated excess quantile is right-skewed when only a few excesses are available. Thus a normal quantile need not give the target coverage. Instead of a normal quantile, we choose the multiplier by simulation, so that the bound meets the target. This gives our main proposal, a table-lookup bound. The multipliers adjust the bound upward just enough to meet the target, which keeps the interval short.

Unlike the approach of \citet{Pasche2026}, the table is built to control the exceedance probability of the bound directly. A user then only looks up the table, so the bound is obtained quickly, without computing a profile likelihood or a bootstrap. In our Monte Carlo simulation study and in an application to the King County housing data, the proposed bound kept exceedance probabilities close to or below the target $\alpha$ and avoided the very large bounds of \citet{Pasche2026}.

The rest of the paper is organized as follows. Section~\ref{sec:extreme_conformal} reviews extreme conformal prediction. Section~\ref{sec:lme_table} introduces the LME of the GPD and the table-lookup bound, and Section~\ref{sec:lme_table_props} studies its numerical validation, threshold choice and coverage. Section~\ref{sec:simstudies} reports two simulation studies, one with known score distributions and one with heteroscedastic regression. Section~\ref{sec:application} applies the method to the King County housing data. Section~\ref{sec:discussion} gives a discussion, and Section~\ref{sec:conclusion} concludes.

\section{Extreme conformal prediction}
\label{sec:extreme_conformal}

\subsection{Conformal prediction at very high coverage levels}
\label{sec:cp_background}

We follow the one-sided setting of \citet{Pasche2026}. Let $X_i\in\mathcal{X}$ be a vector of covariates and $Y_i\in\mathbb{R}$ a response. Suppose that the $n_{\rm cal}$ calibration observations and a new observation $(X_{\rm new},Y_{\rm new})$ are exchangeable. The goal is to find a prediction set $C_\alpha(X_{\rm new})$ satisfying
\begin{equation}
\Pr\{Y_{\rm new}\in C_\alpha(X_{\rm new})\}\geq 1-\alpha,
\label{eq:cp_coverage}
\end{equation}
where $\alpha\in(0,1)$ is a prescribed miscoverage level, for example, $\alpha=0.01$, $0.001$ or $0.0001$.

Let $\widehat Q_{1-\alpha}(x)$ be an estimate of the conditional $(1-\alpha)$-quantile of $Y$ given $X=x$. We call $\widehat Q_{1-\alpha}(x)$ the \textit{base predictor}. It is a quantile regression model fitted to a training sample, which is separate from the calibration sample. It gives a first prediction of the upper quantile of $Y$ at $x$. The conformal step then corrects this prediction by using the calibration sample. For example, it can be obtained from an extreme quantile regression model fitted to a separate training sample \citep{Youngman2019,Velthoen2023,Gnecco2024,PascheEngelke2024}. The \textit{calibration score} (or nonconformity score) of a calibration observation is
\begin{equation}
S_i
=
Y_i-\widehat Q_{1-\alpha}(X_i),
\qquad i=1,\ldots,n_{\rm cal}.
\label{eq:one_sided_score}
\end{equation}
For a new observation, let $S_{\rm new}=Y_{\rm new}-\widehat Q_{1-\alpha}(X_{\rm new})$.

We write the upper end of the $100(1-\alpha)\%$ prediction interval as $\widehat Q_{1-\alpha}(x)+c_\alpha$, where $c_\alpha$ is computed from the calibration scores and is the same for all $x$. The resulting prediction interval is
\begin{equation}
C_\alpha(x)
=
\left(
y_{\min},\,
\widehat Q_{1-\alpha}(x)+c_\alpha
\right],
\label{eq:extreme_cp_interval}
\end{equation}
where $y_{\min}$ is the lower endpoint of the response distribution. This is the prediction set $C_\alpha$ of \eqref{eq:cp_coverage} for the one-sided problem. Since $Y_{\rm new}>y_{\min}$ with probability one,
\[
\begin{aligned}
Y_{\rm new}\in C_\alpha(X_{\rm new})
&\iff
Y_{\rm new}\leq\widehat Q_{1-\alpha}(X_{\rm new})+c_\alpha\\
&\iff
S_{\rm new}\leq c_\alpha,
\end{aligned}
\]
and hence
\begin{equation}
\Pr\{Y_{\rm new}\in C_\alpha(X_{\rm new})\}=\Pr(S_{\rm new}\leq c_\alpha).
\label{eq:cutoff_coverage}
\end{equation}
The interval \eqref{eq:extreme_cp_interval} therefore satisfies \eqref{eq:cp_coverage} if and only if
\begin{equation}
\Pr(S_{\rm new}>c_\alpha)\leq\alpha .
\label{eq:exceed_target}
\end{equation}
Thus our task is to find $c_\alpha$ that satisfies \eqref{eq:exceed_target} for small $\alpha$.

If $c_\alpha$ is the $\lceil(1-\alpha)(n_{\rm cal}+1)\rceil$th smallest calibration score, as in ordinary split conformal prediction, then \eqref{eq:exceed_target} holds under exchangeability alone. This $c_\alpha$ is finite only when $\alpha\geq1/(n_{\rm cal}+1)$. For smaller $\alpha$, $c_\alpha$ must go beyond the largest calibration score. We then need a model for the upper tail of the scores, for example the GPD as in \citet{Pasche2026}. Then exchangeability alone is not enough, and we need the following assumption. Conditional on the training sample, we assume that $S_1,\ldots,S_{n_{\rm cal}}$ and $S_{\rm new}$ are independent draws from a common continuous distribution $F_S$.

\subsection{GPD-based extreme conformal prediction}
\label{sec:gpd_extreme_cp}

Let $u$ be a sufficiently high threshold. Under standard extreme-value conditions, the conditional distribution of the excess $Z=S-u$, given $S>u$, can be approximated by a GPD \citep{BalkemadeHaan1974,Pickands1975}. A higher threshold generally reduces approximation bias but increases estimation variance because fewer excesses are available \citep{Coles2001}. The cumulative distribution function of the GPD is
\begin{equation}
G(z)
=
1-
\left(1-\frac{kz}{\sigma}\right)^{1/k},
\qquad z>0,
\label{eq:gpd}
\end{equation}
where $\sigma>0$ is the scale, $k$ is the shape, and the support is restricted by $1-kz/\sigma>0$. We use the parameterization of \citet{HoskingWallis1987}, which is common in L-moment work. When $k=0$, the limiting distribution is given by $G(z)=1-\exp(-z/\sigma)$. The shape $k$ equals $-\xi$, where $\xi$ is the conventional shape parameter used by \citet{Coles2001}, \citet{BucherZhou2021} and \citet{Pasche2026}, so $k<0$ corresponds to a heavy upper tail.

Let $q_\alpha=F_S^{-1}(1-\alpha)$ be the upper $\alpha$-quantile of the scores, so that $\Pr(S>q_\alpha)=\alpha$. Let $\zeta_u=\Pr(S>u)$ be the probability of exceeding the threshold $u$. For $\alpha<\zeta_u$, we have $q_\alpha>u$. If the excess of $S$ follows the GPD, then
\begin{equation}
q_\alpha
=
u+
\frac{\sigma}{k}
\left\{
	1-
	\left(\frac{\alpha}{\zeta_u}\right)^k
	\right\},
\qquad k\neq0.
\label{eq:gpd_extreme_quantile}
\end{equation}
For $k=0$, $q_\alpha=u+\sigma\log(\zeta_u/\alpha)$. Let $n_u$ be the number of calibration scores above $u$, and let $\widehat\zeta_u=n_u/n_{\rm cal}$. Substituting $\widehat\zeta_u$ and the estimates of $\sigma$ and $k$ from the $n_u$ excesses into \eqref{eq:gpd_extreme_quantile} gives a point estimator $\widehat q_\alpha$. With few excesses, $\widehat q_\alpha$ tends to underestimate $q_\alpha$ \citep{LawlessFredette2005,Roodman2018,BucherZhou2021,Zeder2023}.

A natural choice of $c_\alpha$ is the plug-in estimate, that is, $c_\alpha=\widehat q_\alpha$, but it need not satisfy \eqref{eq:exceed_target}; see Proposition~\ref{prop:sm_plugin} in the SM. Actually, in our simulations, the plug-in estimate by MLE gave exceedance probabilities up to 46 times $\alpha$ (Figure~\ref{fig:pi_table_miss} of the SM). A second-order Taylor expansion shows how large the difference $\Pr(S_{\rm new}>\widehat q_\alpha)-\alpha$ is. With $b=E[\widehat q_\alpha]-q_\alpha$,
\[
\Pr(S_{\rm new}>\widehat q_\alpha)-\alpha
\approx-f_S(q_\alpha)\,b+\frac{|f_S'(q_\alpha)|}{2}\left\{\operatorname{Var}(\widehat q_\alpha)+b^2\right\},
\]
where $f_S$ is the density of $S$, assumed to be decreasing near $q_\alpha$.
Therefore the difference $\Pr(S_{\rm new}>\widehat q_\alpha)-\alpha$ grows with both the downward bias ($b<0$) and the variance of $\widehat q_\alpha$. To satisfy \eqref{eq:exceed_target}, $c_\alpha$ should be larger than $\widehat q_\alpha$ by an amount that increases with the standard error of $\widehat q_\alpha$, even when the bias of $\widehat q_\alpha$ is small. This is why our prediction bound adds a multiple of the estimated standard error to the estimated quantile.

\subsection{Prediction bounds from quantile confidence intervals}
\label{sec:ci_cutoff}

\citet{Pasche2026} take $c_\alpha$ as the upper end of a confidence interval for a quantile of the scores. Let $\alpha_1$ and $\alpha_2$ be two levels with $1-\alpha\leq(1-\alpha_1)(1-\alpha_2)$, for example $\alpha_1=\alpha_2=\alpha/2$ or $\alpha_1=\alpha_2=1-(1-\alpha)^{1/2}$ by the \v{S}id\'ak allocation. Let $[L_Q,U_Q]$ be a confidence interval for $q_{\alpha_1}$ with confidence level $1-\alpha_2$, computed from the calibration scores. Their Proposition~3.1 states that
\begin{equation}
\begin{aligned}
&\Pr\{L_Q\leq q_{\alpha_1}\leq U_Q\}\geq1-\alpha_2,
\quad 1-\alpha\leq(1-\alpha_1)(1-\alpha_2)\\
&\qquad\Longrightarrow\quad \Pr(S_{\rm new}\leq U_Q)\geq1-\alpha.
\end{aligned}
\label{eq:quantile_ci_coverage}
\end{equation}
\citet{Pasche2026} fitted the GPD by MLE and obtained the confidence interval by profile likelihood or by bootstrap. This proposition does not prescribe a parameter estimator, which leaves room for L-moment fitting. We first tried L-moment fitting in the same setting as \citet{Pasche2026}, using LME instead of MLE in their parametric bootstrap. This bound was very conservative, with exceedance probabilities far below $\alpha$ and large bounds (Section~\ref{sec:lmom_bootstrap}).

\subsection{Controlling the exceedance probability directly: proposed method}
\label{sec:direct_control}

Our bound $c_\alpha=U_T$ is built to control $\Pr(S_{\rm new}>c_\alpha)$ in \eqref{eq:exceed_target} directly, without using a confidence interval as in \citet{Pasche2026}. We take as threshold the $(n_u+1)$th largest calibration score, $u=S_{(n_{\rm cal}-n_u)}$, where $n_u$ is fixed in advance. Then $u$ is random, and so is $\zeta_u=1-F_S(u)$, the probability of exceeding $u$ defined in Section~\ref{sec:gpd_extreme_cp}.

Ideally, we would estimate $q_\alpha$ and add a multiple of its standard error, $c_\alpha=\widehat q_\alpha+\omega\operatorname{se}(\widehat q_\alpha)$, as suggested in Section~\ref{sec:gpd_extreme_cp}. However, we use only the $n_u$ scores above $u$, and the GPD in \eqref{eq:gpd} models only their excesses. We therefore write $q_\alpha=u+(q_\alpha-u)$ and estimate the excess part $q_\alpha-u$ from the excesses. Since $q_\alpha>u$ for $\alpha<\zeta_u$ (Section~\ref{sec:gpd_extreme_cp}), a score larger than $q_\alpha$ is also larger than $u$, and
\begin{equation}
\begin{aligned}
\alpha=\Pr(S>q_\alpha)&=\Pr(S>u)\Pr(S-u>q_\alpha-u\mid S>u)\\
&=\zeta_u\Pr(S-u>q_\alpha-u\mid S>u).
\end{aligned}
\label{eq:alpha_split}
\end{equation}
Hence $\Pr(S-u>q_\alpha-u\mid S>u)=\alpha/\zeta_u$, that is, $q_\alpha-u=z_a$, where $z_a$ denotes the upper $a$-quantile of the excess distribution and
\[
a=\frac{\alpha}{\zeta_u}.
\]
We call $a$ the \textit{conditional level}. It is a tail probability among the scores above $u$, while $\alpha$ is a tail probability among all scores. Note that the upper $\alpha$-quantile $z_\alpha$ of the excesses gives a much smaller exceedance probability. Replacing $q_\alpha$ by $u+z_\alpha$ in \eqref{eq:alpha_split} gives $\Pr(S>u+z_\alpha)=\zeta_u\Pr(S-u>z_\alpha\mid S>u)=\zeta_u\alpha$. Equation \eqref{eq:gpd_extreme_quantile} is the relation $q_\alpha=u+z_a$ with the GPD in \eqref{eq:gpd}.

Since $\zeta_u$ is unknown, $a=\alpha/\zeta_u$ must be replaced by a computable value. The plug-in estimate in \eqref{eq:gpd_extreme_quantile} uses $\widehat\zeta_u=n_u/n_{\rm cal}$, which gives $a=\alpha n_{\rm cal}/n_u$. Our bound instead uses the mean of $\zeta_u$. Since $u$ is the $(n_u+1)$th largest of $n_{\rm cal}$ independent scores from a continuous distribution, $\zeta_u$ has the $\mathrm{Beta}(n_u+1,\,n_{\rm cal}-n_u)$ distribution, with mean $E[\zeta_u]=(n_u+1)/(n_{\rm cal}+1)$. We therefore use
\begin{equation}
a=\frac{\alpha}{E[\zeta_u]}=\frac{\alpha(n_{\rm cal}+1)}{n_u+1},
\qquad\text{so that}\qquad a\,E[\zeta_u]=\alpha .
\label{eq:cond_level}
\end{equation}
The two values of $a$ differ little. For example, $n_{\rm cal}=1000$ and $n_u=38$ give $a=26.3\alpha$ with $\widehat\zeta_u$ and $a=25.7\alpha$ with $E[\zeta_u]$. We use $E[\zeta_u]$ because it makes the exceedance probability of our bound match its target on average, as shown below.

With this $a$, our bound is
\[
U_T=u+\widehat z_a+\omega\,\operatorname{se}(\widehat z_a),
\]
where $\widehat z_a$ is the LME estimate of the upper $a$-quantile of the excesses, and $\operatorname{se}(\widehat z_a)$ is its standard error. The standard error is computed explicitly by the delta method (Section~\ref{sec:hp_se}).

The estimate of $q_\alpha$ is $\widehat q_\alpha=u+\widehat z_a$, and $a$ in \eqref{eq:cond_level} is a fixed number. Given $u$, the threshold is a constant, so
\[
\operatorname{Var}(\widehat q_\alpha\mid u)=\operatorname{Var}(\widehat z_a\mid u),\qquad
\operatorname{se}(\widehat q_\alpha\mid u)=\operatorname{se}(\widehat z_a).
\]
Thus the ideal bound $\widehat q_\alpha+\omega\operatorname{se}(\widehat q_\alpha\mid u)$ is exactly $U_T$, and the only quantity to choose is the coefficient $\omega$.

By simulation, we choose $\omega$, depending on the estimated shape, $n_u$ and $a$, so that, when the excesses follow a GPD,
\[
\Pr\left(S_{\rm new}-u>\widehat z_a+\omega\operatorname{se}(\widehat z_a)\mid S_{\rm new}>u\right)\leq0.8a .
\]
The values of $\omega$ are stored in a table (Section~\ref{sec:lme_table_construct}). The table is built from simulated GPD excesses, so its target is stated at the conditional level $a$, not at $\alpha$. The values $n_{\rm cal}$ and $\alpha$ enter the table only through $a$ in \eqref{eq:cond_level}.

The bound is scale equivariant. If all excesses are multiplied by the same positive number $\sigma$, the shape estimate $\widehat k_L$ does not change, while $\widehat z_a$, $\operatorname{se}(\widehat z_a)$ and $U_T-u$ are multiplied by $\sigma$ (Proposition~\ref{prop:scale_equiv} in the SM). For GPD excesses, the probability that the excess of a new score is larger than $U_T-u$ therefore does not depend on the GPD scale. It depends only on the shape, $n_u$ and $a$. Thus the table can be constructed using unit-scale GPD samples, and $\omega$ is a function of $\widehat k_L$, $n_u$ and $a$ only.

The key step of our method is that a target of $0.8a$ for the conditional probability gives a target of $0.8\alpha$ for the exceedance probability. A new score is larger than $U_T$ only if it is larger than $u$ and its excess is larger than $U_T-u$. Hence, given $u$,
\begin{equation}
\Pr(S_{\rm new}>U_T\mid u)
=\underbrace{\Pr(S_{\rm new}>u\mid u)}_{=\,\zeta_u}
\times\underbrace{\Pr(S_{\rm new}-u>U_T-u\mid S_{\rm new}>u,\,u)}_{\text{target upper bound }0.8a} .
\label{eq:key_split}
\end{equation}
If the conditional target holds for almost every $u$, taking the expectation of \eqref{eq:key_split} over $u$ and using $a\,E[\zeta_u]=\alpha$ in \eqref{eq:cond_level} gives
\begin{equation}
\begin{aligned}
&\Pr\left(S_{\rm new}-u>U_T-u\mid S_{\rm new}>u,\,u\right)\leq0.8a\\
&\qquad\Longrightarrow\quad
\Pr(S_{\rm new}>U_T)\leq0.8\,a\,E[\zeta_u]=0.8\,\alpha .
\end{aligned}
\label{eq:key_implication}
\end{equation}
The conditional probability on the left is a probability among the excesses, while $\Pr(S_{\rm new}>U_T)$ is a probability among all scores. The two are linked by the factor $\zeta_u$, which is small. For example, $n_{\rm cal}=1000$, $n_u=38$ and $\alpha=10^{-4}$ give $a=2.6\times10^{-3}$ and $E[\zeta_u]=0.039$. A target of $0.8a=2.1\times10^{-3}$ for the conditional probability then gives $0.8\alpha=8\times10^{-5}$ for the exceedance probability.

The factor $0.8$ is a safeguard. It leaves a margin for errors from simulation and for departures from the GPD (Section~\ref{sec:lme_table_coverage}). The table aims at $0.8a$, but this target is not met exactly, because the table is computed by simulation and is interpolated between its grid values. We therefore define
\[
\eta_c=\sup_{(k,n_u,a)\in\mathcal D}\ \frac{\Pr\left(S_{\rm new}-u>U_T-u\mid S_{\rm new}>u\right)}{a},
\]
where the probability is computed for GPD excesses with shape $k$. Here $\mathcal D=[-0.47,0.47]\times[20,250]\times[10^{-5},0.2]$ is the region of shapes, values of $n_u$ and conditional levels covered by the numerical checks of Section~\ref{sec:lme_table_valid}. Table~\ref{tab:lme_table_core} gives coefficients at four knots from $-0.5$ to $0.5$ for the estimated shape $\widehat k_L$ and includes tail sample sizes up to 500. To check interpolation, we generated independent GPD samples at 11 shape values from $-0.47$ to $0.47$, with tail sample sizes up to 250. The value $\eta_c$ is not derived analytically. It is obtained by actual computation, and the numerical checks of Section~\ref{sec:lme_table_valid} give $\eta_c\approx0.82$. When the excesses above every threshold follow a GPD, Proposition~\ref{prop:coverage_exact} in Section~\ref{sec:lme_table_coverage} shows that
\begin{equation}
\Pr(S_{\rm new}>U_T)\leq\eta_c\,\alpha .
\label{eq:direct_bound}
\end{equation}
Since $\eta_c<1$, the interval \eqref{eq:extreme_cp_interval} with $c_\alpha=U_T$ then satisfies \eqref{eq:cp_coverage}. In this sense $U_T$ is adjusted directly for $\Pr(S_{\rm new}>c_\alpha)$, and not through the coverage of a confidence interval.

\section{Table-lookup prediction bound using LME}
\label{sec:lme_table}
\label{sec:lme_gpd}

\subsection{LME of the GPD}
\label{sec:gpd_lmom}
\label{sec:lmom_extreme_quantile}

For comparison, we obtain the MLE $(\widehat{\sigma}_M,\widehat{k}_M)$ by maximizing the GPD likelihood over $\sigma>0$ and $k<1$, subject to the support constraint. The restriction on $k$ excludes the region where the likelihood is unbounded \citep{Smith1985,Grimshaw1993,Coles2001}. Under regularity conditions, the MLE is asymptotically normal for $k<1/2$ \citep{Smith1985} and serves as a benchmark for comparison with LME.

\textit{L-moments} are linear combinations of expected order statistics \citep{Hosking1990}. They can be written in terms of the probability-weighted moments that \citet{HoskingWallis1987} used to estimate the GPD.

For $k>-1$, the first two population L-moments of the GPD are \citep{HoskingWallis1987,HoskingWallis1997}
\begin{equation}
\lambda_1
=
\frac{\sigma}{1+k},
\qquad
\lambda_2
=
\frac{\sigma}{(1+k)(2+k)},
\label{eq:gpd_population_lmom}
\end{equation}
and solving for the GPD parameters gives
\begin{equation}
k
=
\frac{\lambda_1}{\lambda_2}-2,
\qquad
\sigma
=
(1+k)\lambda_1.
\label{eq:gpd_lmom_parameters}
\end{equation}

Let $Z_{(1)}\leq\cdots\leq Z_{(n_u)}$ be the ordered excesses, with $n_u\geq2$. The first two sample L-moments are
\begin{equation}
l_1
=
\frac{1}{n_u}\sum_{i=1}^{n_u}Z_{(i)},
\qquad
l_2
=
\frac{1}{n_u}
\sum_{i=1}^{n_u}
\left(\frac{2(i-1)}{n_u-1}-1\right)Z_{(i)}.
\label{eq:sample_lmom}
\end{equation}
Replacing the population L-moments in \eqref{eq:gpd_lmom_parameters} by their sample counterparts yields the LME
\begin{equation}
\widehat{k}_L
=
\frac{l_1}{l_2}-2,
\qquad
\widehat{\sigma}_L
=
(1+\widehat{k}_L)l_1.
\label{eq:gpd_lme}
\end{equation}

These estimates are available in closed form and require no numerical optimization. At conditional level $a$, the LME of the excess quantile is $\widehat z_a=\widehat\sigma_L g_a(\widehat k_L)=l_1(1+\widehat k_L)g_a(\widehat k_L)$, where $g_a(k)=(1-a^k)/k$. Note that $q_\alpha=u+\sigma g_a(k)$.

For small $a$, the MLE of the excess quantile can occasionally become extremely large, but the LME of the excess quantile does not. It is bounded by a multiple of $l_1$ (Section~\ref{sm:lemma} of the SM). This is a useful property for extreme quantile estimation.

\subsection{Standard error of the excess quantile}
\label{sec:hp_se}
\label{sec:exact_cov}
\label{sec:finite-sample}

We measure the uncertainty of $\widehat z_a$ by its standard error. This requires the covariance matrix $\boldsymbol V=\operatorname{Cov}(\boldsymbol l)$ of $\boldsymbol l=(l_1,l_2)^\top$. The population L-moments exist for $k>-1$, but $\boldsymbol V$ requires $k>-1/2$. In this paper, we use the \textit{H\'ajek-projection estimator} of $\boldsymbol V$. It is nonparametric and requires no fitted GPD parameters. In the numerical studies of \citet{ParkSeenoiPark2026}, it was the most stable and accurate estimator, better than the exact unbiased estimator \citep{elamir2004exact}. The estimator is
\begin{equation}
\begin{aligned}
\widehat{\boldsymbol V}&=\frac{1}{n_u^2}\sum_{i=1}^{n_u}\boldsymbol w_i\boldsymbol w_i^\top,\qquad
\boldsymbol w_i=\bigl(Z_{(i)}-l_1,\;2(h_i-l_2)\bigr)^\top,\\
h_i&=\frac{1}{2(n_u-1)}\sum_{j=1}^{n_u}\left|Z_{(i)}-Z_{(j)}\right|,\qquad i=1,\ldots,n_u .
\end{aligned}
 \label{eq:hp_cov}
\end{equation}

We estimate the variance of $\widehat z_a$ by the delta method. Set $D=1/(1+\widehat k_L)+g_a'(\widehat k_L)/g_a(\widehat k_L)$. Then the gradient $\boldsymbol d$ of $\widehat z_a$ with respect to $(l_1,l_2)$ and the variance estimate are
\begin{equation}
\begin{aligned}
\boldsymbol d&=\widehat z_a\left(\frac{1}{l_1}+\frac{D}{l_2},\;-\frac{D\,l_1}{l_2^2}\right)^{\top},\\
\operatorname{se}(\widehat z_a)^2&=\boldsymbol d^\top\widehat{\boldsymbol V}\boldsymbol d.
\end{aligned}
 \label{eq:log_quantile_se}
\end{equation}
For $|\widehat k_L|<10^{-8}$, we use the limits of $g_a$ and $g_a'$ at zero.

\begin{algorithm}[!htb]
\caption{Extreme conformal prediction using the table-lookup bound}
\label{alg:lme_table}
\begin{algorithmic}[1]
\Require Training data; calibration data $\{(X_i,Y_i)\}_{i=1}^{n_{\rm cal}}$; target $\alpha$, table of $\omega$.
\Statex \vspace{-2pt}\Statex \hspace{-\algorithmicindent}\textbf{I. Training: predictor and score}
\State Fit the quantile functions $\widehat Q_{1-\alpha}(x)$ and $\widehat Q_{0.8}(x)$ on the training data, for example by linear quantile regression or by EQRN, with $\widehat Q_{1-\alpha}(x)>\widehat Q_{0.8}(x)$ throughout the prediction domain. Without covariates, they are constants.
\State Define the normalized score $\widetilde S=\{Y-\widehat Q_{1-\alpha}(X)\}/\{\widehat Q_{1-\alpha}(X)-\widehat Q_{0.8}(X)\}$.
\Statex \vspace{-2pt}\Statex \hspace{-\algorithmicindent}\textbf{II. Calibration: tail fitting and adjustment}
\State Compute the calibration scores $\widetilde S_i$. Choose $n_u$ by \eqref{eq:lme_table_rule} and set $a=\alpha(n_{\rm cal}+1)/(n_u+1)$.
\State Take $u$ as the $(n_u+1)$th largest score and obtain the $n_u$ excesses $Z_i$.
\State Compute $l_1,l_2$, the LME $(\widehat\sigma_L,\widehat k_L)$, $\widehat z_a$ and $\operatorname{se}(\widehat z_a)$ using the Hájek-projection covariance \eqref{eq:hp_cov}.
\State \textbf{Table look-up:} Obtain the four knot values $\omega_j(n_u,a)$ from the precomputed table using \eqref{eq:lme_table_interp}. Evaluate $\omega(\widehat k_L;n_u,a)$ by \eqref{eq:lme_table_omega}.
\State Construct the adjusted bound $U_T=u+\widehat z_a+\omega\operatorname{se}(\widehat z_a)$.
\Statex \vspace{-2pt}\Statex \hspace{-\algorithmicindent}\textbf{III. Prediction: return to the original scale}
\State \Return $\widehat Q_{1-\alpha}(x)+U_T\{\widehat Q_{1-\alpha}(x)-\widehat Q_{0.8}(x)\}$.
\end{algorithmic}
\end{algorithm}

\subsection{Table construction and look-up}
\label{sec:lme_table_construct}

For a threshold determined by fixing $n_u$, and with $a$ in \eqref{eq:cond_level}, we define the \textit{table-lookup prediction bound} as
\begin{equation}
U_T=u+\widehat z_a+\omega(\widehat k_L;n_u,a)\,\operatorname{se}(\widehat z_a).
\label{eq:lme_table_bound}
\end{equation}

The idea is similar to calibrating a prediction region by bootstrap \citep{Beran1990,HallPengTajvidi2002} and to correcting a plug-in prediction limit by asymptotic adjustments \citep{UekiFueda2007,FonsecaGiummoleVidoni2025}; see \citet{TianNordmanMeeker2022} for a review. \citet{FonsecaGiummoleVidoni2014} calibrated the plug-in limit by parametric bootstrap, and \citet{Vidoni2009} approximated the predictive distribution by simulation. \citet{LawlessFredette2005} obtained exact prediction limits from pivotal quantities, but exact pivots are rare, and there is none when the shape is unknown. These methods need a time-consuming bootstrap or simulation for each data set. In contrast, we compute the bound simply from the precomputed multiplier $\omega$. The multiplier depends on the estimated shape and keeps the exceedance probability below the target over a range of true shapes.

For interpolation over the shape, we represent $\omega$ by a piecewise linear function of the shape estimate:
\begin{equation}
\omega(k;n_u,a)=\sum_{j=1}^{4}\omega_j(n_u,a)\,\Lambda_j(\bar k),
\qquad \bar k=\min\{\max(k,-0.5),\,0.5\},
\label{eq:lme_table_omega}
\end{equation}
where $\Lambda_j$ are hat functions. The \textit{knots} are the shape values $\kappa_1=-0.5$, $\kappa_2=-0.1$, $\kappa_3=0.2$ and $\kappa_4=0.5$. The hat functions $\Lambda_j$ are piecewise linear, equal to one at knot $j$ and zero at the other knots. The coefficient $\omega_j(n_u,a)$ is the \textit{knot value} at knot $j$. Thus $\omega(\cdot\,;n_u,a)$ is the linear spline in $k$ that interpolates the four points $(\kappa_j,\omega_j(n_u,a))$, $j=1,\ldots,4$.

The knot values are chosen by simulation from unit-scale GPD samples, so that the bound is small while its mean exceedance probability is at most $0.8a$ over a range of true shapes. The technical details of this construction are given in Section~\ref{sm:table_details} of the SM.

Table~\ref{tab:lme_table_core} shows the knot values for four conditional levels. For a new sample with $n_u$ excesses and conditional level $a$, the knot values are obtained by bilinear interpolation in $-n_u^{-1/2}$ and $\log a$ (Section~\ref{sm:table_details} of the SM). We then evaluate \eqref{eq:lme_table_omega} at $\widehat k_L$ and use \eqref{eq:lme_table_bound}. The R code that builds the full table and an R function that computes the LME-table prediction interval from the table are available at \url{https://github.com/Pjihong/LME_ExtCP}.

\begin{table}[tbp]
\centering\footnotesize
\setlength{\tabcolsep}{2.6pt}
\caption{Knot values $\omega_j(n_u,a)$ of the table for all nine grid values of $n_u$ and four of the 14 conditional levels. The columns are the knots $\kappa_1,\ldots,\kappa_4$, given as values of the shape $k$. The full table is given in Table~\ref{tab:sm_omega_full} of the SM.}
\label{tab:lme_table_core}
\begin{tabular}{r cccc c cccc c cccc c cccc}\hline
 & \multicolumn{4}{c}{$a=10^{-1}$} & & \multicolumn{4}{c}{$a=10^{-2}$} & & \multicolumn{4}{c}{$a=10^{-3}$} & & \multicolumn{4}{c}{$a=10^{-4}$}\\
\cline{2-5}\cline{7-10}\cline{12-15}\cline{17-20}
$n_u\backslash k$ & $-0.5$ & $-0.1$ & $0.2$ & $0.5$ & & $-0.5$ & $-0.1$ & $0.2$ & $0.5$ & & $-0.5$ & $-0.1$ & $0.2$ & $0.5$ & & $-0.5$ & $-0.1$ & $0.2$ & $0.5$\\\hline
20 & 2.05 & 0.99 & 0.94 & 0.47 & & 4.91 & 4.52 & 1.76 & 1.26 & & 3.88 & 6.30 & 7.31 & 12.36 & & 1.72 & 5.63 & 47.85 & 44.05\\
30 & 1.90 & 0.82 & 1.11 & 0.48 & & 4.01 & 2.43 & 1.03 & 0.99 & & 5.12 & 4.95 & 5.49 & 2.92 & & 1.12 & 9.57 & 14.87 & 18.18\\
50 & 1.63 & 1.18 & 0.52 & 1.95 & & 2.18 & 2.25 & 0.35 & 1.22 & & 3.11 & 4.22 & 1.64 & 2.25 & & 1.71 & 8.12 & 7.62 & 4.35\\
75 & 1.86 & 1.07 & 1.08 & 0.80 & & 3.06 & 0.95 & 0.70 & 0.70 & & 3.57 & 2.12 & 1.28 & 1.89 & & 5.13 & 4.45 & 2.86 & 3.44\\
100 & 1.69 & 1.25 & 1.06 & 1.19 & & 2.55 & 0.73 & 0.83 & 0.63 & & 2.59 & 1.82 & 1.07 & 1.72 & & 3.95 & 3.23 & 2.15 & 3.46\\
150 & 1.82 & 1.40 & 1.27 & 1.62 & & 1.99 & 0.77 & 0.63 & 0.53 & & 2.86 & 1.07 & 0.97 & 1.48 & & 3.52 & 1.83 & 1.77 & 2.74\\
200 & 1.99 & 1.54 & 1.46 & 1.27 & & 1.87 & 0.79 & 0.61 & 0.50 & & 1.92 & 0.98 & 0.82 & 2.07 & & 2.66 & 1.52 & 1.50 & 3.10\\
300 & 2.18 & 1.83 & 1.72 & 1.52 & & 1.81 & 0.81 & 0.60 & 0.49 & & 1.67 & 1.11 & 0.72 & 1.21 & & 2.20 & 1.14 & 1.29 & 2.28\\
500 & 2.69 & 2.24 & 2.21 & 1.92 & & 1.75 & 0.87 & 0.70 & 0.45 & & 1.59 & 0.84 & 0.67 & 1.02 & & 1.60 & 0.92 & 1.09 & 3.11\\
\hline\end{tabular}
\end{table}

\subsection{Threshold rule and practical procedure}
\label{sec:lme_table_algorithm}

We take $n_u$ as the integer nearest to
\begin{equation}
1.2\sqrt{n_{\rm cal}},
\qquad\text{with at most } 0.05\,n_{\rm cal}.
\label{eq:lme_table_rule}
\end{equation}
Then we take $u$ as the $(n_u+1)$th largest calibration score. If this gives $a>0.2$, the largest conditional level in the table, we increase $n_u$ until $a\leq0.2$ (Section~\ref{sm:threshold_details} of the SM). The reasons for this rule are given in Section~\ref{sec:threshold_rule}.

Algorithm~\ref{alg:lme_table} summarizes the procedure of the proposed LME-table method. The algorithm always uses the \textit{normalized score}. It divides the residual $Y_i-\widehat Q_{1-\alpha}(X_i)$ in \eqref{eq:one_sided_score} by $\widehat Q_{1-\alpha}(X_i)-\widehat Q_{0.8}(X_i)$, the distance between two predicted quantiles. This distance measures the local spread of $Y$ in the upper tail:
\begin{equation}
\begin{aligned}
\widetilde S_i
&=
\frac{Y_i-\widehat Q_{1-\alpha}(X_i)}
     {\widehat Q_{1-\alpha}(X_i)-\widehat Q_{0.8}(X_i)},\\
B(x)&=\widehat Q_{1-\alpha}(x)
+U_T\left\{\widehat Q_{1-\alpha}(x)-\widehat Q_{0.8}(x)\right\},
\end{aligned}
\label{eq:ratio_score}
\end{equation}
where $U_T$ is the LME-table bound computed from $\widetilde S_1,\ldots,\widetilde S_{n_{\rm cal}}$. Thus $U_T$ is an upper bound for the normalized score, and $B(x)$ is the corresponding upper bound for $Y$ at $x$. We require the denominator to be strictly positive. Then $Y>B(X)$ holds exactly when $\widetilde S>U_T$, and the coverage results apply to the normalized scores. We call this procedure the \textit{LME-table} method, and $(y_{\min},B(x)]$ is its prediction interval for $Y$ at $x$. Without covariates, $\widehat Q_{1-\alpha}$ and $\widehat Q_{0.8}$ are constants, so the denominator of the score is a positive constant $c$. Dividing all scores by $c$ divides $U_T$ by $c$ and leaves $\widehat k_L$ unchanged (Proposition~\ref{prop:scale_equiv} of the SM). Hence the returned bound is exactly the same as with the raw score \eqref{eq:one_sided_score}. With covariates, the normalized score should be used, because the raw score mixes residuals of different scales (Section~\ref{sec:reg_score}). Shapes outside the table range, $\widehat k_L<-0.5$ or $\widehat k_L>0.5$, are treated separately in Section~\ref{sm:out_of_range} of the SM.

\section{Properties of the table-lookup bound}
\label{sec:lme_table_props}

\subsection{Numerical validation}
\label{sec:lme_table_valid}

We checked the table with independent unit-scale GPD samples in 2420 cases: 11 shapes between the grid values, ten values of $n_u$ in $[20,250]$ and 22 conditional levels in $[10^{-5},0.2]$. The largest ratio of the mean exceedance probability to $a$ was $0.824$, at $k=0.03$, $n_u=200$ and $a=10^{-5}$ (standard error $0.018$), which is close to the target $0.8$. For $a\geq10^{-4}$, the simultaneous 99\% upper confidence bound for this ratio was $0.844$. The construction of the table, its sensitivity to the knots and the grid, and further checks are given in Section~\ref{sm:valid_details} of the SM.

\subsection{Choice of the threshold}
\label{sec:threshold_rule}

The table accounts for estimation error under the GPD but not for the bias of the GPD approximation. With a fixed threshold probability level $\tau_0$, the number of excesses $n_u\approx n_{\rm cal}(1-\tau_0)$ grows linearly with $n_{\rm cal}$. The approximation bias can then dominate the estimation error for large $n_{\rm cal}$. The rule \eqref{eq:lme_table_rule} lets $n_u$ grow only like $n_{\rm cal}^{1/2}$. This choice agrees with the usual condition in the asymptotic theory of threshold excesses, namely $n_u\to\infty$ and $n_u/n_{\rm cal}\to0$ as $n_{\rm cal}\to\infty$ \citep{deHaanFerreira2006}. The first condition makes the estimation error small, and the second makes the threshold go up into the tail, so that the GPD approximation becomes accurate \citep{BalkemadeHaan1974,Pickands1975}. A fixed level $\tau_0$ satisfies the first condition but not the second. In practice this rule worked better than the fixed level $\tau_0=0.95$ (Section~\ref{sec:pi_table_sim}). The asymptotic argument for the rule, the choice of the constant $1.2$ and the intended range of the rule are given in Section~\ref{sm:threshold_details} of the SM.

\subsection{Coverage of the table-lookup bound}
\label{sec:lme_table_coverage}

As in \citet{Pasche2026}, coverage at levels below the resolution of ordinary split conformal prediction requires an adequate GPD model. Here we derive the marginal coverage of the table-lookup bound under exact and approximate GPD tails.

We use the assumption of Section~\ref{sec:cp_background} and the setting of Section~\ref{sec:direct_control}. The threshold is $u=S_{(n_{\rm cal}-n_u)}$, with $n_u$ fixed in advance by \eqref{eq:lme_table_rule}, $\zeta_u=1-F_S(u)$, and $a$ is given by \eqref{eq:cond_level}. Let $H_t$ denote the distribution of $S-t$ given $S>t$. The excess of our bound over $u$ is $T_{n_u,a}(\boldsymbol Z)=\widehat z_a+\omega\operatorname{se}(\widehat z_a)$, so $U_T=u+T_{n_u,a}(\boldsymbol Z)$.

For independent unit-scale GPD observations $W_1,\ldots,W_{n_u+1}$ with shape $k$, define
\begin{equation}
R_{n_u}(k,a)
=
\Pr\left\{W_{n_u+1}>T_{n_u,a}(W_1,\ldots,W_{n_u})\right\}.
\label{eq:table_risk}
\end{equation}
By Proposition~\ref{prop:scale_equiv} (scale equivariance), this exceedance probability does not depend on the GPD scale, and $\eta_c$ in Section~\ref{sec:direct_control} is the largest value of $R_{n_u}(k,a)/a$ over $(k,n_u,a)\in\mathcal D$.
The numerical checks in Section~\ref{sec:lme_table_valid} cover $k\in[-0.47,0.47]$, $n_u\in[20,250]$ and $a\in[10^{-5},0.2]$. Proposition~\ref{prop:coverage_exact} below uses the actual supremum $\eta_c$, and the 99\% level reported below refers only to the simulation uncertainty in checking the table.

\begin{proposition}[Finite-sample coverage for GPD tails]
\label{prop:coverage_exact}
Suppose that, for every threshold $t$, $H_t$ is a GPD with scale $\sigma(t)>0$ and shape $k(t)$ satisfying $(k(t),n_u,a)\in\mathcal D$. Then
\begin{equation}
\Pr\left(S_{\rm new}>U_T\right)
=
E\left[\zeta_u\,R_{n_u}\{k(u),a\}\right]
\leq \eta_c\,\alpha . \label{eq:coverage_exact}
\end{equation}
If $\eta_c\leq1$, then
\[
\Pr\left(S_{\rm new}\leq U_T\right)
\geq 1-\eta_c\alpha\geq1-\alpha.
\]
\end{proposition}

The proof is given in Appendix~\ref{app:coverage_proof}. The guarantee is marginal over the calibration sample and the new observation, not conditional on the observed calibration sample. In our case, the numerical checks of Section~\ref{sec:lme_table_valid} give $\eta_c\approx0.82$, with simultaneous 99\% upper bound $0.844$ for $a\geq10^{-4}$ (Section~\ref{sm:lme_table_cert} of the SM). Thus \eqref{eq:coverage_exact} gives $\Pr(S_{\rm new}>U_T)\leq0.82\alpha$ approximately, and at most $0.844\alpha$ with the simultaneous upper bound, both below $\alpha$. That is, for the combinations of GPD shape, $n_u$ and $a$ checked in Section~\ref{sec:lme_table_valid}, the LME-table bound attained the target coverage $1-\alpha$.

For approximate GPD tails, let $k(t)$ denote the shape of a GPD that approximates $H_t$. For example, $k(t)$ can be the shape of the GPD whose first two L-moments are equal to those of $H_t$. Thus $k(t)$ is a population quantity, not an estimate from data. Define the \textit{relative inflation} of the exceedance probability by
\begin{equation}
\lambda(t)
=
\frac{E_{H_t}\left[1-H_t\{T_{n_u,a}(\boldsymbol Z)\}\right]}{R_{n_u}\{k(t),a\}}-1 ,
\label{eq:risk_inflation}
\end{equation}
where the expectation is over a sample of $n_u$ independent excesses from $H_t$. The quantity $\lambda(t)$ measures the relative change in the conditional exceedance probability due to the GPD approximation. If $H_t$ is exactly a GPD with shape $k(t)$, then $\lambda(t)=0$. Since the threshold $u$ is random, we use the average of $\lambda(u)$ with weight $\zeta_u$,
\begin{equation}
\bar\lambda=\frac{E[\zeta_u\lambda(u)]}{E[\zeta_u]}.
\label{eq:lambda_bar}
\end{equation}

\begin{corollary}[Approximate GPD tails]
\label{cor:coverage_approx}
Under the sampling assumptions of Proposition~\ref{prop:coverage_exact}, suppose that $(k(t),n_u,a)\in\mathcal D$ for every threshold $t$. Then
\begin{equation}
\Pr\left(S_{\rm new}>U_T\right)\leq \eta_c\,\alpha(1+\bar\lambda),
\label{eq:coverage_approx}
\end{equation}
where $\bar\lambda$ is given by \eqref{eq:lambda_bar}.
Hence coverage is at least $1-\alpha$ when $\bar\lambda\leq1/\eta_c-1$.
\end{corollary}

Corollary~\ref{cor:coverage_approx} shows why the table targets $0.8a$ rather than $a$. The gap between $\eta_c\approx0.82$ and $1$ is a margin for the error of the GPD approximation. With $\eta_c=0.82$, coverage $1-\alpha$ holds as long as the approximation increases the conditional exceedance probability by at most $1/0.82-1\approx22\%$ on average, that is, $\bar\lambda\leq0.22$. With the upper bound $0.844$, the allowed increase is about 18\%. If the table had targeted $a$, so that $\eta_c\approx1$, there would be no such margin. Then any positive $\bar\lambda$ could make the exceedance probability larger than $\alpha$.

The actual inflation $\bar\lambda$ is generally unknown. In the simulations of Section~\ref{sec:pi_table_sim}, however, the exceedance probability of LME-table was at most $1.00\alpha$ over all 90 conditions. These conditions include the normal and lognormal scores, whose tails are only approximately GPD. Thus, in these settings, the margin in the table was large enough to absorb the error of the GPD approximation. Proposition~\ref{prop:coverage_exact} and Corollary~\ref{cor:coverage_approx} also require independent scores and a continuous $F_S$. Continuity is only approximate for sale prices with ties (Section~\ref{sec:application}).

The table is defined for $-0.5\leq k\leq0.5$ and checked for $|k|\leq0.47$. Shapes outside the table range, namely very heavy tails with $\widehat k_L<-0.5$ and short tails with $\widehat k_L>0.5$, are discussed in Section~\ref{sm:out_of_range} of the SM.

\section{Simulation studies}
\label{sec:simstudies}

\subsection{Known score distributions}
\label{sec:simulation}

In regression, the scores are computed from the base predictor $\widehat Q_{1-\alpha}(x)$ of Section~\ref{sec:cp_background}. Without covariates, the normalized score gives the same bound as the raw score (Section~\ref{sec:lme_table_algorithm}). Here we therefore skip the base predictor and draw the scores directly from six known distributions, so that the tail estimation can be examined alone. The distributions are the Pareto distribution with an exact GPD tail of shape $k=-1/4$, and Student $t_3$, $t_4$ and $t_8$ with tail shapes $k=-1/3$, $-1/4$ and $-1/8$. We also use the standard normal and standard lognormal distributions, which have $k=0$ and approach the GPD slowly.

\subsubsection{Bootstrap bounds used for comparison}
\label{sec:lmom_bootstrap}

\textit{LME-bootstrap} is the parametric bootstrap of \citet{Pasche2026} (Section~\ref{sec:ci_cutoff}) with LME refits. Holding $u$ and $\widehat\zeta_u$ fixed, we generate $n_B=1004$ samples of $n_u$ excesses from the fitted GPD and refit each sample by LME. We take $U_L$ as the empirical $(1-\alpha_2/2)$-quantile of the refitted quantile estimates $\widehat q_{\alpha_1,L}^{*}$, with the \v{S}id\'ak allocation
\begin{equation}
\alpha_1=\alpha_2=1-\sqrt{1-\alpha}.
\label{eq:lmom_sidak}
\end{equation}
MLE-bootstrap uses MLE in place of LME and gives $U_M$. We also use the nonparametric versions of both bootstraps, as in \citet{Pasche2026}. They resample the $n_{\rm cal}$ calibration scores with replacement, and in each resample they re-estimate the threshold, the exceedance proportion and the GPD.

\begin{figure}[!htbp]
\centering
\includegraphics[width=\textwidth]{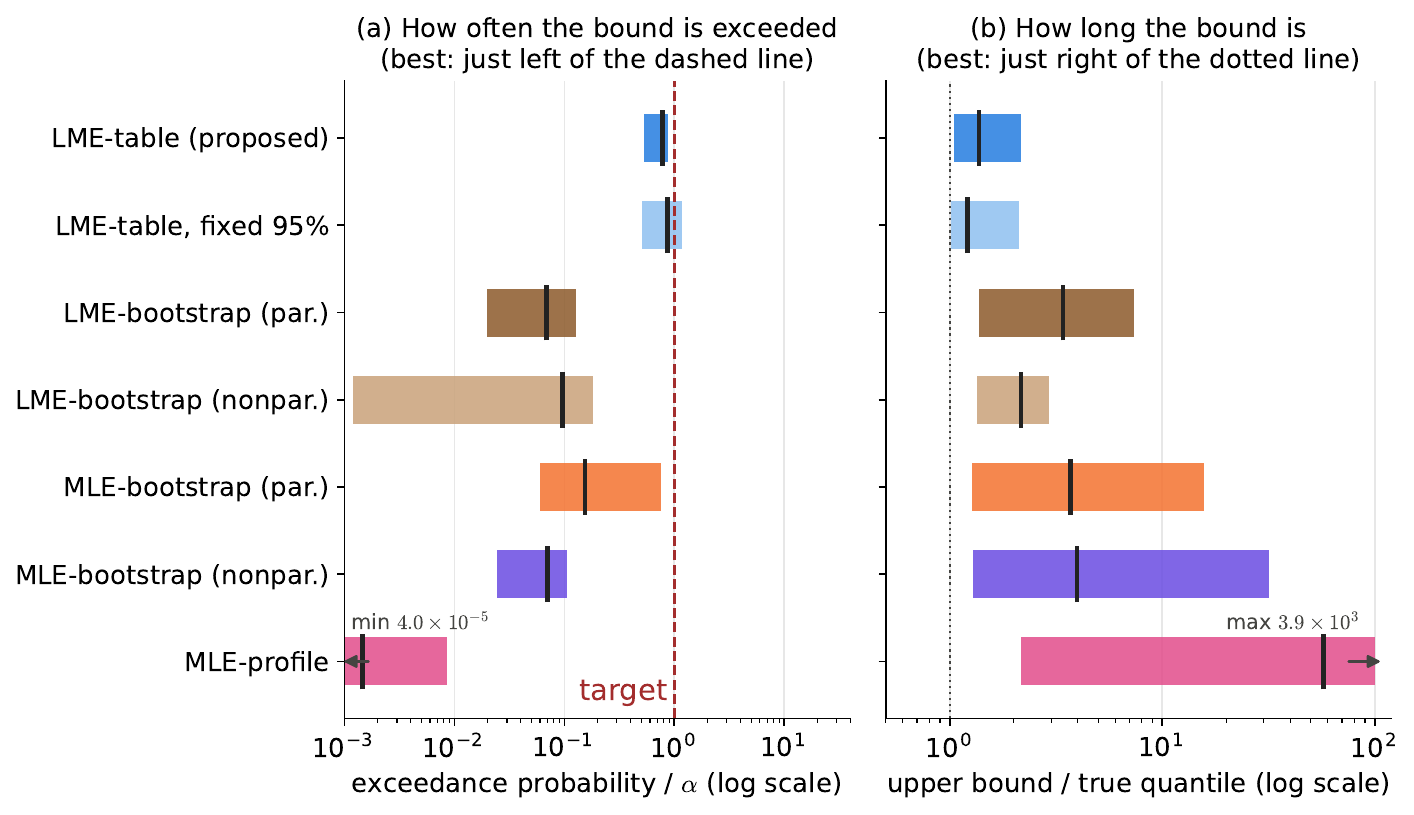}
\caption{Simulation study at $\alpha=10^{-4}$: (a) mean exceedance probability divided by $\alpha$ and (b) median bound ratio, the median of $U/q_\alpha$ over the calibration samples, where $U$ is the bound and $q_\alpha=F_S^{-1}(1-\alpha)$. Bars span the minimum to the maximum over 18 conditions (six distributions, three values of $n_{\rm cal}$), and black ticks mark the medians. ``Fixed 95\%'' uses $\tau_0=0.95$, and MLE-profile denotes Profile. The nonparametric LME-bootstrap and the two MLE-bootstraps use 500 calibration samples per condition.}
\label{fig:sim_tradeoff}
\end{figure}

\subsubsection{Table-lookup bounds for six score distributions}
\label{sec:pi_table_sim}

Following \citet{Pasche2026}, we use $n_{\rm cal}\in\{1000,3163,10000\}$, $\alpha\in\{10^{-3},10^{-3.5},10^{-4},10^{-4.5},10^{-5}\}$, and independent scores from the six distributions above. We use LME-table with the rule \eqref{eq:lme_table_rule} or with a fixed threshold level $\tau_0=0.95$. We compare it with the plug-in estimate \eqref{eq:gpd_extreme_quantile} using MLE (MLE plug-in), Profile (the profile-likelihood bound of \citet{Pasche2026}), and the parametric and nonparametric LME- and MLE-bootstraps. The design is described in detail in Section~\ref{sm:sim_details} of the SM.

Figure~\ref{fig:sim_tradeoff} summarizes the results at $\alpha=10^{-4}$, and Figures~\ref{fig:pi_table_miss} and \ref{fig:pi_table_size} of the SM show the results from all 90 conditions. For LME-table, the mean exceedance probability divided by $\alpha$ lies between 0.23 and 1.00 over the 90 conditions, with median 0.78. With the fixed level $\tau_0=0.95$, the same bound exceeds the target for four distributions, by up to 1.85 times. Thus the threshold rule is needed. Profile and the bootstrap bounds are overly conservative: their bounds are much larger than needed, and their exceedance probabilities are far below the target.

Thus LME-table is the only bound in this comparison that keeps the exceedance probability near or below the target with a bound of moderate size. Further results are given in Section~\ref{sm:lme_table} of the SM.

LME-table is also fast. For $t_4$ scores and $\alpha=10^{-4}$, one bound took about 2\,ms on a laptop at $n_{\rm cal}=1000$ and $10{,}000$. LME-bootstrap took about 15 and 30\,ms, and Profile took about 10\,ms. The parametric MLE-bootstrap took 0.9 and 1.3\,s, and the nonparametric MLE-bootstrap took 1.5 and 5.0\,s, so LME-table was about 450 to 2500 times faster than the two MLE-bootstraps (Section~\ref{sm:timing} of the SM). The table itself is computed only once.

\FloatBarrier
\subsection{Heteroscedastic regression}
\label{sec:regression}

\subsubsection{Regression model and simulation design}
\label{sec:reg_design}

We use the heteroscedastic regression design of \citet{Pasche2026}. The
covariate vector $X=(X_1,\ldots,X_{10})^\top$ is uniform on
$[-1,1]^{10}$, and
\begin{equation}
Y=\eta(X)\,\varepsilon,
\qquad
\varepsilon\mid X\sim t_{\nu(X)},
\label{eq:reg_model}
\end{equation}
where $\eta(x)=1+6\,\phi_{0.9}(x_1,x_2)$, $\phi_{0.9}$ is the bivariate
standard normal density with correlation $0.9$, and
$\nu(x)=3+7/\{1+\exp(4x_1+1.2)\}$. The degrees of freedom move from
about 10 to 3 as $x_1$ increases, so the conditional tail is heavier for
larger $x_1$. Two base predictors are used. The oracle predictor is the
true conditional quantile $Q_{1-\alpha}(x)$. The second one is the extreme quantile regression network (EQRN) of
\citet{PascheEngelke2024}, pre-trained by \citet{Pasche2026} and used
without retraining. It uses the true conditional $0.8$-quantile $Q_{0.8}(x)$ as
its intermediate quantile. This uses oracle information on the intermediate quantile.

We take $n_{\rm cal}\in\{500,1000,3000\}$, $\alpha\in\{10^{-3},10^{-4}\}$ and $R=500$ calibration samples for each setting. Here $R$ is the number of independent calibration samples drawn for each setting, that is, the number of Monte Carlo replications. LME-table uses the rule \eqref{eq:lme_table_rule}. We compare the same bounds as in Figure~\ref{fig:sim_tradeoff}.

\begin{figure}[!tbp]
\centering
\includegraphics[width=0.85\textwidth]{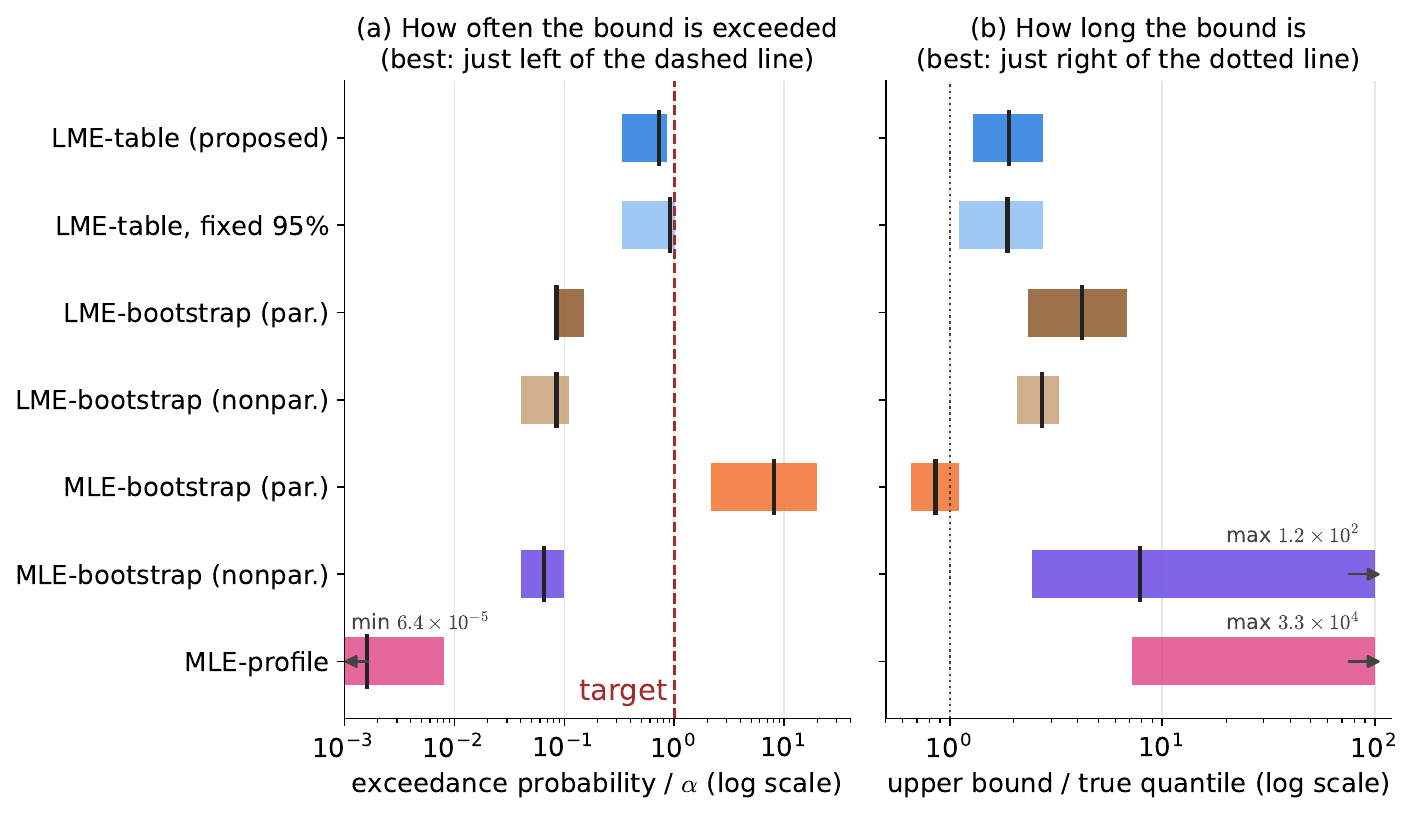}
\caption{Regression experiment at $\alpha=10^{-4}$ with normalized scores, shown as in Figure~\ref{fig:sim_tradeoff}. Bars span the six settings (two predictors, three values of $n_{\rm cal}$). Full results are in Tables~\ref{tab:sm_reg_full} and \ref{tab:sm_reg_full_oracle} of the SM.}
\label{fig:reg_tradeoff}
\end{figure}

\subsubsection{Normalized scores}
\label{sec:reg_score}

In regression, the residual $Y-\widehat Q_{1-\alpha}(x)$ usually has a different spread at different $x$. In model \eqref{eq:reg_model}, for example, the spread is proportional to $\eta(x)$, and the tail of $\varepsilon$ becomes heavier as $x_1$ increases. The score \eqref{eq:one_sided_score} puts all these residuals together. The pooled scores then need not follow a single GPD tail, and one value $U_T$ added to $\widehat Q_{1-\alpha}(x)$ cannot suit every $x$. A common remedy is to divide each residual by an estimate of the local spread, so that all scores are on a common scale \citep{Lei2018}.

We first tried the score \eqref{eq:one_sided_score} without this division (normalization). With the unnormalized score, the exceedance probability of LME-table was 1.3 to 2.5 times the target at $\alpha=10^{-4}$. The reason is as follows. Each score is a $t$ residual with 3 to 10 degrees of freedom, multiplied by $\eta(x)$ and shifted by $\widehat Q_{1-\alpha}(x)$. The scores just above the threshold come mostly from the regions with light tails, and the $t_3$ region appears only far out. Thus the tail of the scores looks light near the threshold but heavy far out, and the GPD fitted near the threshold underestimates the far tail. We therefore use the normalized score \eqref{eq:ratio_score}, which divides the residual by $\widehat Q_{1-\alpha}(x)-\widehat Q_{0.8}(x)$.

\subsubsection{Simulation results: coverage and bound size}
\label{sec:reg_results}

Figure~\ref{fig:reg_tradeoff} summarizes the results at $\alpha=10^{-4}$, where the differences are largest. The two base predictors gave similar marginal results. LME-table kept the exceedance probability between $0.33\alpha$ and $0.86\alpha$ in all twelve settings, without infinite or failed bounds. Its median bound ratios were 1.09--1.36 at $\alpha=10^{-3}$ and 1.28--2.75 at $\alpha=10^{-4}$, the smallest among the methods that met the target. Parametric MLE-bootstrap exceeded the target in ten of twelve settings, by about 20 times at $n_{\rm cal}=500$ and $\alpha=10^{-4}$. Most of its exceedance probability came from MLE fits with bounded tails (Section~\ref{sm:additional_discussion} of the SM).

The coverage target is marginal, not conditional on $X$. For EQRN at $\alpha=10^{-4}$ and $n_{\rm cal}\geq1000$, LME-table gave exceedance probabilities of $0.99\alpha$ and $1.20\alpha$ in the half $x_1>0$, versus $0.54\alpha$ and $0.51\alpha$ in the other half. This is because EQRN underestimates the heavier tail (Section~\ref{sm:reg_diag} of the SM).

\section{Application: King County housing prices}
\label{sec:application}

We apply the method to upper price predictions for 21,613 house sales in King County, Washington, from May 2014 to May 2015. The median price is \$450,000, and the maximum is \$7,700,000. Unlike the regression experiment in Section~\ref{sec:regression}, the true conditional distribution is unknown, so coverage is assessed on test sales that are not used for training or calibration.

\subsection{Data, predictor and evaluation}
\label{sec:kc_design}

We use five-fold cross-validation, in which the sales are split into test, calibration and training samples. We divide the 21,613 sales at random into five groups (folds) of about the same size, keeping sales of the same property in the same fold. Each fold in turn is the test fold, whose sales are used only to check the coverage. The next fold, in cyclic order, gives the calibration sample: 1,000 sales are drawn at random from it, and the rest of that fold is not used. The remaining three folds form the training sample, on which the base predictor is fitted. Thus one partition gives five splits, and every sale is predicted once as a test sale. We repeat this with 100 random partitions. This gives 500 splits, and each sale is predicted 100 times, so there are $100\times21{,}613=2{,}161{,}300$ test predictions. We chose these proportions of training and calibration data once and did not try other proportions. \citet{Das2026} proposed an optimal choice of these proportions in split conformal prediction, but we did not apply it here. Sale prices are often rounded, so the response is not exactly continuous, and the assumption of a continuous $F_S$ in Section~\ref{sec:lme_table_coverage} holds only approximately. All methods share the splits and the base predictor.

The base predictor uses 15 covariates. On the training sales, we fit a linear quantile regression of the log price at level $0.8$, giving $\widehat q_{0.8}(x)$. We then fit a GPD by LME to the positive training residuals $\log Y-\widehat q_{0.8}(X)$, which are about 20\% of the training sales. From this fit we obtain the excess quantile $\widehat z_p$ at the conditional level $(1-p)/\widehat\pi$, where $\widehat\pi\approx0.2$ is the proportion of positive residuals. The predicted quantiles are
\[
\widehat Q_{0.8}(x)=\exp\{\widehat q_{0.8}(x)\},\qquad
\widehat Q_{p}(x)=\exp\{\widehat q_{0.8}(x)+\widehat z_p\},
\]
and we use the normalized score \eqref{eq:ratio_score} with $1-\alpha=p$. The fitted shape of the residual tail is close to zero (median $\widehat k_L=0.006$ over the splits).

The target coverage levels are $p\in\{0.99,0.995,0.999,0.9995,0.9999\}$. We compare five bounds. Classical is ordinary split conformal prediction, which uses the empirical quantile of Section~\ref{sec:intro}, that is, the $\lceil1001p\rceil$th smallest calibration score. It is $+\infty$ when this rank exceeds 1,000. LME-table uses the threshold rule \eqref{eq:lme_table_rule}. The two LME-bootstraps and Profile use the empirical $0.95$-quantile of the calibration scores as the threshold, which gives 50 excesses, $\alpha_1=\alpha_2=1-\sqrt p$ and $n_B=1004$. We do not include the MLE-bootstraps, which were the slowest methods and performed poorly in Sections~\ref{sec:simulation} and \ref{sec:regression}.

\subsection{Results of the King County application}
\label{sec:kc_results}

\begin{table}[!htbp]
\centering\small
\caption{King County regression application: total number of exceedances over 500 splits and the median bound (million USD). The expected number is $2{,}161{,}300(1-p)$.}
\label{tab:kc_reg}
\begin{tabular}{l rrrrr}\hline
 & \multicolumn{5}{c}{$p$}\\\cline{2-6}
 & 0.99 & 0.995 & 0.999 & 0.9995 & 0.9999\\\hline
Expected number & 21{,}613 & 10{,}807 & 2{,}161 & 1{,}081 & 216\\[2pt]
\multicolumn{6}{l}{\textit{Number of exceedances}}\\
Classical & 21{,}756 & 11{,}176 & 2{,}240 & 0 & 0\\
LME-table & 18{,}416 & 9{,}019 & 1{,}621 & 767 & 104\\
LME-bootstrap (par.) & 4{,}751 & 1{,}671 & 105 & 31 & 4\\
LME-bootstrap (nonpar.) & 5{,}000 & 2{,}207 & 121 & 32 & 1\\
Profile & 2{,}512 & 332 & 4 & 2 & 0\\[2pt]
\multicolumn{6}{l}{\textit{Median bound (million USD)}}\\
Classical & 0.87 & 0.97 & 1.21 & $\infty$ & $\infty$\\
LME-table & 0.90 & 0.99 & 1.25 & 1.44 & 2.27\\
LME-bootstrap (par.) & 1.07 & 1.23 & 1.91 & 2.43 & 4.29\\
LME-bootstrap (nonpar.) & 1.06 & 1.19 & 1.66 & 2.00 & 3.27\\
Profile & 1.16 & 1.59 & 5.78 & 13.43 & 157.40\\\hline
\end{tabular}
\end{table}

Table~\ref{tab:kc_reg} shows the results. Classical gives close to the nominal number of exceedances at $p\leq0.999$, as expected, but its bound is infinite at $p=0.9995$ and $0.9999$. LME-table keeps the number of exceedances below the expected number at every level, at 0.48 to 0.85 times that number. Where Classical is finite, the LME-table bound is only 2 to 4\% higher. At $p=0.9995$ and $0.9999$, LME-table gives finite median bounds of 1.44 and 2.27 million USD. At $p=0.9999$, the 104 LME-table exceedances came from 35 distinct sales of 34 properties. For one sale, the observed price exceeded its bound in 25 of the 100 repetitions. The two LME-bootstraps are very conservative. At $p=0.9999$, they give 4 and 1 exceedances against 216 expected, and their median bounds are 1.9 and 1.4 times that of LME-table. The parametric version also varies more across splits; the 95th percentile of its median bounds is 15.4 million USD at $p=0.9999$, against 4.1 for LME-table. Profile is the most conservative: its median bound is up to about 69 times the LME-table bound. The LME shape estimates of the calibration excesses were within the checked range $[-0.47,0.47]$ of the table in 98\% of the splits.

The covariates make the bounds much shorter. With a constant base predictor, the median LME-table bound at $p=0.9999$ was 12.13 million USD (Section~\ref{sm:kc_marginal} of the SM), about five times the bound above. The coverage is marginal, however. At $p=0.9999$, the ratio of observed to expected exceedances of LME-table was 1.18 for the quarter of test sales with the lowest predicted prices and 0.11 to 0.35 for the other quarters (Section~\ref{sm:kc_reg_diag} of the SM).

\section{Discussion}
\label{sec:discussion}

Our guarantee is marginal. A training-conditional guarantee \citep{Beran1990,Vovk2012} would require the conditional exceedance probability given the calibration sample to be at most $\alpha$ with probability at least $1-\delta$ over calibration samples. A table built for such a guarantee is a topic for future research.

The choice of score is important in regression. Normalization reduces differences in conditional scale, but it cannot correct errors in the estimated tail shape. Thus, marginal coverage may hold even when coverage is poor in some covariate regions. The King County application shows such differences between price groups and regions (Section~\ref{sm:kc_reg_diag} of the SM). A better base predictor, for example one whose tail shape also varies with the covariates, or a group-wise (Mondrian) calibration \citep{Vovk2005} could reduce them. This is left for future work.

When the table cannot be used, for example when the GPD approximation is doubtful, the nonparametric LME-bootstrap is a conservative but practical alternative. In all our experiments it stayed below the target. Its median bounds at $\alpha=10^{-4}$ were at most about 3.3 times the true quantile in the simulations and 1.2 to 1.4 times the LME-table bounds in the King County application. With the same resamples, MLE refits gave much larger and less stable bounds. The percentile endpoint of the LME-bootstrap, however, has no coverage guarantee and is often much more conservative than needed.

For nonexchangeable observations, both calibration and tail estimation need modification. A natural extension, following weighted conformal prediction \citep{Tibshirani2019,Barber2023}, would use L-moments computed from a weighted empirical distribution.

\section{Conclusion}
\label{sec:conclusion}

We propose a table-lookup method for extreme conformal prediction with few tail observations, based on LME. A single precomputed table serves all data sets, and the adjustment of the prediction bound requires no bootstrap, so the bound is computed quickly. The bound attains the target coverage for GPD tails, and the margin in the table allows an inflation of about 20\% for approximate GPD tails (Section~\ref{sec:lme_table_coverage}). We checked the bound in 2,420 exact-GPD settings, with true shapes $k$ from $-0.47$ to $0.47$, tail sample sizes $n_u$ from 20 to 250, and conditional levels $a$ from $10^{-5}$ to $0.2$. In the simulations, it gave the shortest intervals among the compared methods that met the target. In the application, it gave finite bounds where ordinary split conformal prediction could not. We recommend it when few excesses are available and the GPD approximation is adequate.

\begingroup
	\renewcommand{\baselinestretch}{1.0}\footnotesize

	\subsection*{Funding}
	Jihong Park's research was supported by the BK21 FOUR (Fostering Outstanding Universities for Research, No.~5120200913674), 
	funded by the Ministry of Education (MOE, Korea) and the National Research Foundation of Korea (NRF), and by the National Research Foundation of
	Korea (NRF) grant funded by the Korea government (MSIT) (No.~RS-2026-25499038).
	Shin's work was supported by Basic Science Research Program through the National Research Foundation of Korea (NRF) funded by the Ministry of Education (RS-2025-25436608).

	\subsection*{Competing interests}
	The authors declare no potential conflicts of interest.
	
	\subsection*{Data and Code availability}
	Research materials are maintained at
\url{https://github.com/Pjihong/LME_ExtCP}.
The data-access reference for the King County housing data is
\url{https://www.kaggle.com/datasets/astronautelvis/kc-house-data}.

	\subsection*{Supplementary Information}
	The SM gives the derivations, the construction and checks of the table, the treatment of shapes outside the table range, and additional simulation, regression and King County results.
	
	\subsection*{ORCID}
	Jihong Park: 0009-0003-3191-9968 \\ 
	Yire Shin: 0000-0003-1297-5430, ~ Jeong-Soo Park: 0000-0002-8460-4869
	
	\subsection*{Author Contributions}
	All authors contributed to the study design and conception, as well as to data collection,  computing, and analysis. The draft of the manuscript was written by the first and the last authors, and the other authors provided comments on earlier versions.
	
    \subsection*{Declaration of generative AI use}

    The authors used ChatGPT (OpenAI) and Claude (Anthropic) for language editing and code development, and for help with derivations and the numerical checks of the table. The authors checked all results and take full responsibility for the content.

\endgroup

\appendix
\section{Proofs of the coverage results}
\label{app:coverage_proof}

This appendix proves Proposition~\ref{prop:coverage_exact} and
Corollary~\ref{cor:coverage_approx}. The notation is that of
Section~\ref{sec:lme_table_coverage}. An absolute-error bound, which we do not use, is discussed in Section~\ref{sm:coverage_abs} of the SM.

\paragraph{Proof of Proposition~\ref{prop:coverage_exact}.}
Since $F_S$ is continuous, $F_S(S_1),\ldots,F_S(S_{n_{\rm cal}})$ are
independent uniform random variables, and $F_S(u)$ is their $(n_{\rm
cal}-n_u)$th order statistic. Hence $F_S(u)\sim\mathrm{Beta}(n_{\rm
cal}-n_u,n_u+1)$, so that $\zeta_u\sim\mathrm{Beta}(n_u+1,n_{\rm
cal}-n_u)$ and $E[\zeta_u]=(n_u+1)/(n_{\rm cal}+1)$.

Conditional on $u=t$, the $n_u$ largest scores minus $t$ have the joint
law of the order statistics of $n_u$ independent draws from $H_t$, by the
Markov property of order statistics. For example, when $F_S$ has a density $f$,
their conditional joint density on $0<z_1<\cdots<z_{n_u}$
is
\[
\frac{n_u!\prod_{i=1}^{n_u} f(t+z_i)}{\{1-F_S(t)\}^{n_u}}.
\]
The statistic
$T_{n_u,a}$ is symmetric in its arguments, so the ordering does not
matter.

The new score is independent of the calibration sample, and $U_T\geq u$
because $T_{n_u,a}\geq0$, since $\widehat z_a>0$ and all knot values of $\omega$ are positive. Therefore
\[
\begin{aligned}
\Pr(S_{\rm new}>U_T)&=E\left[1-F_S(U_T)\right]\\
&=E\left[\zeta_u\left\{1-H_u\left(T_{n_u,a}(\boldsymbol Z)\right)\right\}\right]\\
&=E\left[\zeta_u\,r(u)\right],
\end{aligned}
\]
with $r(t)=E[1-H_t\{T_{n_u,a}(\boldsymbol Z)\}\mid u=t]$. If $H_t$ is a
GPD with scale $\sigma(t)$ and shape $k(t)$, then, given $u=t$,
$\boldsymbol Z$ has the law of $\sigma(t)\boldsymbol W$, where
$\boldsymbol W$ is a unit-scale GPD sample with shape $k(t)$.
The scale equivariance of the bound (Proposition~\ref{prop:scale_equiv} of the SM) and the GPD scale relation give
\[
\begin{aligned}
T_{n_u,a}(\sigma\boldsymbol W) &= \sigma T_{n_u,a}(\boldsymbol W),\\
1-H_t(\sigma x) &= 1-G_{1,k(t)}(x),
\end{aligned}
\]
where $G_{1,k}$ denotes the GPD cdf \eqref{eq:gpd} with $\sigma=1$ and shape $k$. Hence $r(t)=R_{n_u}\{k(t),a\}\leq\eta_c
a$. Using the beta mean and the definition of $a$, we obtain
\[
\Pr(S_{\rm new}>U_T)\leq\eta_c a E[\zeta_u]=\eta_c\alpha,
\]
which is \eqref{eq:coverage_exact}. \hfill$\square$

\paragraph{Proof of Corollary~\ref{cor:coverage_approx}.}
By the same steps, $\Pr(S_{\rm new}>U_T)=E[\zeta_u r(u)]$, and by
the definition \eqref{eq:risk_inflation},
$r(t)=R_{n_u}\{k(t),a\}\{1+\lambda(t)\}$, where $1+\lambda(t)\geq0$. Bounding $R_{n_u}$ by $\eta_c a$
and using \eqref{eq:lambda_bar} gives
\[
\begin{aligned}
\Pr(S_{\rm new}>U_T)&\leq\eta_c a\,E[\zeta_u\{1+\lambda(u)\}]\\
&=\eta_c a\,E[\zeta_u](1+\bar\lambda)=\eta_c\alpha(1+\bar\lambda).\qquad\square
\end{aligned}
\]

\begin{center}
  {\Large\bfseries Supplementary Material for\\[4pt]
  ``Learning from Few Extremes: Conformal Prediction Using L-Moments''\par}
\end{center}
\vspace{1em}

\noindent This Supplementary Material contains proofs and derivations,
the construction and checks of the table, and additional results for the
simulations, the regression experiment and the King County data. Section, equation, figure and table numbers without the prefix S refer
to the main paper. As in the main paper, GPD, MLE, LME, PWM and EQRN denote the
generalized Pareto distribution, maximum likelihood estimation, L-moment
estimation, probability-weighted moment and extreme quantile regression
network. Some sections and figures use the conventional shape $\xi=-k$
and write $m$ for the number of excesses $n_u$.

\section{Exceedance probability of the plug-in estimate}
\label{sm:plugin}

This section gives the result used in Section~\ref{sec:gpd_extreme_cp} of the main paper. Let $\boldsymbol S=(S_1,\ldots,S_{n_{\rm cal}})$ be the calibration scores, and let $\widehat q_\alpha$ be any estimate of $q_\alpha=F_S^{-1}(1-\alpha)$ computed from $\boldsymbol S$. Write $\bar F_S=1-F_S$ for the survival function and $f_S$ for the density of $S$.

\begin{proposition}[Plug-in estimate]
\label{prop:sm_plugin}
Suppose that $S_{\rm new}$ is independent of $\boldsymbol S$ and has the continuous distribution $F_S$. Then
\begin{equation}
\Pr(S_{\rm new}>\widehat q_\alpha)
=E\left[\Pr(S_{\rm new}>\widehat q_\alpha\mid\boldsymbol S)\right]
=E\left[\bar F_S(\widehat q_\alpha)\right].
\label{eq:sm_plugin_exceed}
\end{equation}
Suppose further that $f_S$ is nonincreasing on an interval $I=[x_0,\infty)$ with $q_\alpha\in I$, that $\Pr(\widehat q_\alpha\in I)=1$, and that $E|\widehat q_\alpha|<\infty$. Then
\begin{equation}
\Pr(S_{\rm new}>\widehat q_\alpha)\geq\alpha-f_S(q_\alpha)\left(E\left[\widehat q_\alpha\right]-q_\alpha\right).
\label{eq:sm_plugin_tangent}
\end{equation}
In particular, $\Pr(S_{\rm new}>\widehat q_\alpha)\geq\alpha$ if $E[\widehat q_\alpha]\leq q_\alpha$. Suppose, in addition, that $f_S$ is strictly decreasing on $I$ up to the upper endpoint of $F_S$ and that $\widehat q_\alpha$ is not almost surely equal to $q_\alpha$. Then the inequality is strict, so even an unbiased estimate gives $\Pr(S_{\rm new}>\widehat q_\alpha)>\alpha$.
\end{proposition}

\begin{proof}
The first equality in \eqref{eq:sm_plugin_exceed} is the law of total probability. Given $\boldsymbol S$, the estimate $\widehat q_\alpha$ is a fixed number. Since $S_{\rm new}$ is independent of $\boldsymbol S$, its conditional distribution given $\boldsymbol S$ is still $F_S$. Hence $\Pr(S_{\rm new}>\widehat q_\alpha\mid\boldsymbol S)=\bar F_S(\widehat q_\alpha)$, which gives the second equality.

On $I$, the derivative of $\bar F_S$ is $-f_S$. Beyond the upper endpoint of $F_S$, if it is finite, $f_S=0$. Since $f_S$ is nonincreasing and nonnegative on $I$, the derivative $-f_S$ is nondecreasing on $I$, so $\bar F_S$ is convex on $I$. A convex function lies above its tangent line. The tangent line of $\bar F_S$ at $q_\alpha$ is $\bar F_S(q_\alpha)-f_S(q_\alpha)(x-q_\alpha)$, and $\bar F_S(q_\alpha)=\alpha$. Therefore
\[
\bar F_S(x)\geq\alpha-f_S(q_\alpha)(x-q_\alpha),\qquad x\in I.
\]
Putting $x=\widehat q_\alpha$, which lies in $I$ with probability one, and taking expectations gives \eqref{eq:sm_plugin_tangent} by \eqref{eq:sm_plugin_exceed}. If $E[\widehat q_\alpha]\leq q_\alpha$, the right side of \eqref{eq:sm_plugin_tangent} is at least $\alpha$.

If $f_S$ is strictly decreasing on $I$ up to the upper endpoint, $\bar F_S$ is strictly convex there, and the tangent inequality is strict for $x\neq q_\alpha$. When $\widehat q_\alpha\neq q_\alpha$ with positive probability, the expectation of the difference between the two sides is then positive, and the inequality in \eqref{eq:sm_plugin_tangent} is strict.
\end{proof}

The interval $I$ is the part of the upper tail where the density decreases. For a GPD tail above $u$ with $k<1$, the density decreases on the whole support, so $I$ can start at $u$. The condition $\Pr(\widehat q_\alpha\in I)=1$ then holds whenever $\widehat q_\alpha\geq u$, which is the case for the GPD plug-in estimate \eqref{eq:gpd_extreme_quantile} with $\alpha<\widehat\zeta_u$.

\section{Scale equivariance of the table-lookup bound}
\label{sm:scale_equiv_proof}

\begin{proposition}[Scale equivariance of the table-lookup bound]
\label{prop:scale_equiv}
Let $Z_i=\sigma W_i$, $i=1,\ldots,n_u$, where $\sigma>0$ and
$W_1,\ldots,W_{n_u}$ are i.i.d.\ from the GPD in \eqref{eq:gpd} with scale
$1$ and shape $k$, and let $G_{\sigma,k}$ be the GPD distribution function. Write $T_{n_u,a}(\boldsymbol Z)=U_T(\boldsymbol Z)-u$ for the excess of \eqref{eq:lme_table_bound} over $u$. Then, for every $a\in(0,1)$,
\begin{equation}
T_{n_u,a}(\boldsymbol Z)=\sigma\,T_{n_u,a}(\boldsymbol W),
\qquad
1-G_{\sigma,k}\{T_{n_u,a}(\boldsymbol Z)\}=1-G_{1,k}\{T_{n_u,a}(\boldsymbol W)\}.
\label{eq:scale_free_miss}
\end{equation}
Hence the mean exceedance probability $E[1-G_{\sigma,k}\{T_{n_u,a}(\boldsymbol Z)\}]$ depends only on
$(k,n_u,a)$.
\end{proposition}

Under the setting of Proposition~\ref{prop:scale_equiv}, each component of the bound scales as follows:
\begin{equation}
\begin{gathered}
l_r(\boldsymbol Z)=\sigma\,l_r(\boldsymbol W)\ (r=1,2),\qquad
\widehat k_L(\boldsymbol Z)=\widehat k_L(\boldsymbol W),\\
\widehat z_a(\boldsymbol Z)=\sigma\,\widehat z_a(\boldsymbol W),\qquad
\widehat{\boldsymbol V}(\boldsymbol Z)=\sigma^2\,\widehat{\boldsymbol V}(\boldsymbol W),\\
\operatorname{se}\{\widehat z_a(\boldsymbol Z)\}=\sigma\operatorname{se}\{\widehat z_a(\boldsymbol W)\},\qquad
U_T(\boldsymbol Z)-u=\sigma\{U_T(\boldsymbol W)-u\},
\end{gathered}
\label{eq:scale_equiv}
\end{equation}

The sample L-moments $l_1$, $l_2$ and the quantities $h_i$ in
Section~\ref{sec:exact_cov} are homogeneous of degree one in the data. Thus they are multiplied by $\sigma$, and $\widehat{\boldsymbol V}$ in \eqref{eq:hp_cov} is multiplied by $\sigma^2$. The ratio $\widehat k_L=l_1/l_2-2$ is unchanged,
so $\widehat z_a=l_1(1+\widehat k_L)g_a(\widehat k_L)$ is multiplied by
$\sigma$. Since $\widehat z_a$ is homogeneous of degree one in $(l_1,l_2)$, its gradient $\boldsymbol d$ in \eqref{eq:log_quantile_se} is
unchanged, so $\operatorname{se}(\widehat z_a)^2=\boldsymbol d^\top\widehat{\boldsymbol V}\boldsymbol d$
is multiplied by $\sigma^2$. Since $\omega$ depends on the data only through
$\widehat k_L$, \eqref{eq:lme_table_bound} gives
$U_T(\boldsymbol Z)-u=\sigma\{U_T(\boldsymbol W)-u\}$, and
the second identity in \eqref{eq:scale_free_miss} follows from $G_{\sigma,k}(\sigma x)=G_{1,k}(x)$
in \eqref{eq:gpd}.
$\square$

\section{Range of the sample L-moment estimates}
\label{sm:lemma}

This section supplements Section~\ref{sec:gpd_lmom}.

Lemma~\ref{lem:lme_shape_range} shows that $0<l_2<l_1$ when the excesses are strictly positive and not all equal. It follows that $\widehat k_L>-1$ and $\widehat\sigma_L>0$, so the fitted GPD has a finite mean. However, there is no upper bound on $\widehat k_L$. When $\widehat k_L>0$, the fitted upper endpoint $\widehat\sigma_L/\widehat k_L$ may lie below the largest observed excess. We do not impose a support correction.

Let $\widehat q_{\alpha,L}$ and $\widehat q_{\alpha,M}$ denote the extreme quantile estimators obtained by substituting the LME and MLE, respectively, into \eqref{eq:gpd_extreme_quantile}, with $\widehat\zeta_u=n_u/n_{\rm cal}$. The conditional level $a$ was defined in Section~\ref{sec:direct_control}. For the population quantile, $a=\alpha/\zeta_u$; for the plug-in estimator, we use $a=\alpha/\widehat\zeta_u$. Our bound uses $a=\alpha(n_{\rm cal}+1)/(n_u+1)$ in \eqref{eq:cond_level}. With $g_a(k)=(1-a^k)/k$, we have $q_\alpha=u+\sigma g_a(k)$. For small $a$, a strongly negative shape estimate can produce a very large MLE quantile estimate, because for fixed $\widehat\sigma_M$ the excess quantile grows without bound as $\widehat k_M\to-\infty$. The LME does not have this problem. Since $\widehat\sigma_L=(1+\widehat k_L)l_1$ and $\widehat k_L>-1$, the LME excess quantile satisfies $0<\widehat q_{\alpha,L}-u\leq c(a)\,l_1$ with $c(a)=\sup_{k>-1}(1+k)g_a(k)<\infty$. For example, $c(0.002)\approx36$ (Proposition~\ref{prop:lme_quantile_bound} below).

\begin{lemma}[Range of the sample L-moment estimates]
\label{lem:lme_shape_range}
Let $m=n_u\geq2$ and let $Z_1,\ldots,Z_m$ be strictly positive and not all equal.
Then $0<l_2<l_1$. The estimates in \eqref{eq:gpd_lme} satisfy
$\widehat k_L>-1$, $\widehat\xi_L=-\widehat k_L<1$, and
$\widehat\sigma_L>0$.
\end{lemma}
\begin{proof}
The second sample L-moment has the pairwise representation
\[
 l_2=\frac{1}{2\binom{m}{2}}\sum_{i<j}|Z_i-Z_j|.
\]
At least one pair differs, so $l_2>0$. Strict positivity gives
$|Z_i-Z_j|<Z_i+Z_j$, while
$\binom{m}{2}^{-1}\sum_{i<j}(Z_i+Z_j)=2l_1$. Thus $l_2<l_1$.
Substitution into \eqref{eq:gpd_lme} gives the three inequalities.
\end{proof}

The fitted GPD consequently has a finite mean. The same statement applies
to every refit whose excesses satisfy the lemma's conditions. It is not a
two-sided constraint on shape. For example, with $Z_1=1$ and
$Z_2=1+\varepsilon$, the estimate is
$\widehat\xi_L=1-2/\varepsilon$, which tends to minus infinity as
$\varepsilon$ decreases to zero. Nor does the lemma bound the size of
an extrapolated quantile, which also depends on the fitted scale.
The lemma also does not impose the likelihood support constraint on every
observation. When $\widehat\xi_L<0$, the fitted upper endpoint
$-\widehat\sigma_L/\widehat\xi_L$ can lie below an observed excess.
We do not introduce a support correction after observing the results.

The lemma gives the following bound for the LME excess quantile, which Section~\ref{sec:gpd_lmom} of the main paper summarizes. Here $\widehat q_{\alpha,L}$, $g_a$ and the conditional level $a$ are as defined there.

\begin{proposition}[Bounded L-moment quantile estimates]
\label{prop:lme_quantile_bound}
Suppose the $n_u\geq2$ excesses are strictly positive and not all equal. For $a=\alpha/\widehat\zeta_u\in(0,1)$,
\begin{equation}
\begin{aligned}
0&<\widehat q_{\alpha,L}-u\leq c(a)\,l_1,\\
c(a)&=\sup_{k>-1}(1+k)\,g_a(k)<\infty,
\end{aligned}
\label{eq:lme_quantile_bound}
\end{equation}
where $g_a(0)=-\log a$ by continuity. The same bound holds for every bootstrap refit in Section~\ref{sec:lmom_bootstrap} of the main paper, with $l_1$ replaced by the sample mean $l_1^*$ of the simulated excesses. Moreover, with $E^*$ and $\Pr^*$ the expectation and the probability under the fitted GPD,
\begin{equation}
\begin{aligned}
E^*\left[\widehat q^{\,*}_{\alpha,L}-u\right]&\leq c(a)\,l_1,\\
\Pr\nolimits^*\left\{\widehat q^{\,*}_{\alpha,L}-u>\frac{c(a)\,l_1}{\beta}\right\}&\leq\beta
\quad\text{for every }\beta\in(0,1).
\end{aligned}
\label{eq:lme_boot_bound}
\end{equation}
\end{proposition}

\begin{proof}
By \eqref{eq:gpd_lme}, $\widehat\sigma_L=(1+\widehat k_L)l_1$, so $\widehat q_{\alpha,L}-u=l_1(1+\widehat k_L)g_a(\widehat k_L)$. The function $(1+k)g_a(k)$ is positive and continuous on $(-1,\infty)$. It tends to $0$ as $k\downarrow-1$, to $-\log a$ as $k\to0$, and to $1$ as $k\to\infty$, so $c(a)$ is finite. Lemma~\ref{lem:lme_shape_range} gives $\widehat k_L>-1$, which proves \eqref{eq:lme_quantile_bound}. Excesses simulated from a fitted GPD are almost surely positive and distinct, so the same argument applies to every refit. The fitted GPD has mean $\widehat\sigma_L/(1+\widehat k_L)=l_1$, which is finite because $\widehat k_L>-1$. Hence $E^*[l_1^*]=l_1$, and Markov's inequality gives the last statement.
\end{proof}

For example, $c(0.002)\approx36$. No comparable bound follows from the MLE formulas. For fixed $\widehat\sigma_M$, the estimated excess quantile grows without bound as $\widehat k_M\to-\infty$. A few bootstrap refits with strongly negative shape estimates can therefore produce very large upper bounds.

\section{Exact covariance of the sample L-moments}
\label{app:exact_lmom_cov}

Section~\ref{sec:hp_se} of the main paper uses the following result.

\begin{proposition}[Exact covariance of the first two sample L-moments under the GPD]
\label{prop:exact_cov}
For an i.i.d.\ sample of size $n_u\geq2$ from the GPD in \eqref{eq:gpd} of the main paper,
with $\sigma>0$ and $k>-1/2$,
\begin{equation}
\operatorname{Var}(l_1)
=
\frac{\sigma^2}
{n_u(1+k)^2(1+2k)},
\label{eq:var_l1_exact}
\end{equation}
\begin{equation}
\operatorname{Cov}(l_1,l_2)
=
\frac{\sigma^2(1-k)}
{n_u(1+k)^2(2+k)(1+2k)},
\label{eq:cov_l1_l2_exact}
\end{equation}
and
\begin{equation}
\operatorname{Var}(l_2)
=
\frac{
	\sigma^2
	\{2k^3n_u-2k^3-k^2n_u+5k^2-2kn_u+8k+4n_u-2\}
}
{
	n_u(n_u-1)(1+k)^2(2+k)^2(1+2k)(3+2k)
}.
\label{eq:var_l2_exact}
\end{equation}
\end{proposition}

The formulas follow from the U-statistic representation of the sample L-moments \citep{elamir2004exact} applied to the GPD quantile function $Q(v)=(\sigma/k)\{1-(1-v)^k\}$. The algebra is lengthy and is omitted. For $k=0$ the formulas reduce to the exponential case; for example, $\operatorname{Var}(l_1)=\sigma^2/n_u$.

\section{Table-lookup LME bound}
\label{sm:lme_table}

\subsection{Numerical construction and validation}
\label{sm:valid_details}

This subsection gives the details of Section~\ref{sec:lme_table_valid} of the main paper.

The shape grid starts at $-0.48$ because the variance of $l_1$ is finite only for $k>-1/2$. Its upper end, $0.5$, covers the bounded tails considered here. The exact grid and conditional levels, the sensitivity checks and the validation details are given in Section~\ref{sm:lme_table}.

The sensitivity of the table to the knots and the grid is checked in Section~\ref{sm:lme_table_sens}.

To control the Monte Carlo error, we use $2\times10^4$ unit-scale GPD samples for each pair $(k,n_u)$, shared across all levels $a$. The constraint is evaluated on these samples, so the population ratio of the mean exceedance probability to $a$ can exceed $0.8$ even at the grid values. Using independent samples, we checked 2420 cases to assess both Monte Carlo error and interpolation: 11 shapes between grid values, ten tail sample sizes and 22 levels. The largest ratio was $0.824$ with both $n_u$ and $a$ on the grid and $0.803$ with both interpolated. 

The overall maximum was $0.824$ at $k=0.03$, $n_u=200$ and $a=10^{-5}$ (standard error $0.018$). It was the only case above $0.82$, that is, 0.04\% of the cases. For $a\geq10^{-4}$, the largest estimate was $0.817$, and we repeated the cases with large Monte Carlo standard errors. The resulting simultaneous upper bound at the 99\% level is $0.844$. It bounds the ratios at the checked cases, which we use to estimate $\eta_c$ over the domain $\mathcal D$ (Section~\ref{sec:lme_table_coverage}).

The adjustment can produce large bounds for small $n_u$ and $a$. At $n_u=25$ and $a=10^{-4}$, the median of $U_T-u$ was 2.6 to 14.5 times the true excess quantile. Although $\widehat z_a$ is bounded by a multiple of $l_1$ (Section~\ref{sec:gpd_lmom}) and $\omega$ is bounded by the finite table, the standard error $\operatorname{se}(\widehat z_a)$ can be large. Thus these properties do not give a deterministic bound for $U_T$ in terms of $l_1$ alone.

\subsection{Further details for Section~\ref{sec:pi_table_sim} of the main paper}
\label{sm:sim_details}

Following \citet{Pasche2026}, we use $n_{\rm cal}\in\{1000,3163,10000\}$
and $\alpha\in\{10^{-3},10^{-3.5},10^{-4},$ $10^{-4.5},10^{-5}\}$.
Independent scores are drawn from six distributions: Pareto (exact GPD tail,
$k=-1/4$), Student $t_3$, $t_4$, $t_8$, standard normal and standard lognormal.
Their second-order parameters $\rho$ are $-\infty$, $-2/3$, $-1/2$, $-1/4$,
$0$ and $0$, respectively. No base predictor is involved, and the exceedance
probability of a bound $U$ is $1-F_S(U)$. Each setting uses 2,000 calibration
samples for the comparison bounds, 500 for the nonparametric LME-bootstrap and the two MLE-bootstraps, and 1,000 for LME-table (10,000 for $t_8$,
to reduce the Monte Carlo error near the target).

We compare LME-table with two threshold choices, MLE plug-in, Profile, and the parametric and nonparametric LME- and MLE-bootstraps. LME-table uses \eqref{eq:lme_table_bound} with
\eqref{eq:lme_table_rule}, or with a fixed threshold level $\tau_0=0.95$.
MLE plug-in uses the MLE quantile without adjustment. Profile follows
\citet{Pasche2026}, using a profile-likelihood upper bound for $q_{\alpha_1}$
and a nonparametric bootstrap when the profile does not cross its cutoff.
LME-bootstrap follows Section~\ref{sec:lmom_bootstrap}. The confidence-bound
methods use \eqref{eq:lmom_sidak}, with $n_B=1004$ for LME-bootstrap.
All comparison methods use the threshold rule \eqref{eq:lme_table_rule}.

For LME-table, only one of the 90 conditions has a ratio of the mean exceedance probability to $\alpha$ above 0.95. The largest value, 1.00 with Monte Carlo SE 0.04, is for $t_8$ at $n_{\rm cal}=3163$ and $\alpha=10^{-5}$. This agrees with $|\rho|<1/2$ for $t_8$, for which the threshold rule does not remove the bias asymptotically. With the fixed level $\tau_0=0.95$, the bound exceeds the target for $t_3$, $t_4$, $t_8$ and the normal distribution, mostly at $\alpha\leq10^{-4.5}$. The ratio reaches 1.27 for $t_4$, 1.81 for $t_8$ and 1.85 for the normal distribution at $n_{\rm cal}=10000$ and $\alpha=10^{-5}$. For the Pareto distribution, which has no approximation bias, both rules stay below 0.85. Thus the margin given by the target $0.8a$ alone does not correct a growing bias. The ratio for parametric LME-bootstrap lies between 0.016 and 0.59, with median 0.09.

We use the median bound ratio to describe typical size without undue influence from a few very large bounds. At $n_{\rm cal}=1000$ and $\alpha=10^{-5}$, the median bound ratio of LME-table is between 2.8 and 4.5, because 38 excesses are used to extrapolate to a conditional level of about $2.6\times10^{-4}$. The largest value of $U_T/q_\alpha$ over all samples is below 100 in every condition. The Profile medians remain between 6.6 and 121 at $n_{\rm cal}=10000$ and $\alpha=10^{-5}$. The median bound ratio of LME-bootstrap relative to LME-table has median 2.3 over the conditions and grows as $\alpha$ decreases.

\begin{figure}[tbp]
\centering
\includegraphics[width=0.9\textwidth]{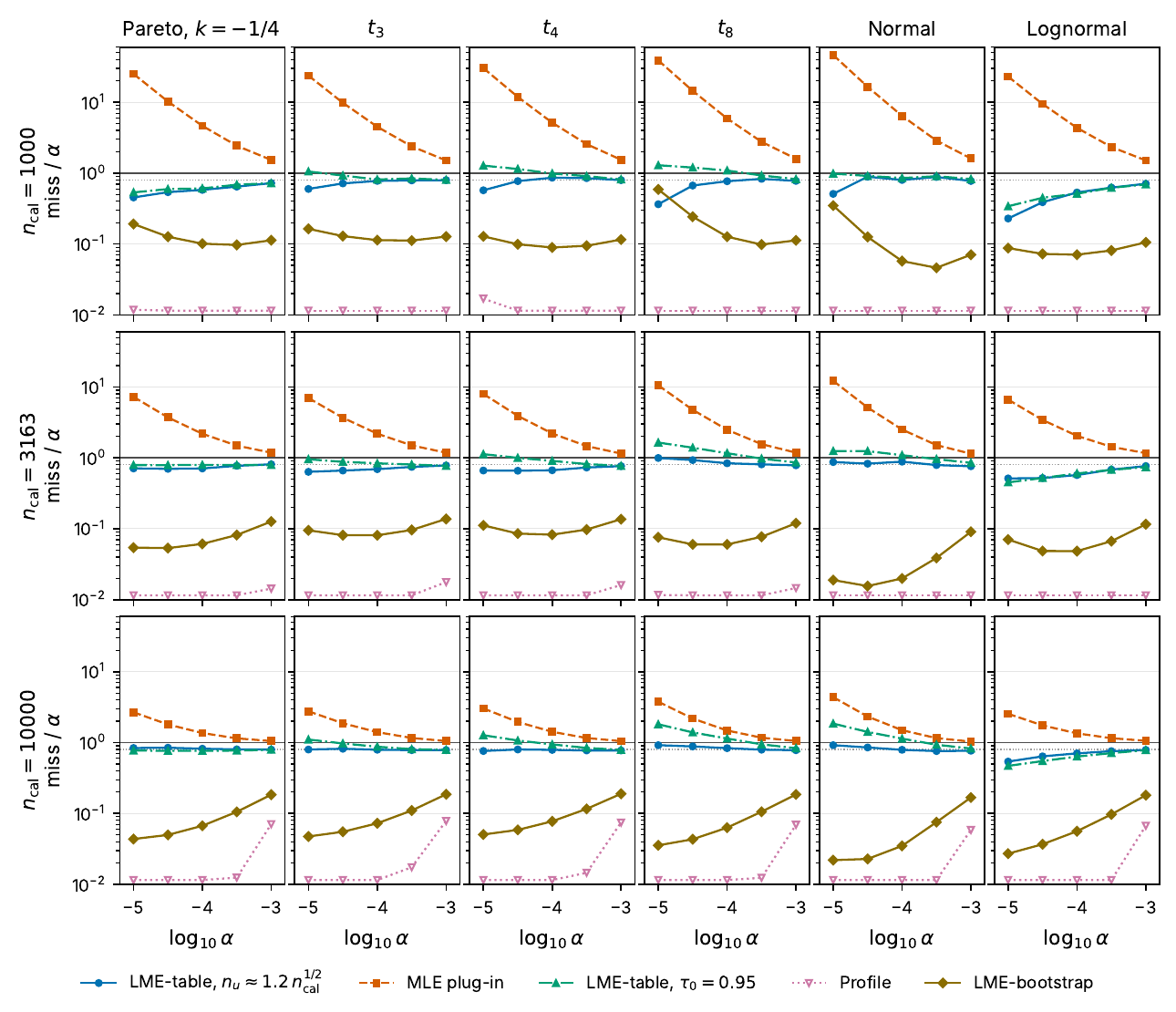}
\caption{Mean exceedance probability divided by $\alpha$ for six score distributions (columns) and three calibration sizes (rows). Each condition uses 2,000 calibration samples for comparison bounds, 500 for the nonparametric LME-bootstrap and the two MLE-bootstraps, and 1,000 for LME-table ($10^4$ for $t_8$). Solid and dotted lines mark 1 and 0.8, respectively. Profile values below 0.01 appear at the lower edge.}
\label{fig:pi_table_miss}
\end{figure}

\begin{figure}[tbp]
\centering
\includegraphics[width=0.72\textwidth]{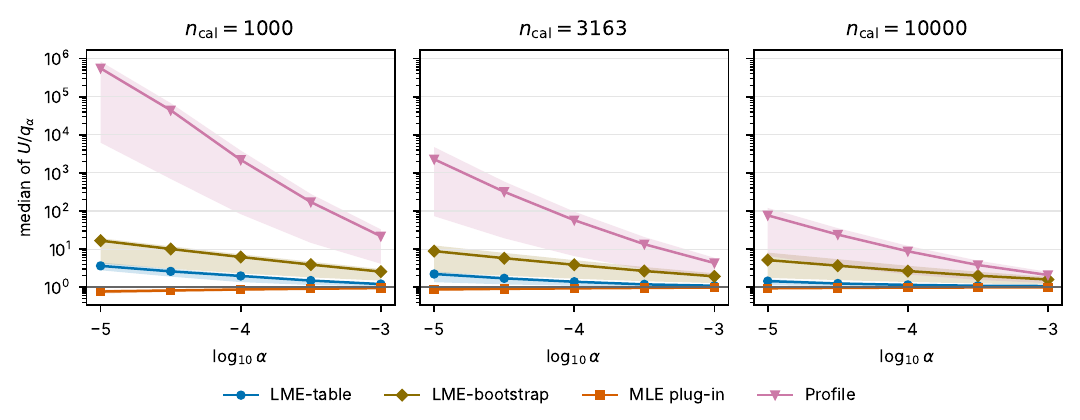}
\caption{Median $U/q_\alpha$ over the calibration samples in Figure~\ref{fig:pi_table_miss}. The line and band show the median and range across the six score distributions.}
\label{fig:pi_table_size}
\end{figure}

This section supplements Sections~\ref{sec:lme_table} and
\ref{sec:pi_table_sim}. The standard error $\operatorname{se}(\widehat z_a)$ is defined in
Section~\ref{sec:hp_se}. The tables and the R functions are part of the
research materials listed in the main paper.

\subsection{Construction of the table}
\label{sm:table_details}

By Proposition~\ref{prop:scale_equiv}, the table is constructed using only the unit-scale GPD. For each cell, let $\boldsymbol\omega=(\omega_1,\ldots,\omega_4)^\top$ and let $k_1^*,\ldots,k_J^*$ be the $J=21$ true shape values in $[-0.48,0.5]$. We choose $\boldsymbol\omega$ to make the bound small while keeping its mean exceedance probability at most $0.8a$ at every grid shape:
\begin{equation}
\begin{aligned}
&\min_{\boldsymbol\omega}\ \frac{1}{J}\sum_{h=1}^J\operatorname{Med}_{h}\{\log(U_T-u)\}\\
&\quad\text{subject to}\quad
\max_{h}\,E_{h}[1-G_{1,k_h^*}(U_T-u)]\leq0.8a .
\end{aligned}
\label{eq:lme_table_target}
\end{equation}
Here $\operatorname{Med}_h$ and $E_h$ are over repeated unit-scale GPD samples with true shape $k_h^*$.

The median measures typical bound size without being dominated by a few large values. The log scale reduces the influence of shapes with much larger quantiles, and averaging gives equal weight to each grid shape. The target $0.8a$ is deliberately smaller than $a$. This leaves room for simulation and interpolation errors, as well as for differences between the actual score-excess distribution and its GPD approximation. The latter can increase the exceedance probability (Section~\ref{sec:lme_table_coverage}). On the other hand, a much smaller target would make the bound needlessly large. The value $0.8$ balances these two needs. In our simulations, a target slightly above $0.8a$ would also have kept the exceedance probability below $\alpha$ in most conditions, but $0.8$ gave enough margin in all of them with bounds of moderate size (Section~\ref{sec:pi_table_sim}). We therefore use $0.8$ throughout. Because of Proposition~\ref{prop:scale_equiv}, the exceedance probability depends only on the shape, $n_u$ and $a$, so one table serves every $n_{\rm cal}$ and $\alpha$.

Let $n_1<\cdots<n_9$ be the grid values of $n_u$ and $a_1>\cdots>a_{14}$ the grid values of the conditional level, given below. For a new sample with $n_u$ excesses and conditional level $a$, the knot values are obtained by bilinear interpolation in the coordinates $x=-n_u^{-1/2}$ and $y=\log a$. Let $x_s=-n_s^{-1/2}$ and $y_t=\log a_t$, and let $s$ and $t$ be the indices with $x_s\leq x\leq x_{s+1}$ and $y_{t+1}\leq y\leq y_t$. Then
\begin{equation}
\begin{gathered}
\omega_j(n_u,a)=\sum_{s'=s}^{s+1}\sum_{t'=t}^{t+1}\psi_{s'}\,\chi_{t'}\,\omega_j(n_{s'},a_{t'}),\\
\psi_s=1-\psi_{s+1}=\frac{x_{s+1}-x}{x_{s+1}-x_s},
\qquad
\chi_t=1-\chi_{t+1}=\frac{y-y_{t+1}}{y_t-y_{t+1}},
\end{gathered}
\label{eq:lme_table_interp}
\end{equation}
for $j=1,\ldots,4$. For example, $n_u=38$ lies between $n_2=30$ and $n_3=50$, with $\psi_2=0.51$ and $\psi_3=0.49$. If $n_u$ or $a$ is outside the grid, it is replaced by the nearest end of the grid for the look-up only. This does not extend the validated range.

The shape grid has 21 values of $k=-\xi$ in $[-0.48,0.5]$, with step 0.05
between $-0.3$ and $0.5$ and the extra values $-0.35,-0.40,-0.44$ and
$-0.48$. The tail-sample sizes are
$n_u\in\{20,30,50,75,100,150,200,300,500\}$, and the conditional levels
are the 14 values $a=0.2$, $0.1$, $0.05$, $0.02$, $0.01$, $0.005$, $0.002$,
$0.001$, $5\times10^{-4}$, $2\times10^{-4}$, $10^{-4}$, $5\times10^{-5}$,
$2\times10^{-5}$ and $10^{-5}$. These conditional levels correspond to upper-tail probabilities from 0.001\% to 20\% within the excess distribution, or excess quantiles from the 80th to the 99.999th percentile. The knot values are not smooth across cells for small $n_u$ and $a$, because \eqref{eq:lme_table_target} constrains the bound rather than each knot value.
For each pair $(k,n_u)$, $2\times10^4$ GPD samples with $\sigma=1$ are
generated, and $l_1$, $l_2$ and $\widehat V$ are stored. For each pair
$(n_u,a)$, the four knot values of $\omega$ are found by the Nelder--Mead
method. The objective is the average over the $k$ grid of the median of
$\log U_T$, plus a large quadratic penalty on the logarithm of the ratio of the mean exceedance probability to $0.8a$ when this ratio is above one at some grid value of $k$. The search starts from a constant coefficient that already meets the constraint at every grid value. After the optimization, all four
knot values are raised by the smallest common amount that makes the
constraint \eqref{eq:lme_table_target} hold at every grid value. One table
took about 2.4 hours on a four-core desktop computer.
Table~\ref{tab:sm_omega_full} lists all knot values, and the same values
are provided as a file with the research materials.

\begin{table}[p]
\centering\footnotesize
\setlength{\tabcolsep}{3pt}\renewcommand{\arraystretch}{0.82}
\caption{Full table of knot values $\omega_j(n_u,a)$ for the nine tail sample sizes $n_u$ and the 14 conditional levels $a$. The columns are the knots $\kappa_1,\ldots,\kappa_4$, given as values of the shape $k$. Levels $a<10^{-4}$ are used only for $\alpha<10^{-4}$, since $a\geq\alpha$.}
\label{tab:sm_omega_full}
\begin{tabular}{l cccc c cccc c cccc}\hline
 & \multicolumn{4}{c}{$n_u=20$} & & \multicolumn{4}{c}{$n_u=30$} & & \multicolumn{4}{c}{$n_u=50$}\\
\cline{2-5}\cline{7-10}\cline{12-15}
$a\backslash k$ & $-0.5$ & $-0.1$ & $0.2$ & $0.5$ & & $-0.5$ & $-0.1$ & $0.2$ & $0.5$ & & $-0.5$ & $-0.1$ & $0.2$ & $0.5$\\\hline
0.2 & 1.38 & 1.03 & 0.86 & 0.72 & & 1.42 & 1.04 & 0.97 & 0.82 & & 1.53 & 1.22 & 1.04 & 1.37\\
0.1 & 2.05 & 0.99 & 0.94 & 0.47 & & 1.90 & 0.82 & 1.11 & 0.48 & & 1.63 & 1.18 & 0.52 & 1.95\\
0.05 & 2.91 & 1.61 & 0.68 & 0.54 & & 3.05 & 0.76 & 1.04 & 0.42 & & 2.25 & 0.57 & 1.72 & 0.24\\
0.02 & 4.73 & 2.60 & 1.36 & 0.79 & & 3.30 & 1.77 & 0.60 & 0.87 & & 2.32 & 1.44 & 0.20 & 1.76\\
0.01 & 4.91 & 4.52 & 1.76 & 1.26 & & 4.01 & 2.43 & 1.03 & 0.99 & & 2.18 & 2.25 & 0.35 & 1.22\\
0.005 & 4.18 & 4.59 & 3.82 & 4.03 & & 4.53 & 3.48 & 1.32 & 1.48 & & 4.52 & 1.49 & 1.02 & 1.13\\
0.002 & 3.63 & 5.97 & 5.20 & 8.16 & & 4.92 & 4.44 & 3.12 & 2.22 & & 2.65 & 3.60 & 0.97 & 2.13\\
0.001 & 3.88 & 6.30 & 7.31 & 12.36 & & 5.12 & 4.95 & 5.49 & 2.92 & & 3.11 & 4.22 & 1.64 & 2.25\\
$5\times10^{-4}$ & 3.15 & 6.78 & 11.15 & 17.32 & & 2.54 & 7.42 & 7.01 & 4.85 & & 4.98 & 4.63 & 2.33 & 2.71\\
$2\times10^{-4}$ & 14.51 & 6.74 & 16.68 & 23.30 & & 1.68 & 8.38 & 11.44 & 10.55 & & 6.21 & 6.31 & 3.47 & 3.57\\
$10^{-4}$ & 1.72 & 5.63 & 47.85 & 44.05 & & 1.12 & 9.57 & 14.87 & 18.18 & & 1.71 & 8.12 & 7.62 & 4.35\\
$5\times10^{-5}$ & 0.52 & 8.26 & 28.92 & 104.72 & & 0.98 & 10.45 & 18.88 & 31.83 & & 2.57 & 8.90 & 10.76 & 5.25\\
$2\times10^{-5}$ & 0.75 & 9.96 & 37.65 & 139.65 & & 0.65 & 12.27 & 31.34 & 38.88 & & 1.63 & 14.64 & 11.77 & 6.93\\
$10^{-5}$ & 0.57 & 9.75 & 69.75 & 168.31 & & 28.25 & 12.98 & 30.56 & 61.65 & & 1.11 & 14.41 & 21.93 & 8.89\\
\hline\end{tabular}
\par\medskip
\begin{tabular}{l cccc c cccc c cccc}\hline
 & \multicolumn{4}{c}{$n_u=75$} & & \multicolumn{4}{c}{$n_u=100$} & & \multicolumn{4}{c}{$n_u=150$}\\
\cline{2-5}\cline{7-10}\cline{12-15}
$a\backslash k$ & $-0.5$ & $-0.1$ & $0.2$ & $0.5$ & & $-0.5$ & $-0.1$ & $0.2$ & $0.5$ & & $-0.5$ & $-0.1$ & $0.2$ & $0.5$\\\hline
0.2 & 2.03 & 1.33 & 1.36 & 1.16 & & 1.83 & 1.55 & 1.45 & 1.34 & & 2.11 & 1.82 & 1.73 & 1.60\\
0.1 & 1.86 & 1.07 & 1.08 & 0.80 & & 1.69 & 1.25 & 1.06 & 1.19 & & 1.82 & 1.40 & 1.27 & 1.62\\
0.05 & 1.78 & 0.93 & 0.85 & 0.49 & & 2.00 & 0.94 & 0.90 & 0.54 & & 1.98 & 1.02 & 1.01 & 0.61\\
0.02 & 2.06 & 0.91 & 0.56 & 1.93 & & 1.85 & 0.81 & 0.70 & 1.57 & & 1.80 & 0.85 & 0.66 & 0.45\\
0.01 & 3.06 & 0.95 & 0.70 & 0.70 & & 2.55 & 0.73 & 0.83 & 0.63 & & 1.99 & 0.77 & 0.63 & 0.53\\
0.005 & 2.07 & 1.86 & 0.60 & 1.19 & & 2.14 & 1.10 & 0.75 & 0.89 & & 1.82 & 0.90 & 0.65 & 0.75\\
0.002 & 2.63 & 2.09 & 0.77 & 2.15 & & 2.61 & 1.25 & 0.93 & 1.33 & & 2.59 & 0.91 & 0.85 & 1.13\\
0.001 & 3.57 & 2.12 & 1.28 & 1.89 & & 2.59 & 1.82 & 1.07 & 1.72 & & 2.86 & 1.07 & 0.97 & 1.48\\
$5\times10^{-4}$ & 3.95 & 2.69 & 1.61 & 2.33 & & 2.59 & 2.42 & 1.31 & 2.14 & & 3.07 & 1.26 & 1.16 & 1.82\\
$2\times10^{-4}$ & 4.18 & 3.75 & 2.19 & 2.95 & & 3.39 & 2.74 & 1.78 & 2.73 & & 3.08 & 1.57 & 1.47 & 2.48\\
$10^{-4}$ & 5.13 & 4.45 & 2.86 & 3.44 & & 3.95 & 3.23 & 2.15 & 3.46 & & 3.52 & 1.83 & 1.77 & 2.74\\
$5\times10^{-5}$ & 1.62 & 7.33 & 3.50 & 4.13 & & 3.32 & 4.48 & 2.67 & 3.69 & & 3.99 & 2.19 & 2.10 & 3.14\\
$2\times10^{-5}$ & 2.51 & 8.72 & 4.93 & 5.21 & & 5.64 & 5.08 & 3.53 & 4.40 & & 4.45 & 2.91 & 2.61 & 3.70\\
$10^{-5}$ & 2.55 & 10.63 & 6.29 & 6.19 & & 2.20 & 7.99 & 4.22 & 5.14 & & 3.23 & 4.54 & 3.00 & 4.33\\
\hline\end{tabular}
\par\medskip
\begin{tabular}{l cccc c cccc c cccc}\hline
 & \multicolumn{4}{c}{$n_u=200$} & & \multicolumn{4}{c}{$n_u=300$} & & \multicolumn{4}{c}{$n_u=500$}\\
\cline{2-5}\cline{7-10}\cline{12-15}
$a\backslash k$ & $-0.5$ & $-0.1$ & $0.2$ & $0.5$ & & $-0.5$ & $-0.1$ & $0.2$ & $0.5$ & & $-0.5$ & $-0.1$ & $0.2$ & $0.5$\\\hline
0.2 & 2.34 & 2.08 & 1.96 & 1.84 & & 2.75 & 2.65 & 2.34 & 2.23 & & 3.46 & 3.15 & 3.02 & 2.94\\
0.1 & 1.99 & 1.54 & 1.46 & 1.27 & & 2.18 & 1.83 & 1.72 & 1.52 & & 2.69 & 2.24 & 2.21 & 1.92\\
0.05 & 1.98 & 1.15 & 1.04 & 0.73 & & 1.81 & 1.34 & 1.16 & 1.67 & & 1.99 & 1.61 & 1.69 & 1.03\\
0.02 & 1.97 & 0.87 & 0.69 & 0.46 & & 1.86 & 0.95 & 0.73 & 0.50 & & 1.58 & 1.16 & 0.85 & 0.58\\
0.01 & 1.87 & 0.79 & 0.61 & 0.50 & & 1.81 & 0.81 & 0.60 & 0.49 & & 1.75 & 0.87 & 0.70 & 0.45\\
0.005 & 1.64 & 0.78 & 0.63 & 0.71 & & 1.53 & 1.17 & 0.55 & 0.62 & & 1.64 & 0.80 & 0.59 & 0.53\\
0.002 & 1.78 & 0.85 & 0.75 & 1.01 & & 1.81 & 0.77 & 0.66 & 0.93 & & 1.61 & 0.72 & 0.62 & 0.77\\
0.001 & 1.92 & 0.98 & 0.82 & 2.07 & & 1.67 & 1.11 & 0.72 & 1.21 & & 1.59 & 0.84 & 0.67 & 1.02\\
$5\times10^{-4}$ & 2.38 & 1.08 & 1.04 & 1.66 & & 1.80 & 0.89 & 0.90 & 1.52 & & 1.42 & 0.76 & 0.81 & 1.30\\
$2\times10^{-4}$ & 2.40 & 1.32 & 1.27 & 2.83 & & 2.01 & 1.02 & 1.11 & 3.21 & & 1.51 & 0.85 & 0.95 & 1.70\\
$10^{-4}$ & 2.66 & 1.52 & 1.50 & 3.10 & & 2.20 & 1.14 & 1.29 & 2.28 & & 1.60 & 0.92 & 1.09 & 3.11\\
$5\times10^{-5}$ & 2.96 & 1.77 & 1.76 & 3.80 & & 2.40 & 1.29 & 1.49 & 4.01 & & 1.70 & 1.01 & 1.27 & 3.46\\
$2\times10^{-5}$ & 3.46 & 2.11 & 2.23 & 3.39 & & 2.12 & 2.48 & 1.76 & 3.05 & & 1.85 & 1.14 & 1.52 & 4.14\\
$10^{-5}$ & 2.77 & 3.46 & 2.39 & 4.11 & & 3.02 & 1.72 & 2.11 & 3.99 & & 1.98 & 1.26 & 1.72 & 4.96\\
\hline\end{tabular}
\end{table}

\subsection{Check on exact GPD samples}
\label{sm:lme_table_check}

\begin{figure}[tbp]
\centering
\includegraphics[width=0.75\textwidth]{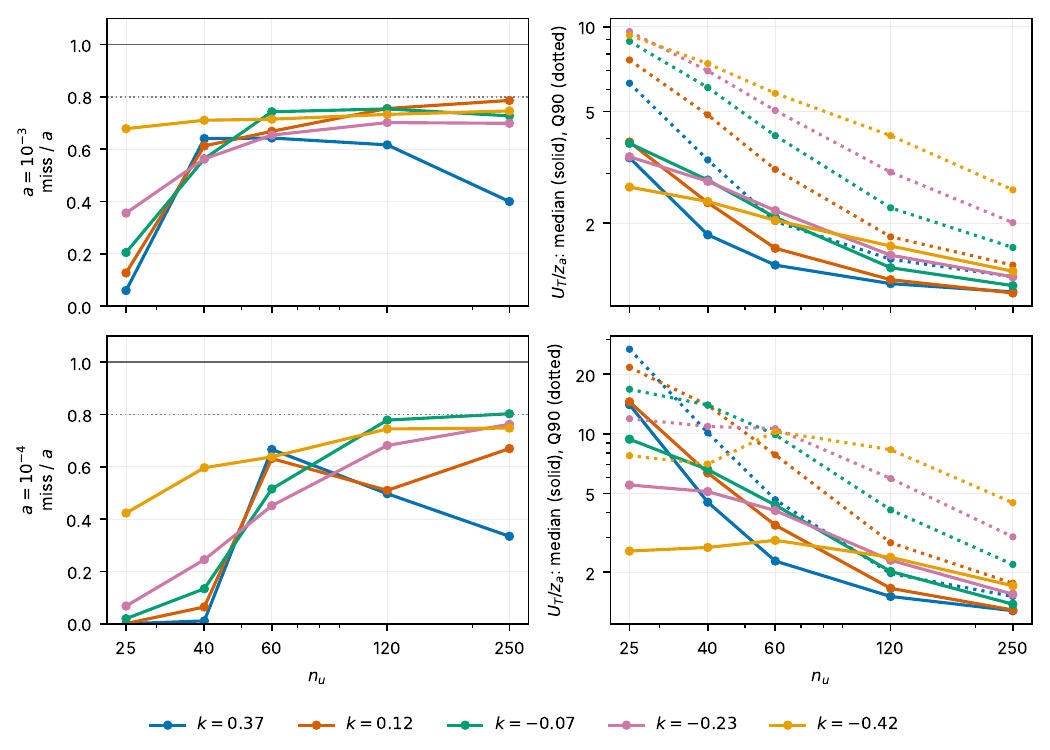}
\caption{Table-lookup bound on exact GPD samples, $10^5$ samples per case. Left: mean exceedance probability divided by $a$; the dotted line marks the adjustment target 0.8. Right: median (solid) and 90th percentile (dotted) of $U_T/z_a$.}
\label{fig:sm_lme_table_check}
\end{figure}

Figure~\ref{fig:sm_lme_table_check} applies the table to exact GPD samples
at shape values and sample sizes that are not on the grid, with $10^5$
samples in each case. The ratio of the mean exceedance probability to $a$
is at most 0.80, which is close to the adjustment target 0.8. It is
smaller for positive $k$ and for $n_u\leq40$, because one piecewise linear
$\omega$ cannot reach the target at every shape. The median of
$U_T/z_a$, with $z_a$ the true excess quantile, is at most 1.71 at
$n_u=250$. At $n_u=25$ and $a=10^{-4}$ it is between 2.6 and 14.5, which
reflects the extrapolation from 25 excesses.

\subsection{Extended check of the table}
\label{sm:lme_table_cert}

To estimate the constant $\eta_c$ in Proposition~\ref{prop:coverage_exact}, we
checked the table on a larger domain. The shapes were eleven values of $\xi=-k$ between $-0.47$ and $0.47$, namely $-0.47$, $-0.37$, $-0.22$, $-0.12$, $-0.03$, $0.07$, $0.15$, $0.23$, $0.33$, $0.42$ and $0.47$, which lie between the grid values of the table. The tail sample sizes were $n_u=20$, 25, 38, 40, 60, 66, 90, 120, 200 and 250. The conditional levels were the 14 table values of $a$ together with eight values between them, from $10^{-5}$ to $0.2$. This gives 2420 cases. Each case was first
computed with $2\times10^4$ unit-scale GPD samples, and every case with an
estimate above $0.75a$ (955 cases) was computed again with $2\times10^5$
samples. Table~\ref{tab:sm_cert} gives the largest estimate of
$R_{n_u}(k,a)/a$ for each $a$, over shapes and tail sample sizes, and the
largest value of the estimate plus two standard errors among the cases
computed with $2\times10^5$ samples.

The largest estimate over all cases is $0.824$, at $\xi=-0.03$, $n_u=200$
and $a=10^{-5}$, with standard error $0.018$. For $a\geq5\times10^{-5}$
the largest estimate is $0.817$. A few cases computed only with $2\times10^4$ samples at $a\leq5\times10^{-5}$ have large standard errors, up to $0.18$. Their estimates are between $0.29$ and $0.73$, however, so they give no sign of a value above the target. No estimate is above $0.83$,
which supports $\eta_c=0.82$ in the main paper. The simultaneous 99\% upper bound $0.844$ for $a\geq10^{-4}$, given below, is also below one, so it gives coverage above $1-\alpha$ within the checked domain.

\begin{table}[htbp]\centering\small
\caption{Extended exact-GPD check of the table: largest estimate of $R_{n_u}(k,a)/a$ over $\xi\in[-0.47,0.47]$ and $n_u\in[20,250]$ for each conditional level $a$, and the largest estimate plus two Monte Carlo standard errors among the cases computed with $2\times10^5$ samples.}
\label{tab:sm_cert}
\begin{tabular}{lcc@{\hspace{2.5em}}lcc}\hline
$a$ & max & max $+2$ s.e. & $a$ & max & max $+2$ s.e.\\\hline
0.2 & 0.800 & 0.801 & 0.001 & 0.803 & 0.809\\
0.15 & 0.799 & 0.800 & $7.5\times10^{-4}$ & 0.800 & 0.808\\
0.1 & 0.800 & 0.801 & $5\times10^{-4}$ & 0.798 & 0.808\\
0.05 & 0.802 & 0.805 & $2.6\times10^{-4}$ & 0.787 & 0.798\\
0.026 & 0.797 & 0.802 & $2\times10^{-4}$ & 0.795 & 0.801\\
0.02 & 0.808 & 0.813 & $10^{-4}$ & 0.798 & 0.816\\
0.01 & 0.803 & 0.810 & $7.5\times10^{-5}$ & 0.805 & 0.814\\
0.0075 & 0.797 & 0.805 & $5\times10^{-5}$ & 0.801 & 0.819\\
0.005 & 0.817 & 0.825 & $2.6\times10^{-5}$ & 0.798 & 0.810\\
0.0026 & 0.803 & 0.813 & $2\times10^{-5}$ & 0.799 & 0.812\\
0.002 & 0.800 & 0.811 & $10^{-5}$ & 0.824 & 0.859\\
\hline\end{tabular}\end{table}

\paragraph{A simultaneous upper bound.}
The levels used in this paper all give $a\geq10^{-4}$, because
$a=\alpha(n_{\rm cal}+1)/(n_u+1)$ is about $\alpha\,n_{\rm cal}^{1/2}/1.2$.
For example, $\alpha=10^{-5}$ gives $a=2.6\times10^{-4}$ at
$n_{\rm cal}=1000$. For the 1870 cases with $a\geq10^{-4}$ we turned the
check into a simultaneous bound. Every case with a Monte Carlo standard
error above $0.02$ was computed again with more samples and new random
numbers, until all standard errors were at most $0.02$. This needed up to
$6.0\times10^5$ samples per case. The bound is the largest value of the
estimate plus $z$ standard errors over all cases, with the Bonferroni
value $z=\Phi^{-1}(1-\delta/1870)$. For $\delta=0.05$, $z=4.04$ and the
bound is $0.839$, at $\xi=0.47$, $n_u=40$ and $a=10^{-4}$. It is
$0.838$ for $\delta=0.10$ and $0.844$ for $\delta=0.01$. Since the bound is $0.844$ already for $\delta=0.01$, the statement $R_{n_u}(k,a)/a\leq0.85$ for all checked cases with $a\geq10^{-4}$ holds with probability at least $0.99$ over the simulation. This holds up to the normal approximation of the Monte Carlo means. A
distribution-free bound for bounded variables, such as the empirical
Bernstein bound, would need far more samples at small $a$.

\subsection{Construction diagnostics and sensitivity}
\label{sm:lme_table_sens}

This section gives the details behind Section~\ref{sec:lme_table_valid}
of the main paper. Table~\ref{tab:lme_table_valid} splits the 2420 cases
of Section~\ref{sm:lme_table_cert} by whether $n_u$ and $a$ are grid
values of the table. The ratio was above $0.8$ in 0.6\% of the cases and
above $0.82$ in 0.04\%, that is, in one case.

\begin{table}[tbp]\centering\small
\caption{Independent exact-GPD check of the table: ratio of the mean
exceedance probability to $a$ over 2420 cases with shapes between the
grid values, split by whether $n_u$ and $a$ are grid values of the
table.}
\label{tab:lme_table_valid}
\begin{tabular}{llrcc}\hline
$n_u$ & $a$ & Cases & Median & Maximum\\\hline
grid & grid & 308 & 0.750 & 0.824\\
grid & interpolated & 176 & 0.740 & 0.805\\
interpolated & grid & 1232 & 0.722 & 0.817\\
interpolated & interpolated & 704 & 0.702 & 0.803\\
\hline\end{tabular}
\end{table}

\paragraph{Optimization.}
Because of the final common shift, the constraint holds on the construction samples whether or not the optimization has fully converged. Incomplete convergence can only make the bound larger than necessary. The final common shift of the knot values was at most $0.005$, so the
optimization itself met the constraint. We restarted the optimization
from three other starting values in twelve cells, $n_u\in\{20,50,150\}$
and $a\in\{10^{-2},10^{-3},10^{-4},10^{-5}\}$. The original starting
value reproduced the knot values of the table. For $a\geq10^{-3}$, another
start lowered the objective by at most $0.019$, which is about 2\% in the size of
the bound. For $a\leq10^{-4}$ with $n_u\leq50$, another start lowered the
objective by up to $0.11$, so the table is somewhat more conservative than
necessary in these cells. With the threshold rule,
$a=\alpha(n_{\rm cal}+1)/(n_u+1)$ is about $\alpha\,n_{\rm cal}^{1/2}/1.2$,
and these cells are reached only for $\alpha<10^{-5}$, below the levels
in our experiments.

\paragraph{Knots and grid.}
In the same twelve cells, we rebuilt the table with three other sets of knots, namely four equally spaced knots, five knots and three knots. We also rebuilt it with the original knots on every second shape of the grid. Each table was
checked with $2\times10^4$ new exact GPD samples at the 11 shapes of
Section~\ref{sm:lme_table_cert}, with the same random numbers for all
tables. The largest ratio of the mean exceedance probability to $a$ was
between $0.85$ and $0.90$ for all five tables, and it was $0.851$ for the
original one. These largest values were at $a\leq10^{-4}$, where the
Monte Carlo standard errors were up to $0.09$ at $a=10^{-4}$ and $0.21$ at
$a=10^{-5}$. For $a\geq10^{-3}$ the largest ratio was between $0.81$ and
$0.85$, and $0.837$ for the original table. For $a\geq10^{-3}$, the median bounds of the other tables
were on average within 1\% of those of the original table. For $a\leq10^{-4}$ the differences were larger, from $0.90$ to $1.08$ times on average. However, no set of knots was smaller in all cells, and these differences are of the same size as the effect of the starting values above. With every second shape left out, the ratio at the omitted grid
shapes rose to $0.894$ on the construction samples. Thus the shape grid should not be much coarser than its spacing of $0.05$.

\paragraph{Interpolation in the level and in the shape.}
Fix $k$ and $n_u$, and let $U(a)$ be the bound $U_T$ for unit-scale GPD excesses at conditional level $a$, with $u=0$. Let $R(a)=E[\bar G_k\{U(a)\}]$, where $\bar G_k=1-G$ is the GPD survival function with shape $k$ and unit scale.

\begin{lemma}\label{lem:a_interp}
Suppose that, for almost every sample, $U(a)$ is nonincreasing in $a$ on
an interval $[b,b']$. Then $R(a)\leq R(b')$ for every $a\in[b,b']$, and
\[
\frac{R(a)}{a}\leq\frac{b'}{b}\cdot\frac{R(b')}{b'} .
\]
\end{lemma}

\noindent\emph{Proof.} For $a\leq b'$ we have $U(a)\geq U(b')$ for almost
every sample, and $\bar G_k$ is nonincreasing, so
$\bar G_k\{U(a)\}\leq\bar G_k\{U(b')\}$. Taking expectations gives
$R(a)\leq R(b')$, and the second inequality follows from $a\geq b$.
$\square$

\smallskip
The estimate $\widehat z_a$ increases as $a$ decreases, and so does
$\operatorname{se}(\widehat z_a)/\widehat z_a$ in most samples, but the coefficient $\omega$ need not be
monotone in $a$. For example, at $n_u=20$ the knot value at $k=-0.5$ is
$4.91$ for $a=10^{-2}$ and $3.88$ for $a=10^{-3}$
(Table~\ref{tab:sm_omega_full}). The condition of
Lemma~\ref{lem:a_interp} therefore cannot be guaranteed for every
sample. The lemma shows that interpolation between two checked levels is safe in the samples where the bound is monotone in $a$. The check of Table~\ref{tab:lme_table_valid} at eight levels between the grid values supports the interpolation more generally. For the shape there is no
such argument, and the table is checked only numerically, at 11 shapes
between the grid values.

\paragraph{Shape estimates outside the table range.}
The table is defined for $-0.5\leq k\leq0.5$. When the shape estimate $\widehat k_L$ is outside this range, the table uses the value of $\omega$ at the nearer end, $k=-0.5$ or $k=0.5$, through $\bar k$ in \eqref{eq:lme_table_omega} of the main paper. We call this \textit{clipping}. In exact GPD samples, $\widehat k_L$ fell below $-0.5$ in up to 30\% of the samples at $k=-0.47$. It was above $0.5$ in up to 43\% at $k=0.47$, mostly for small $n_u$. In some of these cases nearly all exceedances came from samples in which $\widehat k_L$ was clipped. Even so, the largest ratio in the check of the knots and grid above was still $0.851$.

\subsection{Computation time}
\label{sm:timing}

The table-lookup bound is the fastest of the bounds that account for estimation error. For $t_4$ scores and $\alpha=10^{-4}$, we timed one
bound on a laptop computer (Intel Core i5-5200U, 2.2\,GHz, R 4.6.1, one
core). At $n_{\rm cal}=1000$ and $10{,}000$, LME-table took about 2\,ms.
LME-bootstrap took about 15 and 30\,ms, and the profile-likelihood bound
took about 10\,ms. The parametric MLE-bootstrap took 0.9 and 1.3\,s, and
the nonparametric MLE-bootstrap of \citet{Pasche2026} took 1.5 and 5.0\,s,
so LME-table was about 450 to 2500 times faster than the two MLE
bootstraps. Times of 30\,ms or less are close to the 10\,ms resolution of
the timer. The table itself was computed once, in about 2.4 hours on a
four-core desktop computer, and it is not computed again by the user.

\subsection{Choice of the threshold}
\label{sm:threshold_details}

This subsection gives the details of Section~\ref{sec:threshold_rule} of the main paper.

The table accounts for estimation error under the GPD but not for the bias of the GPD approximation. \citet{HallPengTajvidi2002} studied how such departures from the Pareto model, together with long-range extrapolation, affect the coverage of prediction intervals for extremes. A fixed threshold probability level $\tau_0$ gives $n_u\approx n_{\rm cal}(1-\tau_0)$, so the number of excesses grows linearly with the calibration sample size. Under the usual second-order condition with parameter $\rho\leq0$ \citep{deHaanFerreira2006}, the quantile approximation bias and the standard error of $\log\widehat z_a$ have orders
\[
\begin{aligned}
\text{Bias}&=O\{(n_u/n_{\rm cal})^{|\rho|}\},\\
\text{SE}&=O(n_u^{-1/2}).
\end{aligned}
\]
Their ratio is of order $n_u^{1/2}(n_u/n_{\rm cal})^{|\rho|}$. For $n_u\propto n_{\rm cal}$, it grows like $n_{\rm cal}^{1/2}$, so the exceedance probability can exceed $\alpha$.

Under the rule \eqref{eq:lme_table_rule} of Section~\ref{sec:lme_table_algorithm}, the bias-to-standard-error ratio is of order $n_{\rm cal}^{(1-2|\rho|)/4}$, which stays bounded for $|\rho|\geq1/2$. The order $n_{\rm cal}^{1/2}$ is also the usual mean-squared-error optimal order for the number of exceedances when $\rho=-1/2$. For Student $t_\nu$ scores, $k=-1/\nu$ and $\rho=-2/\nu$; thus $t_3$ and $t_4$ meet this condition but $t_8$ does not.

After rounding, $n_u$ is increased if needed so that $a\leq0.2$, the largest conditional level in the table, and then the cap $\lfloor0.05\,n_{\rm cal}\rfloor$ is applied. For $n_{\rm cal}=1000$, $3163$ and $10000$, the basic rule gives $n_u=38$, $67$ and $120$. We chose the constant $1.2$ by comparing several rules, and independent checks with four other score distributions gave exceedance probabilities of at most $0.83\alpha$ for constants from $1.0$ to $1.5$ (Section~\ref{sm:indep_valid}). The rule is intended for $400\leq n_{\rm cal}\leq4\times10^4$, with $n_u$ in the checked range $[20,250]$ (Section~\ref{sec:lme_table_valid}), and $a\geq10^{-4}$. Since $a\approx\alpha n_{\rm cal}^{1/2}/1.2$ under the basic rule, the latter requires approximately $\alpha\geq1.2\times10^{-4}n_{\rm cal}^{-1/2}$, or $4\times10^{-6}$ at $n_{\rm cal}=1000$.

\subsection{Independent check with other score distributions}
\label{sm:indep_valid}

The table and the constant $1.2$ of the threshold rule were chosen with
the six score distributions of Section~\ref{sec:pi_table_sim} of the main
paper. To check them on distributions that played no part in these choices, we used four other score distributions. These are the Fr\'echet distribution with $\xi=0.25$ and $\rho=-1$ and the Burr XII distribution with survival function $(1+x^2)^{-2}$, so that $\xi=0.25$ and $\rho=-1/2$. We also used the Weibull distribution with shape $0.5$ and the gamma distribution with shape $2$, both with $\xi=0$ and a slowly converging tail. We also varied
the constant of the rule, $n_u=\mathrm{round}(c\,n_{\rm cal}^{1/2})$, over
$c\in\{1.0,1.2,1.5\}$, with the same adjustments as in
\eqref{eq:lme_table_rule}. Each condition, $n_{\rm cal}\in\{1000,3163,10000\}$
and $\alpha\in\{10^{-3},10^{-4}\}$, used 2000 calibration samples, and the
exceedance probability was computed exactly from the true distribution
function.

Table~\ref{tab:sm_indep_valid} summarizes the results. The exceedance
probability divided by $\alpha$ was at most $0.830$, with Monte Carlo
standard error $0.033$, over all four distributions and all three
constants, and it was at most $0.805$ for $c=1.2$. The median bounds
changed little with $c$. At $\alpha=10^{-4}$ they were $1.5$ to $2.4$
times the true quantile at $n_{\rm cal}=1000$ and $1.05$ to $1.16$ times
at $n_{\rm cal}=10{,}000$. The results thus support both the table and the threshold rule beyond the distributions used to build them. They also show that the choice of the constant between $1.0$ and $1.5$ is not critical in this range of $n_{\rm cal}$.

\begin{table}[htbp]\centering\small
\caption{Independent check of LME-table with four score distributions that were not used to build the table or to choose the constant of the threshold rule $n_u=\mathrm{round}(c\,n_{\rm cal}^{1/2})$: largest exceedance probability divided by $\alpha$ over $n_{\rm cal}\in\{1000,3163,10000\}$ and $\alpha\in\{10^{-3},10^{-4}\}$, with its Monte Carlo standard error, and median of $U/q_\alpha$ at $\alpha=10^{-4}$, with 2000 samples per condition.}
\label{tab:sm_indep_valid}
\begin{tabular}{lccccc}\hline
 & & & \multicolumn{3}{c}{median $U/q_\alpha$ at $n_{\rm cal}=$}\\
Score & $c$ & max ratio (s.e.) & 1000 & 3163 & 10000\\\hline
Fr\'echet ($\xi=0.25$) & 1.0 & 0.795 (0.005) & 2.06 & 1.47 & 1.16\\
 & 1.2 & 0.790 (0.005) & 1.98 & 1.43 & 1.15\\
 & 1.5 & 0.788 (0.005) & 1.91 & 1.38 & 1.14\\[3pt]
Burr XII ($\xi=0.25$) & 1.0 & 0.814 (0.017) & 2.03 & 1.40 & 1.15\\
 & 1.2 & 0.803 (0.016) & 1.97 & 1.37 & 1.14\\
 & 1.5 & 0.800 (0.015) & 1.89 & 1.33 & 1.13\\[3pt]
Weibull, shape 0.5 & 1.0 & 0.807 (0.005) & 2.36 & 1.46 & 1.15\\
 & 1.2 & 0.805 (0.005) & 2.30 & 1.46 & 1.16\\
 & 1.5 & 0.808 (0.005) & 2.25 & 1.45 & 1.16\\[3pt]
gamma, shape 2 & 1.0 & 0.800 (0.033) & 1.61 & 1.15 & 1.06\\
 & 1.2 & 0.796 (0.017) & 1.58 & 1.16 & 1.05\\
 & 1.5 & 0.830 (0.033) & 1.50 & 1.14 & 1.05\\
\hline\end{tabular}
\end{table}

\subsection{Bounded tails}
\label{sm:bounded_tails}

To check LME-table with bounded tails that are not GPD, we used Beta
scores, whose upper tail near the endpoint $1$ behaves like a GPD with
$k=1/b$ for a $\mathrm{Beta}(a,b)$ distribution. We used
$\mathrm{Beta}(1,4)$, $\mathrm{Beta}(2,3)$ and $\mathrm{Beta}(2,2)$, with
$k=0.25$, $1/3$ and $0.5$, $n_{\rm cal}\in\{1000,3163,10000\}$,
$\alpha\in\{10^{-3},10^{-4}\}$ and 2000 calibration samples per
condition. The exceedance probability divided by $\alpha$ was between $0.46$ and $0.80$ in all 18 conditions. The largest was $0.803$, with standard error $0.031$, for $\mathrm{Beta}(2,2)$ at $n_{\rm cal}=10000$ and $\alpha=10^{-4}$. At $\alpha=10^{-3}$ the bound was rarely above the endpoint $1$, except for $\mathrm{Beta}(2,2)$ at $n_{\rm cal}=1000$ (36\%). At $\alpha=10^{-4}$, however, it was above the endpoint in 24\% to 89\% of the samples for $n_{\rm cal}\leq3163$. This is because the true quantile lies very close to the endpoint and the bound cannot locate it. Such a
bound is valid but partly uninformative. When the endpoint of the score
distribution is known, the bound can be replaced by the smaller of the
bound and the endpoint, which leaves the coverage unchanged.

\section{Shapes outside the table range}
\label{sm:out_of_range}

The table was constructed for $-0.5\leq k\leq0.5$, and the numerical checks cover $k\in[-0.47,0.47]$ (Section~\ref{sec:lme_table_valid} of the main paper). This section discusses the two cases outside this range: very heavy tails with $k<-0.5$ and short tails with $k>0.5$.

\subsection{Procedure}
\label{sm:out_procedure}

\paragraph{Very heavy tails ($\widehat k_L<-0.5$).}
When $k\leq-1/2$, the excesses have infinite variance, so $\operatorname{se}(\widehat z_a)$ no longer estimates a finite standard error. The table keeps $\omega$ constant below $k=-0.5$, and this adjustment is not adequate for very heavy tails. At $k=-0.7$ and $-0.9$ and $n_u=20$, the exceedance probability reached about $8a$ and $27a$, respectively (Table~\ref{tab:sm_heavy}).

We therefore apply an increasing transform $g$ to the scores when the LME fit to the upper training scores gives $\widehat k_L<-0.5$, or when very heavy tails are known in advance. We use $g(s)=\log(s-s_0)$ when the scores are known to be larger than $s_0$, and $g(s)=\operatorname{arsinh}(s)$ otherwise. After a logarithmic transform, a Pareto-type tail has a shape near zero, which is inside the table range. The transform is chosen using only the training data and prior knowledge. In Algorithm~\ref{alg:lme_table} of the main paper, the calibration scores $\widetilde S_i$ are replaced by $g(\widetilde S_i)$ in steps 3--7, and the bound on the original scale is
\[
U=g^{-1}(U_T)=
\begin{cases}
s_0+\exp(U_T) & \text{for the log transform},\\
\sinh(U_T) & \text{for the arsinh transform}.
\end{cases}
\]
The returned bound uses $U$ in place of $U_T$. Since $g$ is increasing, $S_{\rm new}>U$ holds exactly when $g(S_{\rm new})>U_T$, so the coverage results of Section~\ref{sec:lme_table_coverage} of the main paper apply to the transformed scores.

\paragraph{Short tails ($\widehat k_L>0.5$).}
A GPD with $k>0$ has the finite upper endpoint $\sigma/k$. When the calibration excesses give $\widehat k_L>0.5$, which is outside the table, we set
\[
U_T\gets\max\{U_T,\ u+\widehat\sigma_L/\widehat k_L\},
\]
that is, we raise the bound at least to the fitted upper endpoint. This is a conservative choice for a short fitted tail. Numerical results for bounded tails are given in Section~\ref{sm:bounded_tails}.

\subsection{Very heavy tails: numerical results}
\label{sm:lme_table_heavy}

The table was built for $k\geq-0.5$, that is $\xi\leq0.5$, and it keeps
$\omega$ constant for $k<-0.5$. To see what happens beyond this limit, we applied it to exact GPD samples with $\xi=0.55$, $0.7$ and $0.9$. We used $n_u=20$, 38, 66, 120 and 250 and the 14 table values of $a$, with $10^5$ samples in each case. No computation failed.
Table~\ref{tab:sm_heavy} gives the largest estimate of $R_{n_u}(k,a)/a$.

The target is not met outside the domain, and the excess grows with
$\xi$. At $n_u=20$ the largest ratio is $1.97$ for $\xi=0.55$, $7.99$ for
$\xi=0.7$ and $26.6$ for $\xi=0.9$. The ratio decreases as $n_u$
increases and as the extrapolation becomes shorter. For $a\geq0.02$ it is
at most $1.07$ even for $\xi=0.9$, and at $n_u=250$ it is $0.93$ for
$\xi=0.55$. For $\xi\geq1/2$ the excesses have infinite variance, so the
standard error $\operatorname{se}(\widehat z_a)$ understates the uncertainty, and a constant
$\omega$ cannot make up for it. This supports the use of an increasing
transform of the score for such tails, as described in
Section~\ref{sm:out_procedure}. After a logarithmic
transform, a Pareto-type tail has $k$ near zero, where the extended check
of Section~\ref{sm:lme_table_cert} gives ratios of at most $0.82$.

\begin{table}[htbp]\centering\small
\caption{Table-lookup bound on exact GPD samples outside the checked domain, $10^5$ samples per case: largest estimate of $R_{n_u}(k,a)/a$ over $a$ for each $n_u$ (left), and over $n_u$ for each $a$ (right).}
\label{tab:sm_heavy}
\begin{tabular}{rccc}\hline
$n_u$ & $\xi=0.55$ & $\xi=0.7$ & $\xi=0.9$\\\hline
20 & 1.97 & 7.99 & 26.60\\
38 & 1.37 & 3.82 & 10.63\\
66 & 1.20 & 2.95 & 7.65\\
120 & 1.09 & 2.20 & 4.47\\
250 & 0.93 & 1.36 & 2.63\\
\hline\end{tabular}
\hspace{2em}
\begin{tabular}{lccc}\hline
$a$ & $\xi=0.55$ & $\xi=0.7$ & $\xi=0.9$\\\hline
$10^{-5}$ & 1.97 & 7.99 & 26.60\\
$2\times10^{-5}$ & 1.80 & 6.33 & 18.96\\
$5\times10^{-5}$ & 1.67 & 5.34 & 14.42\\
$10^{-4}$ & 1.45 & 3.84 & 9.03\\
$2\times10^{-4}$ & 1.10 & 1.99 & 3.36\\
$5\times10^{-4}$ & 1.14 & 2.13 & 3.93\\
$10^{-3}$ & 1.05 & 1.72 & 2.88\\
0.002 & 1.00 & 1.49 & 2.31\\
0.005 & 0.93 & 1.23 & 1.66\\
0.01 & 0.85 & 1.00 & 1.24\\
0.02 & 0.83 & 0.91 & 1.07\\
0.05 & 0.82 & 0.86 & 0.94\\
0.1 & 0.81 & 0.84 & 0.87\\
0.2 & 0.80 & 0.81 & 0.81\\
\hline\end{tabular}
\end{table}

\paragraph{Transform of the score.}
We checked the transform of Section~\ref{sm:out_procedure} with Student $t$ scores, transformed by $\operatorname{arsinh}$, and Burr
XII scores with survival function $(1+x^2)^{-d}$, transformed by the
logarithm. We used $\xi=0.3$, $0.5$, $0.7$ and $0.9$,
$n_{\rm cal}=1000$ and $10{,}000$, and $\alpha=10^{-3}$ and $10^{-4}$, with 2000 samples per condition. The screening rule fitted LME
to the largest $\mathrm{round}(1.2\,n^{1/2})$ scores of an independent
training sample of the same size, and it used the transform when
$\widehat k_L<-0.5$. Table~\ref{tab:sm_heavy_transform} gives the results.

Without the transform, the exceedance probability at $\alpha=10^{-4}$ was
up to $1.53\alpha$ for $\xi=0.9$ at $n_{\rm cal}=1000$ and up to
$1.15\alpha$ at $n_{\rm cal}=10{,}000$, where the median bound was about
equal to the true quantile. At $\alpha=10^{-3}$ it was at most
$0.99\alpha$ in all conditions. With the screening rule, the exceedance
probability was at most $0.87\alpha$ in all conditions. The rule missed the transform in about 40\% of the samples for $\xi=0.7$ at $n_{\rm cal}=1000$ and in about 20\% for $\xi=0.9$. It used the transform in 1\% to 8\% of the samples for $\xi=0.3$. The exceedance probability with
the rule is an average over transformed and untransformed samples, and it
stays below the target partly because the transformed bounds are
conservative. These bounds were large when $n_{\rm cal}$ was small. At
$n_{\rm cal}=1000$ and $\alpha=10^{-4}$, their median was up to 42 times
the true quantile for $\xi=0.9$, and at $n_{\rm cal}=10{,}000$ it was
$1.4$ to $1.7$ times.

\begin{table}[htbp]\centering\footnotesize
\caption{Student $t$ and Burr scores with $\xi=-k$ from $0.3$ to $0.9$, LME-table without a transform (never) and with the screening rule (screen), 2000 samples per condition: percentage of samples transformed, exceedance probability divided by $\alpha$, and median of $U/q_\alpha$ at $\alpha=10^{-4}$.}
\label{tab:sm_heavy_transform}
\begin{tabular}{lrrrcccccc}\hline
 & & & & \multicolumn{2}{c}{$\alpha=10^{-3}$} & \multicolumn{2}{c}{$\alpha=10^{-4}$} & \multicolumn{2}{c}{median $U/q_\alpha$}\\
Score & $\xi$ & $n_{\rm cal}$ & \% tr. & never & screen & never & screen & never & screen\\\hline
Burr & 0.3 & 1{,}000 & 8 & 0.75 & 0.75 & 0.69 & 0.70 & 2.04 & 2.10\\
Burr & 0.3 & 10{,}000 & 2 & 0.78 & 0.78 & 0.78 & 0.78 & 1.20 & 1.20\\
Burr & 0.5 & 1{,}000 & 34 & 0.78 & 0.76 & 0.80 & 0.74 & 1.98 & 2.59\\
Burr & 0.5 & 10{,}000 & 36 & 0.80 & 0.80 & 0.78 & 0.78 & 1.32 & 1.34\\
Burr & 0.7 & 1{,}000 & 60 & 0.84 & 0.76 & 1.02 & 0.71 & 1.56 & 4.29\\
Burr & 0.7 & 10{,}000 & 80 & 0.83 & 0.80 & 0.90 & 0.81 & 1.22 & 1.45\\
Burr & 0.9 & 1{,}000 & 80 & 0.98 & 0.78 & 1.51 & 0.81 & 1.10 & 37.1\\
Burr & 0.9 & 10{,}000 & 97 & 0.88 & 0.80 & 1.15 & 0.80 & 1.00 & 1.70\\
$t$ & 0.3 & 1{,}000 & 7 & 0.75 & 0.75 & 0.71 & 0.72 & 2.00 & 2.02\\
$t$ & 0.3 & 10{,}000 & 1 & 0.77 & 0.77 & 0.76 & 0.76 & 1.20 & 1.20\\
$t$ & 0.5 & 1{,}000 & 33 & 0.81 & 0.80 & 0.91 & 0.87 & 1.98 & 2.47\\
$t$ & 0.5 & 10{,}000 & 35 & 0.79 & 0.79 & 0.78 & 0.80 & 1.30 & 1.31\\
$t$ & 0.7 & 1{,}000 & 60 & 0.89 & 0.83 & 1.12 & 0.85 & 1.51 & 3.45\\
$t$ & 0.7 & 10{,}000 & 79 & 0.83 & 0.80 & 0.90 & 0.81 & 1.23 & 1.43\\
$t$ & 0.9 & 1{,}000 & 82 & 0.99 & 0.78 & 1.53 & 0.80 & 1.06 & 41.8\\
$t$ & 0.9 & 10{,}000 & 97 & 0.88 & 0.80 & 1.14 & 0.80 & 1.00 & 1.67\\
\hline\end{tabular}
\end{table}

\paragraph{Standard errors.}
We used exact GPD samples with $\xi$ from $0.1$ to $0.9$, $n_u=20$, $50$ and $120$, and $a=10^{-3}$ and $10^{-4}$, with $10^4$ samples each. In all these cases, both the Hájek-projection and the jackknife standard errors of $\log\widehat z_a$ were smaller than its true standard deviation. The ratio of the median
Hájek-projection standard error to the true standard deviation fell from
$0.77$--$0.90$ at $\xi=0.1$ to $0.45$--$0.59$ at $\xi=0.9$, while the
jackknife ratio stayed between $0.73$ and $0.93$. Within the checked
domain the table makes up for the underestimate, but for heavier tails a
jackknife standard error may be a better basis for an extended table.
Neither standard error followed the error of individual samples well. The
rank correlation between $|\log\widehat z_a-\log z_a|$ and the standard
error was negative in most conditions.

\section{Additional bounds for approximate GPD tails}
\label{sm:coverage_abs}

This section complements Appendix~\ref{app:coverage_proof} of the main
paper, whose notation it uses.

We first collect several remarks on Section~\ref{sec:lme_table_coverage} of the main paper. If we instead used $a=\alpha/(n_u/n_{\rm cal})$, the upper bound in \eqref{eq:coverage_exact} of the main paper would be multiplied by $n_{\rm cal}(n_u+1)/\{n_u(n_{\rm cal}+1)\}$, at most $1.05$ for $n_u\geq20$. The relative error is useful here because the second-order tail approximation in extreme value theory is also expressed on a relative scale. A rough indicator is $\{1-H_t(z_a)\}/a-1$, where $z_a$ is the population GPD excess quantile. At a threshold exceeded by 3.8\% of the scores and $a=0.0026$, this indicator is $0.14$ for $t_4$, $0.26$ for $t_8$, $0.36$ for normal and $-0.10$ for lognormal scores. This indicator concerns the population quantile rather than the adjusted bound and is not equal to $\lambda(t)$. For the raw regression score, the indicator was $0.2$ to $2.2$ at $\alpha=10^{-4}$ (Table~\ref{tab:sm_reg_popgpd}). The bound failed to meet the target until the score was normalized (Section~\ref{sec:reg_score} of the main paper). For bounded non-GPD Beta tails, the ratios to $\alpha$ were at most $0.80$ for shapes up to $k=0.5$ (Section~\ref{sm:bounded_tails}).

For a GPD approximation $G_t$, one can also bound the difference
$r(t)-R_{n_u}\{k(t),a\}$ by $\sup_{z\geq0}|H_t(z)-G_t(z)|$ plus the
total variation distance between the $n_u$-fold product measures of
$H_t$ and $G_t$. In our settings this bound is not informative. For
$n_{\rm cal}=1000$, $n_u=38$ and $\alpha=10^{-4}$, the margin
$(1-\eta_c)a$ is about $5\times10^{-4}$, while the first term alone is
about $2\times10^{-3}$ to $3\times10^{-3}$ for $t_4$, $t_8$, normal and
lognormal scores at the corresponding threshold. The relative form of
Corollary~\ref{cor:coverage_approx} avoids this problem.

\paragraph{A sufficient condition based on density ratios.}
Let $m=n_u$ and let $G_t$ be a GPD approximation to $H_t$ with shape $k(t)$ and positive scale. Suppose $H_t$ is absolutely continuous with respect to $G_t$, with
\[
\frac{dH_t}{dG_t}(z)\leq 1+\epsilon(t)
\quad G_t\text{-almost everywhere},\qquad \epsilon(t)\geq0.
\]
For the event $A=\{z_{m+1}>T_{m,a}(z_1,\ldots,z_m)\}$, independence of the $m$ fitting excesses and one new excess gives
\[
\begin{aligned}
r(t)&=\int_A\prod_{i=1}^{m+1}\frac{dH_t}{dG_t}(z_i)\,dG_t^{\otimes(m+1)}(\boldsymbol z)\\
&\leq\{1+\epsilon(t)\}^{m+1}R_m\{k(t),a\}.
\end{aligned}
\]
The last step uses scale equivariance. In particular, when the reference exceedance probability is positive,
\[
1+\lambda(t)\leq\{1+\epsilon(t)\}^{m+1}.
\]
Under the sampling and domain assumptions of Corollary~\ref{cor:coverage_approx}, integrating over the threshold $u$ therefore yields
\[
\Pr(S_{\rm new}>U_T)\leq\eta_c\alpha
\frac{E[\zeta_u\{1+\epsilon(u)\}^{m+1}]}{E(\zeta_u)}.
\]
For a uniform bound $\epsilon(t)\leq\epsilon$, nominal coverage follows if $\eta_c(1+\epsilon)^{m+1}\leq1$. This condition explicitly accounts for changes in both the calibration excesses and the future excess. It is sufficient, not necessary, and can be stringent: for $m=38$ and $\eta_c=0.85$, the bound $0.844$ rounded up, it requires $\epsilon\leq0.85^{-1/39}-1\approx0.0042$. Ordinary second-order tail convergence does not by itself establish this uniform density-ratio condition, particularly when the supports differ. We do not claim that it holds in the numerical examples. The value of $\eta_c$ over the domain $\mathcal D$ is estimated from the checked cases (Section~\ref{sm:lme_table_cert}), not proved.

\subsection{An exact GPD tail above a fixed population threshold}
\label{sm:fixed_pop_threshold}

Suppose that the distribution of $S-v$ given $S>v$ is exactly GPD for a fixed population threshold $v$, with $p_v=1-F_S(v)>0$. No GPD assumption is made below $v$. By threshold stability, $H_t$ is GPD with the same shape for every $t\geq v$; assume that this shape is in the domain $\mathcal D$ for the chosen $n_u$ and $a$. Unlike $v$, the threshold $u$ used by our method is a random order statistic. The event $u<v$ occurs when at most $n_u$ calibration scores exceed $v$ (up to a null event). On this event, we use the trivial bound $r(u)\leq1$, where $r(u)$ is the conditional exceedance probability in Appendix~\ref{app:coverage_proof} of the main paper. Write $n=n_{\rm cal}$ and $m=n_u$, and set
\[
\mu=\frac{m+1}{n+1},\qquad
B_v=\Pr\{\mathrm{Bin}(n+1,p_v)\leq m+1\}.
\]
Since $u<v$ is equivalent to $\zeta_u>p_v$ up to a null event, the beta density gives
\[
E[\zeta_u\,\mathbf{1}_{\{u<v\}}]=\mu B_v.
\]
Indeed, multiplying the $\mathrm{Beta}(m+1,n-m)$ density by its argument gives $\mu$ times the $\mathrm{Beta}(m+2,n-m)$ density, whose upper tail at $p_v$ equals $B_v$. If $\eta_c a\leq1$, splitting the expectation in the proof of Proposition~\ref{prop:coverage_exact} of the main paper yields
\[
\Pr(S_{\rm new}>U_T)
\leq \eta_c\alpha+(\mu-\eta_c\alpha)B_v.
\]
The additional term is at most $\Pr\{\mathrm{Bin}(n,p_v)\leq m\}$, since $\zeta_u\leq1$. By Hoeffding's inequality \citep{Hoeffding1963}, the latter probability is bounded by
\[
\exp\{-2n(p_v-m/n)^2\},\qquad m/n<p_v.
\]
Thus the additional error is exponentially small if $m/n$ stays below $p_v-\epsilon$ for a fixed $\epsilon>0$, provided the other coverage assumptions continue to hold.

\section{Details of the regression experiment}
\label{sm:regression_new}

\begin{figure}[tbp]
\centering
\includegraphics[width=0.8\textwidth]{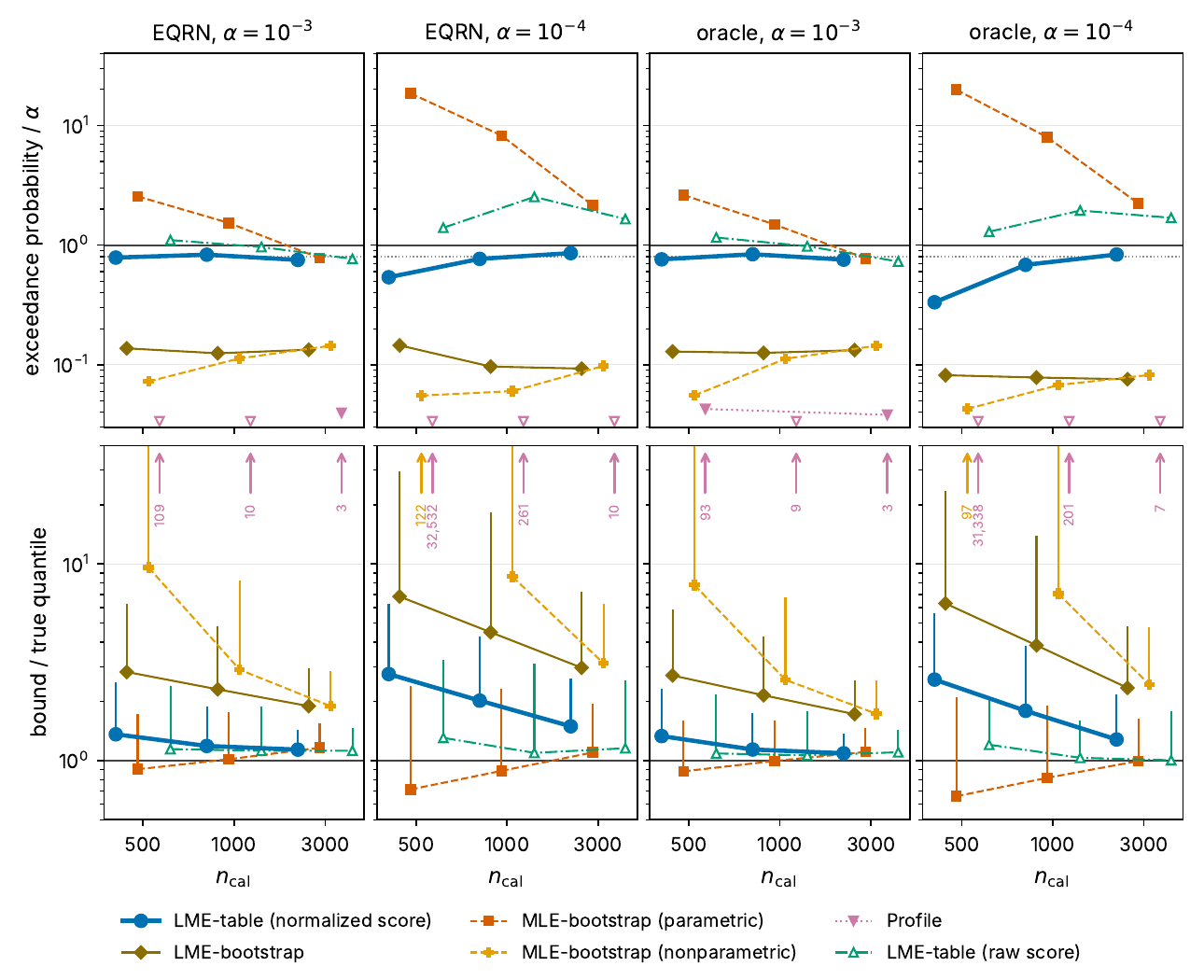}
\caption{Regression experiment using the normalized score \eqref{eq:ratio_score} of the main text, with $R=500$ calibration samples. Top: mean exceedance probability divided by $\alpha$ (solid line: 1; dotted: 0.8). Bottom: median and 90th percentile across samples of the median test-point ratio $B(x)/Q_{1-\alpha}(x)$. Both MLE-bootstraps and raw-score LME-table are included. Open markers and labeled arrows indicate off-scale values. See Table~\ref{tab:sm_reg_full}.}
\label{fig:reg_compare}
\end{figure}

This section gives the numerical results behind
Figure~\ref{fig:reg_compare}, the diagnosis of the raw
score, and the comparison of three scores. The design is described in
Section~\ref{sec:reg_design} of the main text, and its details are as follows.

We take $n_{\rm cal}\in\{500,1000,3000\}$, $\alpha\in\{10^{-3},10^{-4}\}$
and $R=500$ calibration samples for each setting, so $n_{\rm cal}\alpha$
is between $0.05$ and $3$. LME-table uses the threshold rule
\eqref{eq:lme_table_rule}. LME-bootstrap, MLE-bootstrap and Profile use
the settings of the King County application in
Section~\ref{sec:application}, that is, a threshold at
the empirical $0.95$-quantile of the scores, the \v{S}id\'ak allocation
\eqref{eq:lmom_sidak} and $n_B=1004$. MLE-bootstrap here is the parametric bootstrap of Section~\ref{sec:lmom_bootstrap} with MLE refits. We also include the nonparametric MLE-bootstrap used by \citet{Pasche2026}, with the same threshold level, allocation and $n_B$. It resamples the $n_{\rm cal}$ calibration scores with replacement, and in each resample it re-estimates the threshold, the exceedance proportion and the GPD by MLE. All methods use the same calibration samples. Because the conditional distribution of $Y$ is known, the
exceedance probability of an upper bound $B(x)$ is computed exactly as
\begin{equation}
\widehat\pi
=
\frac{1}{n_{\rm test}}
\sum_{j=1}^{n_{\rm test}}
\left[1-F_{Y\mid X}\{B(x_j)\mid x_j\}\right],
\label{eq:reg_miss}
\end{equation}
at $n_{\rm test}=5\times10^4$ test covariate points drawn once and held
fixed. We report the mean of $\widehat\pi/\alpha$ over the $R$ samples.
For calibration sample $r$, let $B^{(r)}(x)$ denote its prediction bound. We compute the median test-point ratio
\[
M_r=\operatorname{Med}_{1\leq j\leq n_{\rm test}}\frac{B^{(r)}(x_j)}{Q_{1-\alpha}(x_j)}.
\]
We report the median and the 90th percentile of $M_1,\ldots,M_R$. We refer to the former as the median bound ratio in this experiment.

A more detailed description of the results follows.

Figure~\ref{fig:reg_compare} compares the bounds for normalized scores.
The two base predictors gave similar results. The main findings are:
\begin{itemize}
\item \textbf{LME-table.} Exceedance probabilities were $0.33\alpha$--$0.86\alpha$
in all twelve settings, without infinite or failed bounds. Median bound ratios
were 1.09--1.36 at $\alpha=10^{-3}$ and 1.28--2.75
at $\alpha=10^{-4}$, with the largest values at $n_{\rm cal}=500$.
\item \textbf{Parametric MLE-bootstrap.} It exceeded the target in ten of
twelve settings, by about 20 times at $n_{\rm cal}=500$ and $\alpha=10^{-4}$.
At $n_{\rm cal}=500$, 44--53\% of MLE fits had bounded tails, compared with
32--36\% of LME fits. At $n_{\rm cal}\leq1000$, such MLE fits accounted for
53--78\% of its exceedance probability. This suggests that bounded fitted tails contribute
substantially to undercoverage.
\end{itemize}

Figure~\ref{fig:reg_tradeoff} puts all the bounds together at $\alpha=10^{-4}$, where the differences are largest. Each bar covers the six settings of two predictors and three calibration sizes. LME-table is the only method whose exceedance probabilities stay just below the target. Its median bound ratio is also the smallest among the methods that meet the target. Both versions of LME-bootstrap also meet the target, with bounds about 2 to 7 times the true quantile. The two MLE-bootstraps behave very differently. The parametric version gives bounds near or below the true quantile, but it exceeds the target by up to 20 times. The nonparametric version meets the target, but its bounds range from 2.4 to 122 times the true quantile. With the same resamples, the nonparametric LME-bootstrap gave bounds between 2.1 and 3.3 times the true quantile. Thus the large bounds come from the MLE refits and not from the bootstrap scheme. Profile is very conservative, and its bounds reach about $3\times10^4$ times the true quantile. LME-table with the fixed threshold level 0.95 nearly met the target in this experiment, where $n_{\rm cal}\leq3000$, with ratios up to 1.01, but it exceeded the target for $n_{\rm cal}=10000$ in the simulation study (Figure~\ref{fig:sim_tradeoff}).

\subsection{Full results of the regression experiment}
\label{sm:reg_full}

Tables~\ref{tab:sm_reg_full} and~\ref{tab:sm_reg_full_oracle} list all
settings. Every method used the same pre-trained EQRN weights and the
same 500 calibration samples in each
setting, and the same $5\times10^4$ test points. The Monte Carlo
standard errors of LME-table are between $0.02$ and $0.11$ in units of $\alpha$. Thus its largest value $0.86$ is below one by about two standard errors.

\begin{table}[p]\centering\scriptsize\setlength{\tabcolsep}{4pt}
\caption{Regression experiment of Section~\ref{sec:regression} with the EQRN predictor, $R=500$. Miss: mean exceedance probability divided by $\alpha$, with its Monte Carlo standard error; heavy and light: the same over test points with $x_1>0$ and $x_1\le0$; ratio: median over samples of the median of $B(x)/Q_{1-\alpha}(x)$ over test points; q90: its 90th percentile over samples; $x$-q90: median over samples of the 90th percentile over test points. MLE-boot (par.) and LME-boot are parametric bootstraps; MLE-boot (nonpar.) is the nonparametric bootstrap of \citet{Pasche2026}, and LME-boot (nonpar.) uses the same resamples with LME refits. All methods use the normalized score \eqref{eq:ratio_score} except ``LME-table, raw'', which uses \eqref{eq:one_sided_score}. No bound was infinite or failed.}\label{tab:sm_reg_full}
\begin{tabular}{lrlrrrrrrr}\hline
$\alpha$ & $n_{\rm cal}$ & Method & Miss & s.e. & Heavy & Light & Ratio & q90 & $x$-q90\\\hline
$10^{-3}$ & 500 & LME-table & 0.79 & 0.05 & 0.96 & 0.61 & 1.36 & 2.50 & 1.70\\
 &  & LME-boot & 0.14 & 0.02 & 0.20 & 0.08 & 2.82 & 6.24 & 3.57\\
 &  & MLE-boot (par.) & 2.55 & 0.12 & 2.66 & 2.45 & 0.90 & 1.72 & 1.12\\
 &  & MLE-boot (nonpar.) & 0.07 & 0.02 & 0.09 & 0.05 & 9.60 & 242 & 12.2\\
 &  & LME-boot (nonpar.) & 0.23 & 0.01 & 0.34 & 0.11 & 1.81 & 3.20 & 2.27\\
 &  & Profile & 0.01 & 0.007 & 0.02 & 0.01 & 109 & 550 & 139\\
 &  & LME-table, raw & 1.10 & 0.06 & 1.25 & 0.95 & 1.14 & 2.39 & 1.59\\[1pt]
$10^{-3}$ & 1000 & LME-table & 0.83 & 0.04 & 1.06 & 0.60 & 1.19 & 1.89 & 1.48\\
 &  & LME-boot & 0.12 & 0.009 & 0.20 & 0.05 & 2.30 & 4.83 & 2.90\\
 &  & MLE-boot (par.) & 1.53 & 0.07 & 1.76 & 1.30 & 1.01 & 1.76 & 1.26\\
 &  & MLE-boot (nonpar.) & 0.11 & 0.01 & 0.17 & 0.06 & 2.90 & 8.20 & 3.66\\
 &  & LME-boot (nonpar.) & 0.19 & 0.009 & 0.30 & 0.08 & 1.77 & 3.01 & 2.23\\
 &  & Profile & 0.006 & 0.001 & 0.01 & 0.001 & 9.57 & 39.4 & 12.2\\
 &  & LME-table, raw & 0.96 & 0.04 & 1.21 & 0.71 & 1.12 & 1.88 & 1.54\\[1pt]
$10^{-3}$ & 3000 & LME-table & 0.75 & 0.02 & 1.02 & 0.48 & 1.14 & 1.43 & 1.41\\
 &  & LME-boot & 0.13 & 0.006 & 0.22 & 0.04 & 1.89 & 2.94 & 2.38\\
 &  & MLE-boot (par.) & 0.78 & 0.03 & 1.03 & 0.52 & 1.16 & 1.55 & 1.45\\
 &  & MLE-boot (nonpar.) & 0.14 & 0.007 & 0.24 & 0.05 & 1.89 & 2.85 & 2.38\\
 &  & LME-boot (nonpar.) & 0.17 & 0.006 & 0.28 & 0.06 & 1.73 & 2.51 & 2.17\\
 &  & Profile & 0.04 & 0.002 & 0.07 & 0.007 & 2.84 & 4.30 & 3.59\\
 &  & LME-table, raw & 0.77 & 0.02 & 1.11 & 0.43 & 1.12 & 1.46 & 1.54\\[1pt]
$10^{-4}$ & 500 & LME-table & 0.54 & 0.11 & 0.66 & 0.42 & 2.75 & 6.26 & 4.01\\
 &  & LME-boot & 0.15 & 0.04 & 0.20 & 0.09 & 6.83 & 29.7 & 10.0\\
 &  & MLE-boot (par.) & 18.6 & 1.15 & 15.2 & 21.9 & 0.71 & 2.38 & 1.01\\
 &  & MLE-boot (nonpar.) & 0.06 & 0.03 & 0.07 & 0.04 & 122 & 32{,}840 & 180\\
 &  & LME-boot (nonpar.) & 0.09 & 0.01 & 0.16 & 0.03 & 3.28 & 6.77 & 4.79\\
 &  & Profile & 0.008 & 0.007 & 0.01 & 0.005 & 32{,}532 & 58{,}780 & 47{,}862\\
 &  & LME-table, raw & 1.40 & 0.11 & 1.82 & 0.97 & 1.30 & 3.26 & 2.41\\[1pt]
$10^{-4}$ & 1000 & LME-table & 0.77 & 0.09 & 0.99 & 0.54 & 2.02 & 4.29 & 2.92\\
 &  & LME-boot & 0.10 & 0.02 & 0.15 & 0.04 & 4.50 & 18.3 & 6.57\\
 &  & MLE-boot (par.) & 8.22 & 0.54 & 7.73 & 8.71 & 0.89 & 2.33 & 1.26\\
 &  & MLE-boot (nonpar.) & 0.06 & 0.01 & 0.10 & 0.02 & 8.62 & 63.9 & 12.6\\
 &  & LME-boot (nonpar.) & 0.09 & 0.007 & 0.17 & 0.02 & 2.80 & 5.97 & 4.08\\
 &  & Profile & $2.1\times10^{-4}$ & $1.6\times10^{-4}$ & $4.1\times10^{-4}$ & $1.6\times10^{-5}$ & 261 & 3{,}806 & 384\\
 &  & LME-table, raw & 2.53 & 0.19 & 2.81 & 2.25 & 1.09 & 3.11 & 1.80\\[1pt]
$10^{-4}$ & 3000 & LME-table & 0.86 & 0.07 & 1.20 & 0.51 & 1.49 & 2.62 & 2.16\\
 &  & LME-boot & 0.09 & 0.008 & 0.16 & 0.02 & 2.96 & 7.24 & 4.32\\
 &  & MLE-boot (par.) & 2.15 & 0.12 & 2.69 & 1.61 & 1.10 & 1.95 & 1.57\\
 &  & MLE-boot (nonpar.) & 0.10 & 0.009 & 0.17 & 0.02 & 3.12 & 6.25 & 4.55\\
 &  & LME-boot (nonpar.) & 0.11 & 0.007 & 0.20 & 0.02 & 2.51 & 4.47 & 3.65\\
 &  & Profile & 0.004 & $6.2\times10^{-4}$ & 0.008 & $2.6\times10^{-4}$ & 10.0 & 24.3 & 14.7\\
 &  & LME-table, raw & 1.65 & 0.10 & 2.21 & 1.09 & 1.15 & 2.54 & 1.96\\[1pt]
\hline\end{tabular}\end{table}
\begin{table}[p]\centering\scriptsize\setlength{\tabcolsep}{4pt}
\caption{As Table~\ref{tab:sm_reg_full}, with the oracle predictor.}\label{tab:sm_reg_full_oracle}
\begin{tabular}{lrlrrrrrrr}\hline
$\alpha$ & $n_{\rm cal}$ & Method & Miss & s.e. & Heavy & Light & Ratio & q90 & $x$-q90\\\hline
$10^{-3}$ & 500 & LME-table & 0.76 & 0.06 & 0.70 & 0.82 & 1.33 & 2.32 & 1.35\\
 &  & LME-boot & 0.13 & 0.02 & 0.15 & 0.11 & 2.71 & 5.84 & 2.80\\
 &  & MLE-boot (par.) & 2.62 & 0.13 & 2.02 & 3.21 & 0.88 & 1.60 & 0.89\\
 &  & MLE-boot (nonpar.) & 0.06 & 0.01 & 0.06 & 0.05 & 7.81 & 165 & 8.20\\
 &  & LME-boot (nonpar.) & 0.19 & 0.01 & 0.23 & 0.14 & 1.77 & 3.00 & 1.81\\
 &  & Profile & 0.04 & 0.02 & 0.03 & 0.05 & 93.4 & 536 & 98.6\\
 &  & LME-table, raw & 1.16 & 0.06 & 0.82 & 1.49 & 1.09 & 2.16 & 1.19\\[1pt]
$10^{-3}$ & 1000 & LME-table & 0.84 & 0.04 & 0.81 & 0.87 & 1.14 & 1.74 & 1.14\\
 &  & LME-boot & 0.13 & 0.01 & 0.16 & 0.09 & 2.15 & 4.28 & 2.21\\
 &  & MLE-boot (par.) & 1.49 & 0.07 & 1.28 & 1.70 & 0.99 & 1.60 & 0.99\\
 &  & MLE-boot (nonpar.) & 0.11 & 0.01 & 0.14 & 0.09 & 2.57 & 6.76 & 2.66\\
 &  & LME-boot (nonpar.) & 0.17 & 0.009 & 0.22 & 0.12 & 1.69 & 2.71 & 1.73\\
 &  & Profile & 0.007 & 0.001 & 0.01 & 0.003 & 8.51 & 33.4 & 8.93\\
 &  & LME-table, raw & 0.98 & 0.04 & 0.82 & 1.13 & 1.06 & 1.77 & 1.13\\[1pt]
$10^{-3}$ & 3000 & LME-table & 0.76 & 0.02 & 0.78 & 0.73 & 1.09 & 1.37 & 1.09\\
 &  & LME-boot & 0.13 & 0.005 & 0.19 & 0.08 & 1.72 & 2.55 & 1.76\\
 &  & MLE-boot (par.) & 0.77 & 0.03 & 0.78 & 0.77 & 1.10 & 1.46 & 1.11\\
 &  & MLE-boot (nonpar.) & 0.14 & 0.007 & 0.20 & 0.09 & 1.73 & 2.56 & 1.77\\
 &  & LME-boot (nonpar.) & 0.16 & 0.006 & 0.22 & 0.10 & 1.62 & 2.31 & 1.66\\
 &  & Profile & 0.04 & 0.002 & 0.06 & 0.01 & 2.53 & 3.73 & 2.61\\
 &  & LME-table, raw & 0.73 & 0.02 & 0.78 & 0.68 & 1.10 & 1.44 & 1.22\\[1pt]
$10^{-4}$ & 500 & LME-table & 0.33 & 0.08 & 0.26 & 0.40 & 2.58 & 5.62 & 2.65\\
 &  & LME-boot & 0.08 & 0.02 & 0.08 & 0.09 & 6.30 & 23.4 & 6.53\\
 &  & MLE-boot (par.) & 19.9 & 1.25 & 8.50 & 31.3 & 0.66 & 2.11 & 0.68\\
 &  & MLE-boot (nonpar.) & 0.04 & 0.03 & 0.03 & 0.06 & 96.9 & 37{,}579 & 101\\
 &  & LME-boot (nonpar.) & 0.04 & 0.005 & 0.06 & 0.02 & 3.09 & 6.24 & 3.18\\
 &  & Profile & $1.5\times10^{-4}$ & $1.3\times10^{-4}$ & $2.7\times10^{-4}$ & $3.8\times10^{-5}$ & 31{,}338 & 56{,}744 & 32{,}715\\
 &  & LME-table, raw & 1.29 & 0.19 & 0.67 & 1.91 & 1.20 & 2.05 & 1.58\\[1pt]
$10^{-4}$ & 1000 & LME-table & 0.68 & 0.08 & 0.52 & 0.84 & 1.79 & 3.82 & 1.82\\
 &  & LME-boot & 0.08 & 0.02 & 0.09 & 0.07 & 3.86 & 14.0 & 3.98\\
 &  & MLE-boot (par.) & 7.95 & 0.52 & 3.91 & 12.0 & 0.82 & 1.90 & 0.83\\
 &  & MLE-boot (nonpar.) & 0.07 & 0.02 & 0.07 & 0.07 & 7.07 & 42.5 & 7.33\\
 &  & LME-boot (nonpar.) & 0.06 & 0.007 & 0.09 & 0.03 & 2.64 & 4.95 & 2.71\\
 &  & Profile & $6.4\times10^{-5}$ & $1.9\times10^{-5}$ & $1.3\times10^{-4}$ & $2.5\times10^{-6}$ & 201 & 2{,}276 & 210\\
 &  & LME-table, raw & 1.94 & 0.15 & 0.88 & 3.01 & 1.03 & 1.60 & 1.09\\[1pt]
$10^{-4}$ & 3000 & LME-table & 0.83 & 0.07 & 0.72 & 0.95 & 1.28 & 2.16 & 1.29\\
 &  & LME-boot & 0.08 & 0.007 & 0.11 & 0.04 & 2.34 & 4.82 & 2.40\\
 &  & MLE-boot (par.) & 2.22 & 0.14 & 1.54 & 2.91 & 0.99 & 1.63 & 0.99\\
 &  & MLE-boot (nonpar.) & 0.08 & 0.008 & 0.11 & 0.05 & 2.43 & 4.76 & 2.50\\
 &  & LME-boot (nonpar.) & 0.08 & 0.005 & 0.12 & 0.04 & 2.08 & 3.64 & 2.13\\
 &  & Profile & 0.003 & $3.4\times10^{-4}$ & 0.006 & $4.1\times10^{-4}$ & 7.18 & 17.8 & 7.45\\
 &  & LME-table, raw & 1.69 & 0.09 & 0.91 & 2.47 & 1.00 & 1.77 & 1.01\\[1pt]
\hline\end{tabular}\end{table}

\subsection{Why the raw score fails at \texorpdfstring{$\alpha=10^{-4}$}{alpha = 1e-4}}
\label{sm:reg_diag}

In the regression experiment of the main paper, EQRN underestimates the heavier tail, making its spread in \eqref{eq:ratio_score} of the main paper too small there. The oracle predictor gave more similar exceedance probabilities between the two halves $x_1>0$ and $x_1\leq0$. Normalization reduced the imbalance of the raw score. For the oracle predictor, the exceedance probability of the raw score was below $0.95\alpha$ in the heavy half and up to $3.0\alpha$ in the light half. For the nonparametric bootstraps, the MLE version stayed below the target ($0.04\alpha$--$0.14\alpha$), but its median bound ratios at $n_{\rm cal}=500$ and $\alpha=10^{-4}$ were 97--122, versus 2.6--2.8 for LME-table. At $n_{\rm cal}=3000$, the ratios were 1.7--3.1 and 1.1--1.5, respectively.

To separate the GPD approximation from the estimation error, we drew
$10^7$ observations from \eqref{eq:reg_model}, computed the raw score
\eqref{eq:one_sided_score} for each base predictor and level, and fitted
the GPD by LME to all excesses above several thresholds, each exceeded by a
fraction $\zeta$ of the scores.
Table~\ref{tab:sm_reg_profile} shows the fitted shape $\xi=-k$. For the oracle
predictor at $\alpha=10^{-4}$, it moves from $\xi=-0.16$ at $\zeta=0.05$ to
$\xi=0.63$ at $\zeta=0.001$. The score is shifted by
$Q_{1-\alpha}(x)=\eta(x)t_{\nu(x)}^{-1}(1-\alpha)$, which is about
$6\eta(x)$ where $\nu(x)=10$ and $22\eta(x)$ where $\nu(x)=3$, so the
components with light tails fill the region just above the threshold,
and the $t_3$ component appears only far out. The shift is larger at
$\alpha=10^{-4}$, and so is the change of shape.

Table~\ref{tab:sm_reg_popgpd} extrapolates the population GPD at the
thresholds of the rule \eqref{eq:lme_table_rule}. Even without any
sampling error, the extrapolated quantile is exceeded with probability
$1.2\alpha$ to $3.2\alpha$ at $\alpha=10^{-4}$. In the repeated samples,
the median of $\widehat\xi$ was close to these population values, and
about 75\% to 90\% of the total exceedance probability came from samples
whose bound was below the true score quantile. The failure is thus a
bias of the GPD approximation for this score. Smaller thresholds cannot
remove it here. For the oracle predictor, $\xi$ is still below zero
at $\zeta=0.04$, which corresponds to the smallest allowed $n_u=20$ when
$n_{\rm cal}=500$.

\begin{table}[htbp]\centering\small
\caption{Population LME shape $\xi$ (conventional sign, $\xi=-k$) of the raw score \eqref{eq:one_sided_score} above the threshold exceeded by a fraction $\zeta$ of $10^7$ simulated scores.}\label{tab:sm_reg_profile}
\begin{tabular}{llrrrrrrr}\hline
Predictor & $\alpha$ & $\zeta=0.05$ & $0.03$ & $0.02$ & $0.01$ & $0.005$ & $0.002$ & $0.001$\\\hline
oracle & $10^{-3}$ & 0.11 & 0.26 & 0.35 & 0.47 & 0.54 & 0.55 & 0.49\\
EQRN & $10^{-3}$ & 0.21 & 0.32 & 0.38 & 0.45 & 0.47 & 0.45 & 0.42\\
oracle & $10^{-4}$ & -0.16 & -0.01 & 0.08 & 0.23 & 0.37 & 0.54 & 0.63\\
EQRN & $10^{-4}$ & -0.01 & 0.14 & 0.23 & 0.37 & 0.47 & 0.53 & 0.53\\
\hline\end{tabular}\end{table}
\begin{table}[htbp]\centering\small
\caption{Raw score: GPD fitted by LME to all excesses of $10^7$ simulated scores above the threshold of the rule \eqref{eq:lme_table_rule}, and the exceedance probability of its extrapolated quantile divided by $\alpha$. There is no sampling error in this bound.}\label{tab:sm_reg_popgpd}
\begin{tabular}{llrrrrr}\hline
Predictor & $\alpha$ & $n_{\rm cal}$ & $n_u$ & $\zeta$ & $\xi$ & Miss\\\hline
oracle & $10^{-3}$ & 500 & 25 & 0.050 & 0.11 & 0.88\\
oracle & $10^{-3}$ & 1000 & 38 & 0.038 & 0.20 & 0.82\\
oracle & $10^{-3}$ & 3000 & 66 & 0.022 & 0.33 & 0.79\\
EQRN & $10^{-3}$ & 500 & 25 & 0.050 & 0.21 & 0.98\\
EQRN & $10^{-3}$ & 1000 & 38 & 0.038 & 0.27 & 0.93\\
EQRN & $10^{-3}$ & 3000 & 66 & 0.022 & 0.37 & 0.92\\
oracle & $10^{-4}$ & 500 & 25 & 0.050 & -0.16 & 2.98\\
oracle & $10^{-4}$ & 1000 & 38 & 0.038 & -0.07 & 2.02\\
oracle & $10^{-4}$ & 3000 & 66 & 0.022 & 0.06 & 1.24\\
EQRN & $10^{-4}$ & 500 & 25 & 0.050 & -0.01 & 3.19\\
EQRN & $10^{-4}$ & 1000 & 38 & 0.038 & 0.07 & 2.43\\
EQRN & $10^{-4}$ & 3000 & 66 & 0.022 & 0.21 & 1.62\\
\hline\end{tabular}\end{table}

\section{King County housing data}
\label{sm:kc_moved}

This section supplements Section~\ref{sec:application} of the main paper.

\subsection{Diagnostics for the regression analysis}
\label{sm:kc_reg_diag}

This subsection supplements Section~\ref{sec:kc_results} of the main paper. For each split and level, we fitted the LME to the $n_u$ largest normalized calibration scores used by LME-table, with $n_u=50$ at $p=0.99$ and $n_u=38$ otherwise. The median shape estimate was $\widehat k_L=-0.05$ at $p=0.99$ and $-0.03$ at the other levels, with 5\% and 95\% points of $-0.27$ and $0.32$. The estimates were within the checked range $[-0.47,0.47]$ in 99.6\% of the splits at $p=0.99$ and in 98.0\% at the other levels. On the fixed split (repetition 1, fold 1), the estimate at $p=0.9999$ was $\widehat k_L=0.19$.

Table~\ref{tab:sm_kc_reg_groups} gives the ratio of observed to expected exceedances of LME-table in subgroups of the test sales. The groups Q1--Q4 are the quarters of the predicted $0.8$-quantile $\widehat Q_{0.8}(x)$ within each split, and north and south are the two halves by latitude. The marginal coverage of the main paper hides clear differences between these groups. At the lower levels, the most expensive quarter Q4 and the northern half have too many exceedances. At the highest levels, the cheapest quarter Q1 has too many exceedances, while Q3 has very few. The normalized score adjusts only for the predicted scale, so it cannot make the tail of the score the same in every covariate region. This is the same limitation as in the regression experiment of Section~\ref{sec:regression} of the main paper.

\begin{figure}[tbp]
\centering
\includegraphics[width=0.8\textwidth]{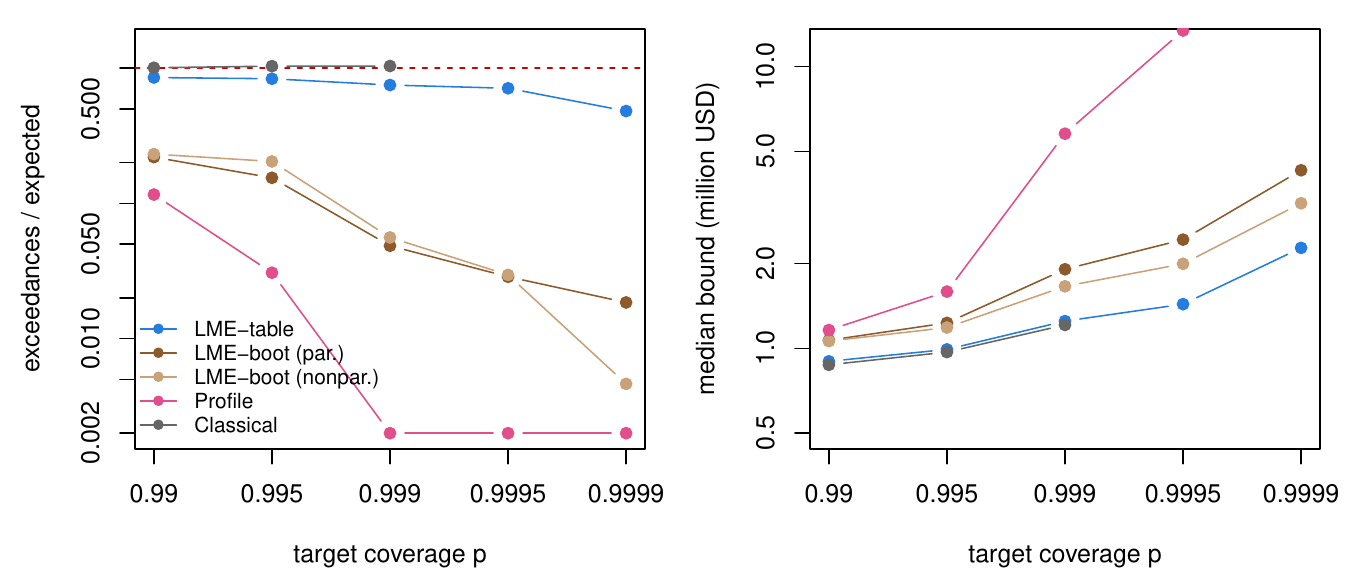}
\caption{King County regression application: ratio of observed to expected exceedances (left, log scale; zero counts are shown at the lower edge) and median bound (right) for each target coverage $p$. The dashed line marks the target. Classical is infinite at $p\geq0.9995$.}
\label{fig:sm_kc_reg_levels}
\end{figure}

\begin{figure}[tbp]
\centering
\includegraphics[width=0.36\textwidth]{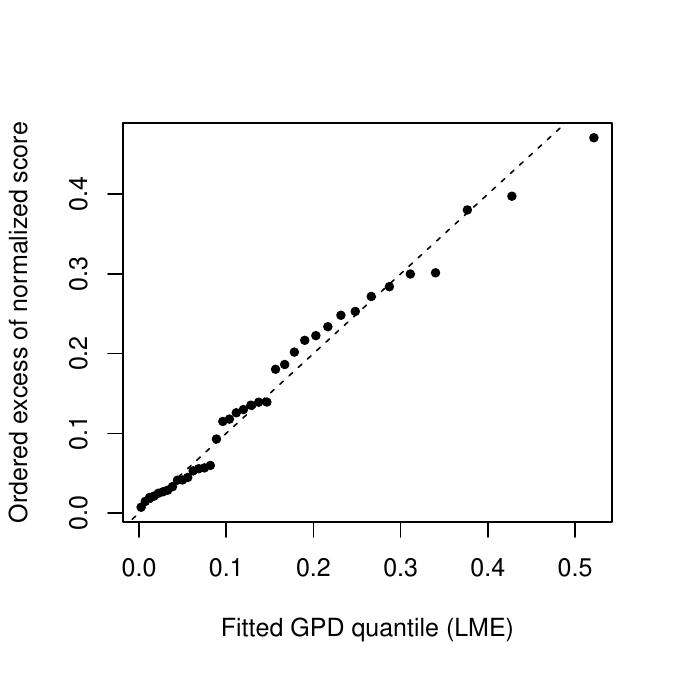}\hfill
\includegraphics[width=0.45\textwidth]{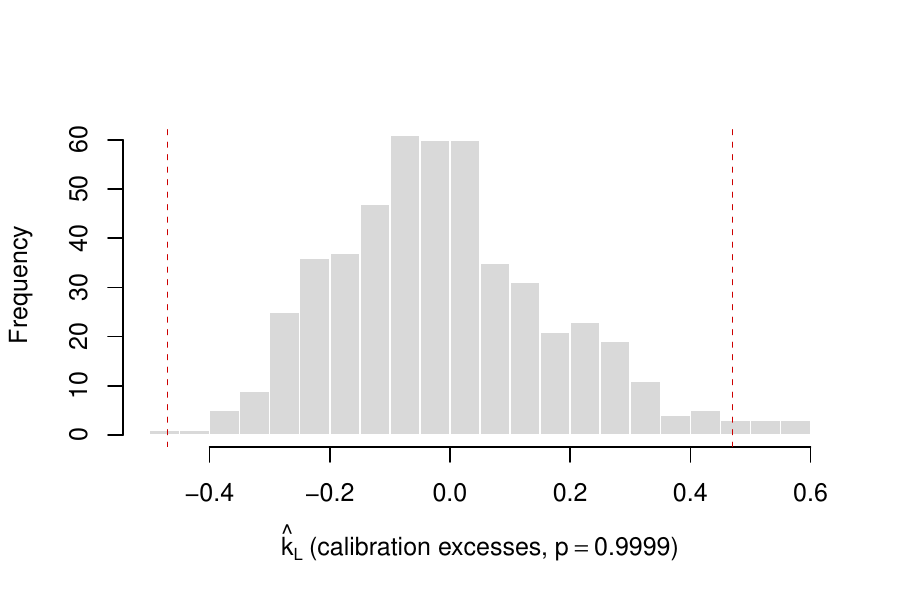}
\caption{King County regression application. Left: GPD Q--Q plot of the 38 largest normalized calibration scores (excesses) on the fixed split at $p=0.9999$, with the LME fit. Right: LME shape estimates $\widehat k_L$ of these excesses over the 500 splits; dashed lines mark the checked range $[-0.47,0.47]$ of the table.}
\label{fig:sm_kc_reg_fit}
\end{figure}

Figure~\ref{fig:sm_kc_reg_levels} shows the results of Table~\ref{tab:kc_reg} of the main paper by level, and Figure~\ref{fig:sm_kc_reg_fit} shows the GPD fit on the fixed split and the distribution of the shape estimates.

\begin{table}[tbp]
\centering\small
\caption{King County regression application: ratio of observed to expected exceedances of LME-table in subgroups of the test sales, pooled over 500 splits. Q1--Q4 are the quarters of the predicted $0.8$-quantile, from cheapest to most expensive.}
\label{tab:sm_kc_reg_groups}
\begin{tabular}{l cccccc}\hline
$p$ & Q1 & Q2 & Q3 & Q4 & north & south\\\hline
0.99 & 0.60 & 0.72 & 0.45 & 1.64 & 1.27 & 0.44\\
0.995 & 0.79 & 0.64 & 0.41 & 1.49 & 1.13 & 0.54\\
0.999 & 1.31 & 0.48 & 0.26 & 0.95 & 0.77 & 0.73\\
0.9995 & 1.38 & 0.44 & 0.20 & 0.81 & 0.66 & 0.75\\
0.9999 & 1.18 & 0.28 & 0.11 & 0.35 & 0.34 & 0.62\\\hline
\end{tabular}
\end{table}

\subsection{Marginal analysis with a constant base predictor}
\label{sm:kc_marginal}

We also analysed the King County data with a base predictor that uses no covariates, so that the scores are the price excesses over a constant. We used the same 100 grouped five-fold partitions as in Section~\ref{sec:application} of the main paper, with up to 1,000 calibration sales from the next fold. LME-table used the threshold rule \eqref{eq:lme_table_rule}, and the other bounds used the empirical 0.95-quantile of the calibration prices as the threshold. At $p=0.999$, $0.9995$ and $0.9999$, the expected numbers of exceedances are 2161, 1081 and 216. LME-table gave 1427, 660 and 98 exceedances, and its median bounds were 4.36, 5.77 and 12.13 million USD. At $p=0.9995$ and $0.9999$, the median bounds of LME-bootstrap were 13.38 and 29.90 million USD, and those of Profile were 117.7 and 2109.0 million USD, while Classical was infinite. Thus the covariates used in the main paper reduce the median LME-table bound at $p=0.9999$ from 12.13 to 2.27 million USD.

\FloatBarrier

\section{Additional discussion of the bootstrap methods}
\label{sm:additional_discussion}

The property $\widehat k_L>-1$ excludes the very heavy fitted tails behind
some MLE bootstrap quantiles, and LME is also safer on the other side. With 25 excesses, the MLE shape
estimate gave a bounded tail in 44\% to 53\% of the samples, and LME did
so in 32\% to 36\%. These samples produced most of the undercoverage of
the parametric MLE-bootstrap, because every bootstrap sample lies below the fitted endpoint
$\widehat\sigma/\widehat k$ when $\widehat k>0$. A nonparametric bootstrap removes this problem
but can give very large bounds with few excesses. In the regression
experiment, the nonparametric MLE-bootstrap had exceedance probabilities of $0.04\alpha$--$0.14\alpha$, but its median bound at
$n_{\rm cal}=500$ and $\alpha=10^{-4}$ was about 100 to 120 times the true quantile (Tables~\ref{tab:sm_reg_full} and~\ref{tab:sm_reg_full_oracle}). The table-lookup bound does not have this limit, because $\omega\operatorname{se}(\widehat z_a)>0$ can carry $\widehat z_a$ beyond the fitted
endpoint, and $\omega$ was adjusted over the whole sampling
distribution of $\widehat k_L$.

\paragraph{Relation to tables of critical values.}
The precomputed table shifts the simulation cost to a one-time calculation, as in \textit{amortized inference} \citep{ZammitMangion2025}. It is also similar to classical tables of critical values for tests with estimated parameters \citep{Lilliefors1967,Stephens1974}. For the GPD, \citet{ChoulakianStephens2001} gave such tables as functions of the shape. Their tables give critical values of goodness-of-fit statistics, whereas our table gives the adjustment of a prediction bound, chosen so that the bound controls its exceedance probability. Thus a user obtains an extreme prediction bound with the target coverage from the table alone, without any simulation or bootstrap.

\section{Computing the bound in R}
\label{sm:rcode}

\subsection{General use}
\label{sm:rcode_general}

The R functions and the table are available at \url{https://github.com/Pjihong/LME_ExtCP}. Three files are needed. The file \texttt{RL\_ci\_table.R} computes the sample L-moments, their H\'ajek-projection covariance and $\operatorname{se}(\widehat z_a)$ (functions \texttt{lmom\_hp} and \texttt{rl\_logz\_se}). The file \texttt{rl\_pi\_step7.R} contains \texttt{pi\_upper}, which takes the excesses $Z_1,\ldots,Z_{n_u}$ and the conditional level $a$, and returns $\widehat z_a$ and the bound \eqref{eq:lme_table_bound} with $u=0$. The table is stored in \texttt{pi\_table\_r80\_add.rds}, and the same values are given in \texttt{pi\_table\_r80\_add\_omega.csv}. In the R code the shape is written in the convention $\xi=-k$.

Given the calibration scores \texttt{S} (the normalized score \eqref{eq:ratio_score}) and the target level \texttt{alpha}, the following code computes $U_T$ by the threshold rule \eqref{eq:lme_table_rule} and returns the upper bound $B(x)$ of Algorithm~\ref{alg:lme_table} for a new $x$.
\begin{verbatim}
source("RL_ci_table.R"); source("rl_pi_step7.R")
PT <- readRDS("pi_table_r80_add.rds")

lme_table_UT <- function(S, alpha, PT) {
  S <- sort(S); n <- length(S)
  n_u <- min(max(round(1.2 * sqrt(n)),
                 ceiling(alpha * (n + 1) / 0.2 - 1)),   # a <= 0.2
             floor(0.05 * n))                           # cap
  u <- S[n - n_u]                       # (n_u+1)th largest score
  z <- S[(n - n_u + 1):n] - u           # n_u excesses
  a <- alpha * (n + 1) / (n_u + 1)      # conditional level (2.10)
  u + pi_upper(z, a, PT, u = 0)$upper   # U_T
}

UT  <- lme_table_UT(S, alpha = 1e-4, PT)
# Qhat_hi = fitted Q_{1-alpha}(x), Qhat_08 = fitted Q_{0.8}(x)
B_x <- Qhat_hi + UT * (Qhat_hi - Qhat_08)
\end{verbatim}
Without covariates, \texttt{Qhat\_hi} and \texttt{Qhat\_08} are constants. The output of \texttt{pi\_upper} also contains $\widehat\xi_L=-\widehat k_L$, which can be compared with the checked range of the table.

\subsection{Example: the King County data}
\label{sm:rcode_kc}

The following code applies LME-table to one split of the King County data of Section~\ref{sec:application} of the main paper, with the base predictor of Section~\ref{sec:kc_design}. It uses the package \texttt{quantreg} and the function \texttt{lme\_table\_UT} above. The full analysis over the 500 splits is in \texttt{rl\_kc\_reg.R} and \texttt{rl\_kc\_reg\_add.R} of the research materials.
\begin{verbatim}
library(quantreg)
d <- read.csv("kc_house_data.csv")
y <- d$price
X <- with(d, cbind(bedrooms = pmin(bedrooms, 10), bathrooms,
  lliving = log(sqft_living), llot = log(sqft_lot), floors,
  waterfront, view, condition, grade,
  basement = as.numeric(sqft_basement > 0), age = 2015 - yr_built,
  renovated = as.numeric(yr_renovated > 0), lat, long,
  lliving15 = log(sqft_living15)))

## one split: sales of the same property stay in the same fold
set.seed(1)
ids  <- unique(d$id)
fold <- sample(rep(1:5, length.out = length(ids)))[match(d$id, ids)]
ite  <- which(fold == 1)                     # test
ical <- sample(which(fold == 2), 1000)       # calibration
itr  <- which(fold %in% 3:5)                 # training

p <- 0.9999; alpha <- 1 - p

## base predictor: 0.8-quantile regression of log price
fit <- rq(log(y[itr]) ~ X[itr, ], tau = 0.8)
q08 <- function(Xn) drop(cbind(1, Xn) %*% coef(fit))

## GPD by LME to the positive training residuals (xi = -k)
r  <- log(y[itr]) - q08(X[itr, ])
ex <- sort(r[r > 0]); m <- length(ex); pi_hat <- m / length(r)
l1 <- mean(ex); l2 <- 2 * sum((seq_len(m) - 1) / (m - 1) * ex) / m - l1
xi <- 2 - l1 / l2; sig <- (1 - xi) * l1
rr <- alpha / pi_hat
zp <- if (abs(xi) < 1e-8) -sig * log(rr) else sig / xi * (rr^(-xi) - 1)
Q08 <- function(Xn) exp(q08(Xn))
Qp  <- function(Xn) exp(q08(Xn) + zp)

## normalized calibration scores (3.10) and the LME-table bound
S  <- (y[ical] - Qp(X[ical, ])) / (Qp(X[ical, ]) - Q08(X[ical, ]))
UT <- lme_table_UT(S, alpha, PT)
B  <- Qp(X[ite, ]) + UT * (Qp(X[ite, ]) - Q08(X[ite, ]))

mean(y[ite] > B)     # exceedance rate in the test fold
median(B) / 1e6      # median upper bound, million USD
\end{verbatim}

\begingroup
	\renewcommand{\baselinestretch}{1.0}\footnotesize
\bibliographystyle{spbasic_lme}
	\bibliography{LME_ExtCP_refs}
\endgroup
	
\end{document}